\documentclass[a4paper,11pt]{article}
\pdfoutput=1 

\usepackage{jcappub} 

\usepackage[T1]{fontenc} 
\usepackage{tikz}
\usetikzlibrary{decorations.pathmorphing, decorations.markings, arrows.meta}

\title{\boldmath Infrared Renormalization-Group Flow and Galactic Rotation Curves in Effective Field Theory 
of Gravity}

\author[a]{Susobhan Mandal,}
\author[b]{Shreya Banerjee} 

\affiliation[a]{Department of Physics,\\ Indian Institute of Science Education and Research (IISER) Tirupati,\\ Tirupati - 517507, Andhra Pradesh, India}
\affiliation[b]{Department of Physics,\\ Indian Institute of Technology (Indian School of Mines),\\ Dhanbad, 826004, India}

\emailAdd{sm12ms085@gmail.com}
\emailAdd{shreya@iitism.ac.in}

\abstract{We investigate the possible implications of infrared renormalization group effects in the effective field theory formulation of General Relativity for galactic dynamics. The analysis considers a massive real scalar field non-minimally coupled to gravity and employs a perturbative expansion around Minkowski spacetime. We derive the RG equations governing the dimensionless gravitational coupling ($g=m^2G$) and the non-minimal coupling parameter ($\xi$), and calculate the anomalous dimension of the metric perturbation in the vicinity of a non-Gaussian infrared fixed point. The resulting RG behaviour is used to construct a scale-dependent effective gravitational interaction and investigate its consequences for galactic rotation curves. Focusing on the Milky Way, we examine the modified rotation curves and compare them with the predictions obtained using a Navarro-Frenk-White (NFW) dark matter halo profile. Within the parameter range and approximations considered, our numerical analysis indicates that the rotation curves exhibit increasingly pronounced flattening as the anomalous scaling parameter approaches $\eta=1/2$. We also examine the compatibility of the derived RG equations with the Ward and Slavnov-Taylor identities associated with diffeomorphism invariance, providing consistency checks on selected aspects of the one-loop calculation. These results motivate further investigation of the possible role of infrared RG dynamics in galactic gravitational phenomenology. The robustness of the predicted behaviour will require additional scrutiny of the RG fixed-point structure, the prescription connecting the RG scale to galactic distances, and constraints from a broader range of astrophysical and gravitational observations.
}

\begin{document}
\maketitle
\flushbottom

\section{Introduction}
Understanding the kinematics of spiral galaxies remains one of the central challenges in contemporary 
astrophysics and cosmology. The observed rotation curves exhibit a persistent discrepancy between the 
gravitational field inferred from the dynamics of luminous matter and that predicted by Newtonian 
gravity within the framework of General Relativity (GR), under the assumption that baryonic matter 
constitutes the dominant gravitating component. At large galactocentric radii, the orbital velocities 
of stars and gas remain approximately constant, whereas a centrally concentrated mass distribution 
predicts a Keplerian decline, \(v(r)\propto r^{-1/2}\). Maintaining a flat rotation curve requires 
the enclosed mass to increase approximately linearly with radius, implying an extended mass distribution 
in the outer regions and a dynamical mass-to-light ratio that increases substantially toward the 
galactic periphery. Such an extended mass distribution also provides the deep gravitational potential 
wells necessary to stabilize galactic disks against disruptive instabilities over cosmological timescales. 
Within the standard cosmological paradigm, these observations are commonly explained by invoking an 
extended, non-luminous halo of Cold Dark Matter (CDM), whose gravitational influence supplies the 
additional acceleration required to reproduce the observed rotation curves.

Although the CDM framework has achieved considerable success in explaining the large-scale structure 
of the Universe, cosmic structure formation, and several independent cosmological observations, its 
predictions on galactic and sub-galactic scales continue to raise important questions 
\cite{wechsler2018connection, cirelli2026dark, zasov2017dark, battaglia2022stellar, tulin2013beyond, bertone2018history, sanchez2006extensive}. These include the core-cusp problem, which concerns the 
apparent discrepancy between the centrally cusped density profiles predicted by collisionless dark 
matter simulations and the comparatively shallow central density distributions inferred for many dwarf 
and low-surface-brightness galaxies. Another issue is the missing satellites problem, which is associated 
with the smaller observed abundance of satellite galaxies relative to theoretical predictions. Although 
baryonic feedback, environmental effects, and other astrophysical processes may alleviate some of these 
tensions, they motivate further investigation of galactic gravitational dynamics. In particular, it is 
worth examining whether the observed deviations from conventional gravitational predictions necessarily 
require additional dark matter components or could arise, at least in part, from modifications to the 
effective gravitational interaction at sufficiently large distances. Such an investigation need not 
abandon the established foundations of GR but may instead explore how gravitational dynamics exhibit 
scale-dependent corrections while remaining consistent with gravity in experimentally tested regimes.

A natural theoretical framework for investigating this possibility is the effective field theory (EFT) 
formulation of gravity \cite{donoghue1994general, burgess2007introduction, donoghue2015low, donoghue2024quantum, donoghue1995introduction, giddings2006observables, goldberger2010gravitational}. Although perturbative 
quantum GR is non-renormalizable in the conventional ultraviolet (UV) sense, it remains a predictive 
quantum theory at energies well below the Planck scale. In the EFT approach, gravitational interactions 
are described by an effective action organized as an expansion in powers of energy or curvature relative 
to an appropriate high-energy scale. Quantum fluctuations of the gravitational field and other matter 
fields can be systematically incorporated into low-energy observables, with their effects encoded in 
higher-order operators and scale-dependent couplings. In particular, integrating out massive degrees 
of freedom and accounting for quantum fluctuations can generate corrections to the effective gravitational interaction, thereby introducing a dependence on the characteristic scale at which the theory is probed. 
The resulting renormalization-group (RG) equations describe the evolution of effective parameters with 
the renormalization scale and provide a systematic connection between the field-theoretic description 
of gravity and its phenomenological manifestations at different length scales.

The infrared (IR) behavior of these RG flows is particularly relevant to galactic dynamics. In the 
non-relativistic, weak-field regime, the scale dependence of the effective gravitational coupling 
may modify the conventional Newtonian potential and, consequently, the acceleration experienced 
by test particles orbiting a galactic mass distribution. Schematically, for a spherically symmetric 
source of mass \(M\), one may write
\[
\Phi(r)=-\frac{G_{\mathrm{eff}}(r)M}{r},
\]
where \(G_{\mathrm{eff}}(r)\) denotes an effective gravitational coupling obtained through an appropriate identification of the RG scale with a characteristic distance or gravitational-field scale. This expression 
is illustrative rather than universal, since a position-dependent coupling generally requires a consistent derivation of the potential and force law, including derivative contributions arising from its spatial 
dependence. Depending on the RG flow and the scale-identification prescription, the resulting interaction 
may depart from the inverse-square law at large distances and thereby alter the radial dependence of orbital velocities without explicitly introducing an additional dark matter component. However, the formal scale 
dependence of renormalized couplings does not, by itself, establish an observable spatial variation of 
Newton's constant. A physically motivated scale-identification prescription and a consistent treatment 
of the resulting effective field equations or gravitational potential are essential. Moreover, any viable modification must preserve the successful predictions of Newtonian gravity and GR in their established 
domains, remain compatible with Solar System and other precision gravitational tests, and consistently 
describe rotation curves across different classes of galaxies.
Previous studies have explored modifications of the Newtonian potential through phenomenological 
corrections, quantum effects \cite{hamber1995quantum, scardigli2017gup, donoghue1994leading, 
bjerrum2003quantum, bjerrum2002leading, burns2015matter, elizalde1995gut, hamber1995newtonian, 
callin2004higher, conroy2015generalized, dalvit1994running, bjerrum2014shell}, and RG-improved 
gravitational couplings using non-perturbative techniques at high-energy scales \cite{falls2015renormalization, 
calmet2008quantum, reuter2004renormalization, reuter2002class, de2000holographic, narain2010renormalization, 
larsen1996renormalization, reuter2002renormalization, dietz2015background, rechenberger2013functional, 
percacci2011renormalization, barbon1995quantum, machado2008renormalization, falls2017physical, 
benedetti2013number, percacci2009asymptotic, meibohm2016asymptotic, saueressig2024functional, 
ferrero2026asymptotic, reichert2020lecture, percacci2017introduction}. Nevertheless, the implications 
of a specific EFT-motivated modification for galactic dynamics, particularly its distance dependence 
and consistency with the expected short-distance behavior of gravity, warrant further examination. 
The central question addressed here is whether the IR RG evolution of the gravitational sector 
can produce a modified gravitational interaction that yields the observed flattening of galactic 
rotation curves while retaining a consistent EFT description. This requires determining the RG 
flow from the underlying field theory, constructing the corresponding effective gravitational 
force law, and examining its astrophysical consequences rather than assuming that a scale-dependent 
coupling can be directly interpreted as a spatially varying Newton's constant. Earlier investigations have studied renormalization-group effects in gravitational theories, including the IR behaviour of gravitational couplings and their implications for effective gravitational dynamics \cite{reuter2004running, reuter2004quantum, 
rodrigues2010galaxy, moffat2005gravitational}. However, these studies mostly concern the 
renormalization of pure gravitational theories in de Sitter spacetime without any matter, whereas
our framework considers both matter and gravity assuming the background geometry can be treated 
approximately as Minkowski spacetime at the astrophysical length scale.
The present work addresses a complementary question: How does the IR RG evolution of gravity change when matter contributions from a massive, non-minimally coupled scalar field are explicitly incorporated into the perturbative framework? In particular, we investigate whether the resulting RG flow and the anomalous scaling of the metric perturbation can lead to modifications of the effective gravitational interaction relevant to galactic dynamics. By formulating the calculation around a Minkowski background, we aim to connect the perturbative EFT description to a phenomenological analysis of galactic rotation curves. This approach provides a setting in which the effects of matter-gravity interactions on the IR behaviour of the gravitational sector can be examined.

In this work, we investigate IR modifications of gravitational dynamics within GR formulated as 
a low-energy EFT. Specifically, we derive the RG equations in the presence of a massive real scalar 
field non-minimally coupled to the background geometry. Using a perturbative formulation of gravity 
around a Minkowski background, we determine the RG evolution of the dimensionless couplings \(g=m^{2}G\) 
and \(\xi\), where \(m\) is the scalar-field mass, \(G\) is Newton's gravitational constant, and 
\(\xi\) denotes the non-minimal curvature coupling. We further calculate the anomalous dimension 
of the metric perturbation in the vicinity of the non-Gaussian fixed point and use the resulting 
RG flow to construct an effective, scale-dependent gravitational force law. We then examine the 
astrophysical implications of this modified interaction through an analysis of galactic rotation 
curves, with particular emphasis on the Milky Way, and compare the predictions with those obtained 
using a Navarro--Frenk--White (NFW) density profile \cite{jing2000density, nesti2013dark, sofue2012grand, dehghani2020navarro}, a standard parametrization of a spherically symmetric dark matter halo. 

The remainder of the paper is organized as follows. We first present the EFT framework and derive the 
RG equations for the gravitational couplings in the presence of the non-minimally coupled massive scalar 
field at one-loop order. Next we discuss the consistency of the RG equations with the 
Ward and Slavnov--Taylor identities. We then analyze the RG flow and the anomalous dimension near the 
non-Gaussian fixed point, and construct the corresponding effective gravitational interaction. Subsequently, 
we examine the resulting galactic rotation curves and compare them with those obtained from the NFW halo 
profile with Newtonian potential. Finally, we summarize our conclusions, limitations of the present work 
and future outlook.

\section{Low-energy effective field theory}
In this section, we introduce the tree-level theory of gravity coupled to a massive scalar field. We formulate the system within the framework of low-energy effective field theory and identify the interaction terms and vertices required for the subsequent perturbative calculations. The action describes a massive scalar field non-minimally coupled to gravity, with the gravitational sector governed by Einstein-Hilbert action. The action describing the entire system in $D$-dimensional 
spacetime can be expressed as
\begin{equation}\label{Eq. 2.1}
S = \frac{1}{16\pi G}\int \sqrt{-g}d^{D}x \ \mathcal{R} - \frac{1}{2}\int\sqrt{-g}d^{D}x
\ \left[g^{\mu\nu}\partial_{\mu}\phi \partial_{\nu}\phi + m^{2}\phi^{2} + \xi\mathcal{R}
\phi^{2}\right],
\end{equation}
where $\phi$ is the massive scalar field with mass $m$, $\mathcal{R}$ is the Ricci scalar
of the spacetime geometry, $g^{\mu\nu}$ is the inverse metric associated with spacetime and
$G$ is the Newton's Gravitational constant in $D$-dimension. Since we are interested in 
the low-energy theory of the above action, we may consider the following decomposition of
the metric tensor in terms of metric perturbation
\begin{equation}\label{Eq. 2.2}
g^{\mu\nu} = \eta^{\mu\nu} + \kappa h^{\mu\nu}, \ g_{\mu\nu} = \eta_{\mu\nu} - \kappa 
h_{\mu\nu} + \kappa^{2}h_{\mu\alpha}h_{ \ \nu}^{\alpha} + \ldots,
\end{equation}
where $\kappa^{2} = 16\pi G$ and $\eta_{\mu\nu} = \text{diag}(-1, 1, \ldots, 1)$ is the 
Minkowski metric with respect to which we consider the metric perturbation. In terms of
the above decomposition, we may decompose the action in (\ref{Eq. 2.1}) in the following 
manner
\begin{equation}\label{Eq. 2.3}
S = S_{h} + S_{\phi} + S_{3} + S_{4},
\end{equation}
where
\begin{equation}\label{Eq. 2.4}
\begin{split}
S_{h} & = \int d^{D}x \left[-\frac{1}{4}\partial_{\alpha}h_{\mu\nu}\partial^{\alpha}h^{\mu\nu}
+ \frac{1}{4}\partial_{\mu}h\partial^{\mu}h + \frac{1}{2}\partial_{\mu}h^{\mu\nu}(\partial^{\alpha}
h_{\nu\alpha} - \partial_{\nu}h)\right],\\
S_{\phi} & = - \frac{1}{2}\int d^{D}x \left[\partial_{\mu}\phi\partial^{\mu}\phi + m^{2}\phi^{2}
\right],\\
S_{3} & = - \frac{\kappa}{2}\int d^{D}x \ T_{\mu\nu}^{(\phi)}h^{\mu\nu},\\
S_{4} & = \frac{\kappa^{2}}{4}\int d^{D}x \left[\partial_{\mu}\phi\partial_{\nu}\phi h^{\mu\nu}
- \frac{1}{2}\left(h_{\mu\nu}h^{\mu\nu} + \frac{h^{2}}{2}\right)(\partial_{\alpha}\phi\partial^{\alpha}
\phi + m^{2}\phi^{2}) + \xi\phi^{2}h^{\mu\nu}\mathcal{D}_{\mu\nu\rho\sigma}h^{\rho\sigma}\right].
\end{split}
\end{equation}
In the above expressions, all the contractions between spacetime indices are done with respect to
the Minkowski spacetime about which we consider the metric perturbations. In the above expressions,
$T_{\mu\nu}^{(\phi)}$ is the energy-momentum tensor of the scalar field and it is essentially 
expressed as
\begin{equation}\label{Eq. 2.5}
T_{\mu\nu}^{(\phi)} = \partial_{\mu}\phi\partial_{\nu}\phi - \frac{1}{2}\eta_{\mu\nu}(\partial_{\alpha}
\phi\partial^{\alpha}\phi + m^{2}\phi^{2}) + \xi[\eta_{\mu\nu}\partial^{2}(\phi^{2}) - \partial_{\mu}
\partial_{\nu}\phi^{2}],
\end{equation}
and the Lichnerowicz operator is expressed as
\begin{equation}\label{Eq. 2.6}
\mathcal{D}_{\mu\nu\rho\sigma} = \frac{1}{2}\left(\eta_{\mu\nu}\eta_{\rho\sigma}\partial^{2} - \eta
_{\rho\sigma}\partial_{\mu}\partial_{\nu} - \eta_{\mu\nu}\partial_{\rho}\partial_{\sigma}
- \eta_{\mu(\rho}\eta_{\sigma)\nu}\partial^{2} + 2\partial_{(\mu}\eta_{\nu)(\rho}\partial_{\sigma)}
\right).
\end{equation}
In the above expressions, the parentheses around the indices denote the usual symmetrization 
of indices whereas $\partial^{2}$ is the d'Alembertian operator defined by $\partial^{2} = \eta^{\mu\nu}
\partial_{\mu}\partial_{\nu}$.
%
\begin{figure}[htbp]
    \centering
        \includegraphics[width = \linewidth]{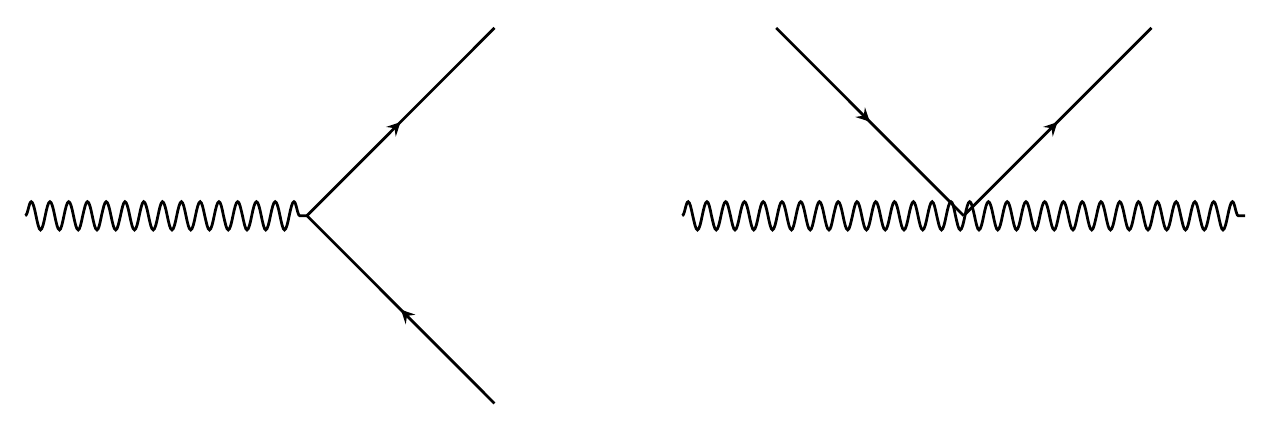}
        \caption{Tree-level Interaction vertices involving gravitons and scalar particles.}
    \label{fig:feynman_diagram}
\end{figure}
%
For the three-leg interaction vertex with $p_{1}$ being the 4-momentum of the incoming scalar particle
and $p_{2}$ being the 4-momentum of the outgoing scalar particle, the interaction vertex leads to
the assignment of the following mathematical factor in momentum space
\begin{equation}\label{Eq. 2.7}
\mathcal{V}_{2}^{\mu\nu} = - \frac{i}{2}\left[p_{1}^{\mu}p_{2}^{\nu} + p_{1}^{\nu}p_{2}^{\mu}
- \eta^{\mu\nu}(p_{1}\cdot p_{2} + m^{2}) - 2\xi[\eta^{\mu\nu}(p_{1} - p_{2})^{2} - (p_{1} - p_{2})
^{\mu}(p_{1} - p_{2})^{\nu}]\right].
\end{equation}
On the other hand, for the four-leg interaction vertex with $p$ being the 4-momentum of incoming and 
outgoing scalar particles and $k$ being the 4-momentum of the incoming and outgoing gravitons, the 
interaction vertex leads to the assignment of the following mathematical factor in momentum space
\begin{equation}\label{Eq. 2.8}
\begin{split}
\mathcal{V}_{4}^{\mu\nu\rho\sigma} & = \frac{i\kappa^{2}}{2}\Big[p^{\mu}p^{\nu}\eta^{\rho\sigma}
+ \eta^{\mu\nu}p^{\rho}p^{\sigma} - \frac{1}{2}(\eta^{\mu\nu}\eta^{\rho\sigma} + \eta^{\mu\rho}
\eta^{\nu\sigma} + \eta^{\mu\sigma}\eta^{\nu\rho})(p^{2} + m^{2})\\
 & - \xi k^{2}(P^{\mu\nu}P^{\rho\sigma} - P^{\mu\nu\rho\sigma})\Big],
\end{split}
\end{equation}
where
\begin{equation}\label{Eq. 2.9}
P^{\mu\nu} = \eta^{\mu\nu} - \frac{p^{\mu}p^{\nu}}{p^{2}}, \ P^{\mu\nu\rho\sigma} = P^{\mu(\rho}
P^{\sigma)\nu}.
\end{equation}
One may note that the following properties
\begin{equation}\label{Eq. 2.10}
P_{\mu\nu}P^{\mu\nu} = D - 1, \ P_{\mu\nu\rho\sigma}P^{\rho\sigma} = P_{\mu\nu}, \ P_{\mu\nu\alpha\beta}
P_{ \ \ \ \rho\sigma}^{\alpha\beta} = P_{\mu\nu\rho\sigma}.
\end{equation}

\section{Graviton self-energy}
\begin{figure}[htbp]
    \centering
    \includegraphics[width = \linewidth]{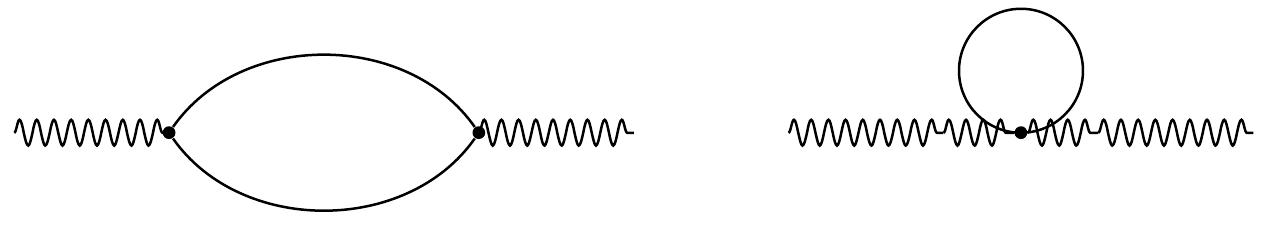}    
    \caption{One-Loop Feynman diagrams contributing to graviton self-energy.}
    \label{fig:graviton_self_energy_wavy}
\end{figure}

The aim of this section is to compute the 1-loop graviton self-energy correction due to matter-graviton
coupling. This essentially leads to the computation of wavefunction renormalization and mass renormalization
constant by identifying the coefficient of $1/\varepsilon$ in dimensional regularization with
$\varepsilon$ serving as the dimensional regulator. The above quantities are essential in obtaining the RG flow 
equations for all the coupling constants in the theory. At one-loop order, we obtain two
self-energy diagrams as shown in figure \ref{fig:graviton_self_energy_wavy} for the gravitons which we 
consider in this section. Here the 4-momentum associated with the graviton external legs are denoted
by $k$.
%
The left diagram of the figure \ref{fig:graviton_self_energy_wavy} is mathematically expressed as
\begin{equation}\label{Eq. 3.1}
\begin{split}
\mathcal{M}_{\mu\nu\rho\sigma}^{(3)}(k) & = \frac{1}{8}\int\frac{d^{D}p}{(2\pi)^{D}}(-i\kappa)^{2}
\frac{-i}{p^{2} + m^{2}}\frac{-i}{(p + k)^{2} + m^{2}}\\
 & \times \left[p_{\mu}(p + k)_{\nu} + p_{\nu}(p + k)_{\mu} - \eta_{\mu\nu}[p\cdot(p + k) + m^{2}] 
 - \xi k^{2}P_{\mu\nu}(k)\right]\\
 & \times\left[p_{\rho}(p + k)_{\sigma} + p_{\sigma}(p + k)_{\rho} - \eta_{\rho\sigma}[p\cdot(p + k)
 + m^{2}] - \xi k^{2}P_{\rho\sigma}(k)\right],
\end{split}
\end{equation}
whereas the tadpole diagram on the right panel of figure \ref{fig:graviton_self_energy_wavy} is
expressed as
\begin{equation}\label{Eq. 3.2}
\begin{split}
\mathcal{M}_{\mu\nu\rho\sigma}^{(4)}(k) & = \frac{1}{2}\int\frac{d^{D}p}{(2\pi)^{D}}
\frac{i\kappa^{2}}{2}\frac{-i}{p^{2} + m^{2}}\Big[p_{\mu}p_{\nu}\eta_{\rho\sigma} + p_{\rho}p_{\sigma}
\eta_{\mu\nu}\\
 & - \frac{1}{2}(p^{2} + m^{2})(\eta_{\mu\nu}\eta_{\rho\sigma} + \eta_{\mu\rho}\eta_{\nu\sigma} 
 + \eta_{\mu\sigma}\eta_{\nu\rho}) - \xi k^{2}(P_{\mu\nu}P_{\rho\sigma} - P_{\mu\nu\rho\sigma})\Big],
\end{split}
\end{equation}
according to the Feynman rules. Evaluating the integral in (\ref{Eq. 3.1}) (details can be found in 
Appendix \ref{App 1}), we obtain
\begin{equation}\label{Eq. 3.3}
\begin{split}
\mathcal{M}_{\mu\nu\rho\sigma}^{(3)}(k) & = i\frac{\kappa^{2}}{(4\pi)^{2}\varepsilon}\Bigg[\left(3m^{4} 
+ m^{2}k^{2} + \frac{1}{10}k^{4}\right)\mathcal{C}_{\mu\nu\rho\sigma}^{(4)}\\ 
 & - \frac{1}{2}\left(m^{4} + \frac{1}{30}k^{4}\right)(P_{\mu\nu}P_{\rho\sigma} + P_{\mu\nu}
 \omega_{\rho\sigma} + P_{\rho\sigma}\omega_{\mu\nu} + \omega_{\mu\nu}\omega_{\rho\sigma})\\
 & - \frac{1}{12}k^{2}\left(m^{2} + \frac{1}{5}k^{2}\right)(P_{\mu\nu}\omega_{\rho\sigma} 
 + P_{\rho\sigma}\omega_{\mu\nu} + 2\omega_{\mu\nu}\omega_{\rho\sigma})\\
 & - \frac{1}{2}\xi k^{2}\left(m^{2} + \frac{1}{6}k^{2}\right)(2P_{\mu\nu}P_{\rho\sigma} + P_{\mu\nu}
 \omega_{\rho\sigma} + P_{\rho\sigma}\omega_{\mu\nu})\\
 & + \frac{1}{4}m^{4}(P_{\mu\nu}P_{\rho\sigma} + P_{\mu\nu}\omega_{\rho\sigma} + P_{\rho\sigma}
 \omega_{\mu\nu} + \omega_{\mu\nu}\omega_{\rho\sigma})\\
 & + \frac{1}{2}\xi m^{2}k^{2}(2P_{\mu\nu}P_{\rho\sigma} + P_{\mu\nu}\omega_{\rho\sigma} 
 + P_{\rho\sigma}\omega_{\mu\nu}) + \xi^{2}k^{4}P_{\mu\nu}P_{\rho\sigma}\\
 & + \frac{1}{12}m^{2}k^{2}(P_{\mu\nu}\omega_{\rho\sigma} + P_{\rho\sigma}\omega_{\mu\nu} 
 + 2\omega_{\mu\nu}\omega_{\rho\sigma})\\
 & - \frac{1}{12}m^{2}k^{2}(P_{\mu\nu}P_{\rho\sigma} + P_{\mu\nu}\omega_{\rho\sigma} + P_{\rho\sigma}
 \omega_{\mu\nu} + \omega_{\mu\nu}\omega_{\rho\sigma})\\
 & + \frac{1}{6}\xi k^{4}(P_{\mu\nu}\omega_{\rho\sigma} + P_{\rho\sigma}\omega_{\mu\nu})
 - \frac{1}{12}\xi k^{4}(2P_{\mu\nu}P_{\rho\sigma} + P_{\mu\nu}\omega_{\rho\sigma} + P_{\rho\sigma}
 \omega_{\mu\nu})\\
 & + \frac{1}{30}k^{4}\omega_{\mu\nu}\omega_{\rho\sigma} - \frac{1}{60}k^{4}(P_{\mu\nu}\omega_{\rho
 \sigma} + P_{\rho\sigma}\omega_{\mu\nu} + 2\omega_{\mu\nu}\omega_{\rho\sigma})\\
 & + \frac{1}{120}k^{4}(P_{\mu\nu}P_{\rho\sigma} + P_{\mu\nu}\omega_{\rho\sigma} + P_{\rho\sigma}
 \omega_{\mu\nu} + \omega_{\mu\nu}\omega_{\rho\sigma})\\
 & - \frac{1}{12(D - 2)}k^{2}\left(m^{2} + \frac{k^{2}}{10}\right)(P_{\mu\nu}P_{\rho\sigma} - P_{\mu\nu}\omega_{\rho\sigma} - P_{\rho\sigma}\omega_{\mu\nu} + \omega_{\mu\nu}\omega_{\rho\sigma}\\
 & + P_{\mu\rho}\omega_{\nu\sigma} + P_{\mu\sigma}\omega_{\nu\rho} + P_{\nu\rho}\omega_{\mu\sigma}
 + P_{\nu\sigma}\omega_{\mu\rho})\Bigg],
\end{split}
\end{equation}
where $P$ and $\omega$ are the transverse and longitudinal projection operators made of 4-momentum $k$.
From the above expression, we obtain the following set of coefficients
\begin{equation}\label{Eq. 3.4}
\begin{split}
\omega_{\mu\nu}\omega_{\rho\sigma} & \rightarrow \kappa^{2}\left(\frac{m^{4}}{8} - \frac{k^{4}}{30}
\right)\\
P_{\mu\nu}\omega_{\rho\sigma} + P_{\rho\sigma}\omega_{\mu\nu} & \rightarrow - \kappa^{2}\left(
\frac{m^{4}}{8} + \frac{m^{2}k^{2}}{12} + \frac{k^{4}}{30}\right)\\
P_{\mu\rho}\omega_{\nu\sigma} + P_{\mu\sigma}\omega_{\nu\rho} + P_{\nu\rho}\omega_{\mu\sigma}
 + P_{\nu\sigma}\omega_{\mu\rho} & \rightarrow \kappa^{2}\left(\frac{m^{4}}{8} + \frac{m^{2}k^{2}}{24}
 + \frac{k^{4}}{240}\right)\\
P_{\mu\nu}P_{\rho\sigma} & \rightarrow \kappa^{2}\Bigg[-\left(\frac{m^{4}}{8} + \frac{m^{2}k^{2}}{12}
\right) + k^{4}\left(\xi^{2} - \frac{1}{3}\xi - \frac{1}{120}\right)\Bigg]\\
P_{\mu\nu\rho\sigma} & \rightarrow \kappa^{2}\left(\frac{m^{4}}{4} + \frac{m^{2}k^{2}}{12} 
+ \frac{k^{4}}{120}\right).
\end{split}
\end{equation}
Considering the 4-momentum $k$ independent terms, we find
\begin{equation}\label{Eq. 3.5}
\frac{m^{4}}{16}(\eta_{\mu\rho}\eta_{\nu\sigma} + \eta_{\mu\sigma}\eta_{\nu\rho} - \eta_{\mu\nu}
\eta_{\rho\sigma}).
\end{equation}
We will come back to it again. On the other hand, considering the tadpole diagram, we find
\begin{equation}\label{Eq. 3.6}
\mathcal{M}_{\mu\nu\rho\sigma}^{(4)}(k) = - \frac{i\kappa^{2}m^{2}}{4(4\pi)^{2}\varepsilon}
\left[\frac{2m^{2}}{D}\eta_{\mu\nu}\eta_{\rho\sigma} + \xi k^{2}(P_{\mu\nu}P_{\rho\sigma}
- P_{\mu\nu\rho\sigma})\right],
\end{equation}
where we used $D = 4 - 2\varepsilon$ dimensional regularization. 

Now introduce counterterm to our original action which is of the following form
\begin{equation}\label{Eq. 3.7}
S = \int\sqrt{-g}d^{4}x \ \Lambda \simeq \int d^{4}x \Lambda\left[1 + \frac{1}{2}h
+ \frac{1}{8}h^{2} - \frac{1}{4}h_{\mu\nu}h^{\mu\nu} + \ldots\right].
\end{equation}
Combining the momentum-independent contributions of the above-mentioned self-energy correction 
diagrams, we find the cosmological constant $\Lambda$ has to be of the following form
\begin{equation}\label{Eq. 3.8}
\Lambda = \frac{3}{2}\frac{m^{4}\kappa^{2}}{16\pi^{2}\varepsilon} 
\end{equation}
in order to renormalize the theory. Note that the $\Lambda$ term in the action produces
\begin{equation}\label{Eq. 3.9}
T_{\mu\nu}^{(\Lambda)}h^{\mu\nu} \sim \frac{3}{2}\frac{m^{4}\kappa^{2}}{16\pi^{2}\varepsilon}h,
\end{equation}
which naively suggest violation of transversality to which we come back later.

Since we are considering the low-energy effective field theory, the most general quadratic gravity
action that we can add to our action as a counterterm is of the following form
\begin{equation}\label{Eq. 3.10}
S_{Q} = \int\sqrt{-g}d^{4}x \left[\alpha\mathcal{R}^{2} + \beta \mathcal{R}_{\mu\nu}\mathcal{R}^{\mu\nu}
+ \gamma\mathcal{R}_{\mu\nu\rho\sigma}\mathcal{R}^{\mu\nu\rho\sigma}\right],
\end{equation}
which under low-energy expansion reduces to the following form
\begin{equation}\label{Eq. 3.11}
\begin{split}
S_{Q} & = \int d^{4}x\Big[-\frac{1}{2}b\Box h_{\mu\nu}\Box h^{\mu\nu} + b\Box h^{\mu\alpha}\partial_{\alpha}
\partial^{\beta}h_{\mu\beta} + \left(-\frac{1}{2}b + e\right)\partial_{\mu}\partial_{\alpha}h^{\mu\alpha}
\partial^{\nu}\partial^{\beta}h_{\nu\beta}\\
 & - 2e\partial_{\mu}\partial_{\nu}h^{\mu\nu}\Box h + e(\Box h)^{2}\Big].
\end{split}
\end{equation}
The above action reduces to a simplified form in momentum space
\begin{equation}\label{Eq. 3.12}
S_{Q} = \int \frac{d^{4}k}{(2\pi)^{4}}k^{4}h^{\mu}(k)h^{\rho\sigma}(-k)\left[-\frac{b}{2}P_{\mu\nu\rho\sigma}
+ e P_{\mu\nu}P_{\rho\sigma}\right].
\end{equation}
In the low-energy theory, we may also add terms associated with the propagation of massless spin-1, 
and two scalar modes into the action through the following projection operators
\begin{equation}\label{Eq. 3.13}
\begin{split}
\mathcal{P}_{\mu\nu\rho\sigma}^{(2)} & = P_{\mu\nu\rho\sigma} - \frac{1}{3}P_{\mu\nu}P_{\rho\sigma}\\
\mathcal{P}_{\mu\nu\rho\sigma}^{(1)} & = \frac{1}{2}(P_{\mu\rho}\omega_{\nu\sigma} + P_{\mu\sigma}
\omega_{\nu\rho} + P_{\nu\rho}\omega_{\mu\sigma} + P_{\nu\sigma}\omega_{\mu\rho})\\
\mathcal{P}_{\mu\nu\rho\sigma}^{(0)} & = \frac{1}{3}P_{\mu\nu}P_{\rho\sigma}\\
\mathcal{P}_{\mu\nu\rho\sigma}^{(0-w)} & = \omega_{\mu\nu}\omega_{\rho\sigma}.
\end{split}
\end{equation}
Considering the $k^{2}$ dependent terms from the self-energy correction, we find that the coefficient
associated with the projection tensor $\mathcal{P}_{\mu\nu\rho\sigma}^{(2)}$ is essentially given by
$\frac{m^{2}\kappa^{2}k^{2}}{12(4\pi)^{2}\varepsilon}$ which leads to the expression of the wavefunction renormalization constant of the graviton field in one-loop.
The rest of the terms can be canceled by choosing the appropriate counterterms for example $k^{4}$
related terms can be canceled by choosing suitable $b$ and $e$ coefficients in the quadratic gravity
action in (\ref{Eq. 3.12}). The other $m^{2}k^{2}$-dependent terms can be removed by adding propagation
terms of the form given in (\ref{Eq. 3.13}) or by considering the gauge-fixing terms in suitable form.

\section{Self-energy of scalar field}
\begin{figure}[htbp]
    \centering
    \includegraphics[width = 0.5\linewidth]{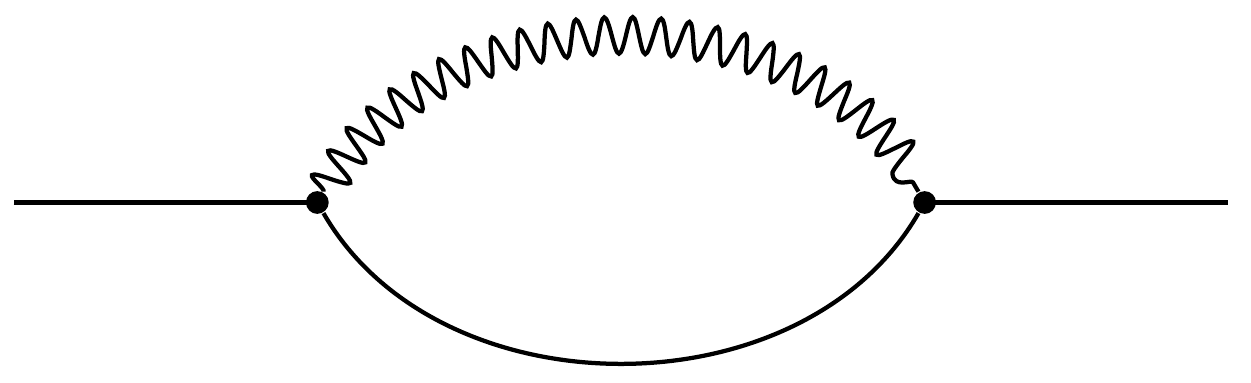}    
    \caption{One-loop Feynman diagram contributing to the scalar field self-energy through graviton exchange.}
    \label{fig:one_loop_graviton_self_energy}
\end{figure}

In this section, we evaluate the self-energy correction diagrams for the scalar matter field in order
to finally obtain the RG flow equations through the computation of wavefunction renormalization and
mass renormalization constants. Although there are two self-energy diagrams in this case, one of them
(associated with the graviton tadpole diagram) vanishes identically, and hence, we do not consider it
here. Therefore, we are left with a single diagram at one-loop level which is shown in figure \ref{fig:one_loop_graviton_self_energy}. Here the 4-momentum associated with the external scalar legs 
are denoted by $p$.
The graviton propagator in $D$ dimensional spacetime under de-Donder gauge-fixing can be expressed 
as
\begin{equation}\label{Eq. 4.1}
G_{\mu\nu\rho\sigma} = - \frac{i}{p^{2}}\left[\frac{1}{2}(\eta_{\mu\rho}\eta_{\nu\sigma} + \eta_{\mu
\sigma}\eta_{\nu\rho}) - \frac{1}{D - 2}\eta_{\mu\nu}\eta_{\rho\sigma}\right].
\end{equation}
As a consequence, the one-loop self-energy diagram in figure \ref{fig:one_loop_graviton_self_energy}
is mathematically expressed as
\begin{equation}\label{Eq. 4.2}
\begin{split}
\mathcal{M}_{\phi} & = \frac{\kappa^{2}}{8}\int\frac{d^{D}k}{(2\pi)^{D}}\left[p_{\mu}(p + k)_{\nu} 
+ p_{\nu}(p + k)_{\mu} - \eta_{\mu\nu}[p\cdot(p + k) + m^{2}] - 2\xi k^{2}P_{\mu\nu}\right]\\
 & \times \left[p_{\rho}(p + k)_{\sigma} + p_{\sigma}(p + k)_{\rho} - \eta_{\rho\sigma}[p\cdot(p + k) 
 + m^{2}] - 2\xi k^{2}P_{\rho\sigma}\right]\\
 & \times \left[\frac{1}{2}(\eta_{\mu\rho}\eta_{\nu\sigma} + \eta_{\mu\sigma}\eta_{\nu\rho})
 - \frac{1}{D - 2}\eta_{\mu\nu}\eta_{\rho\sigma}\right]\frac{1}{k^{2}[(p + k)^{2} + m^{2}]}.
\end{split}
\end{equation}
After carefully evaluating the above integral (details can be found in Appendix \ref{App 2}), we 
find the following result
\begin{equation}\label{Eq. 4.3}
\begin{split}
\mathcal{M}_{\phi} & = \frac{i\kappa^{2}}{16}\frac{1}{(4\pi)^{2}\varepsilon}\Bigg[(p^{2} + m^{2})
^{2}\left(\frac{24}{5}\xi^{2} - 5\xi\right) + m^{2}(p^{2} + m^{2})\left(\frac{12}{5}\xi^{2} - 20
\xi + 4\right)\\
 & + m^{4}\left(\frac{24}{5}\xi^{2} - 23\xi - 12\right)\Bigg],
\end{split}
\end{equation}
from which we may obtain the expressions of wavefunction and mass renormalization constants
after introducing a counterterm of the form $\Lambda_{\phi}(\Box\phi)^{2}$ in the action 
with $\Lambda_{\phi} = - \frac{\kappa^{2}}{16(4\pi)^{2}\varepsilon}\left(\frac{24}{5}\xi^{2} - 5\xi
\right)$. This can be seen as a part of possible terms that one might add in the low-energy effective
field due to the presence of higher derivative terms.

\section{One-loop interaction vertex}
\begin{figure}[htbp]
    \centering
    \includegraphics[width = 0.5\linewidth]{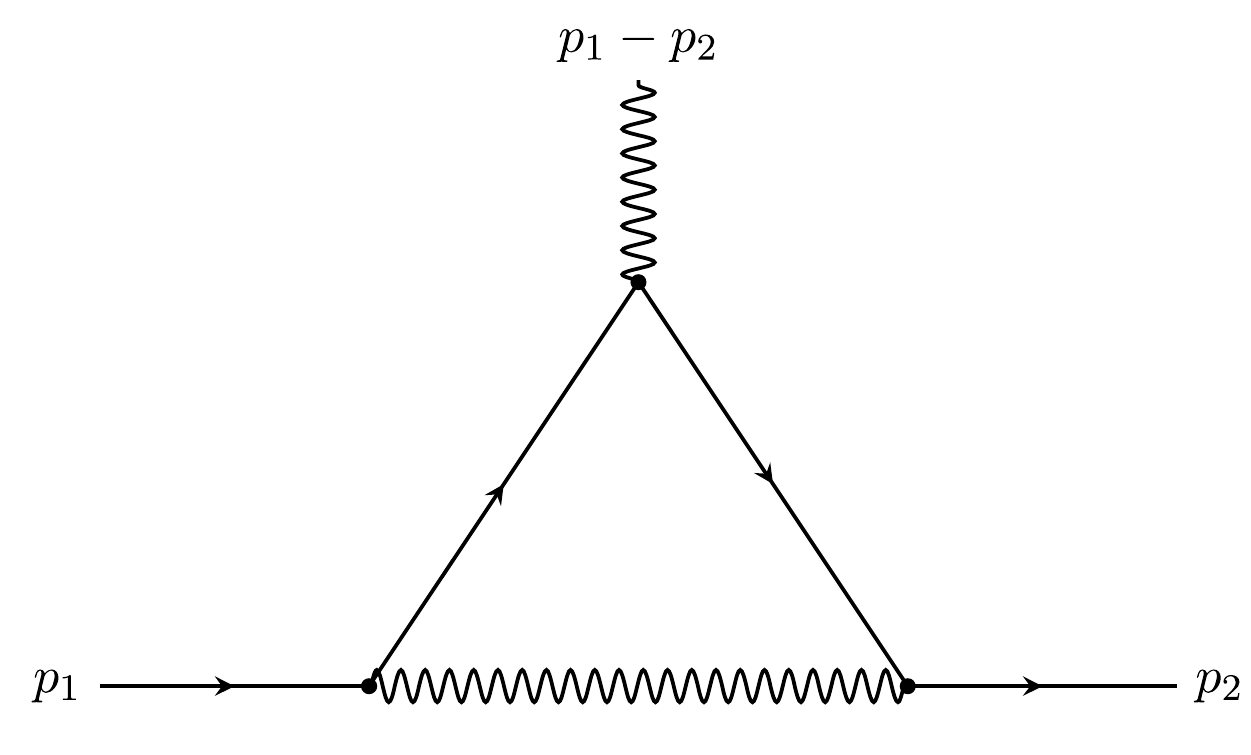}    
    \caption{One-loop triangle correction to the graviton-scalar interaction vertex.}
    \label{fig:diagram_triangle}
\end{figure}

\begin{figure}[htbp]
    \centering
    \includegraphics[width = 0.5\linewidth]{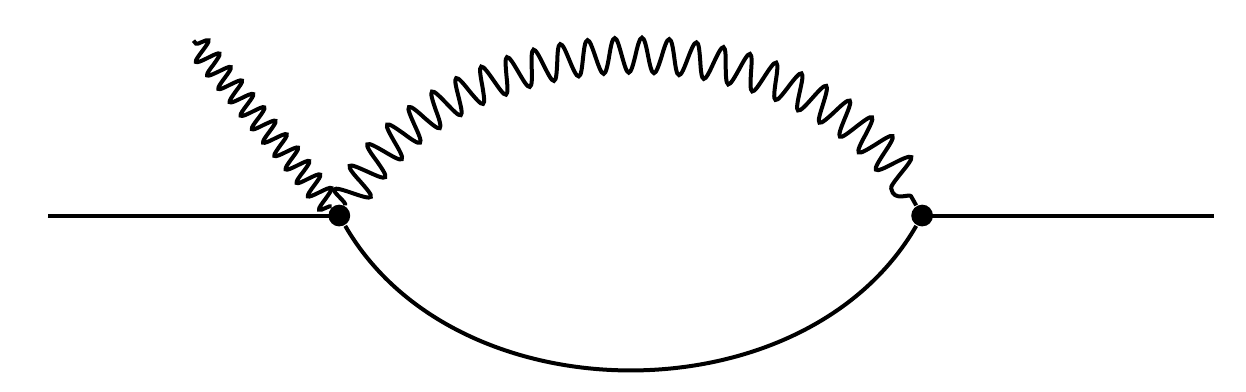}   
    \caption{One-loop sunset correction to the graviton-scalar interaction vertex.}
    \label{fig:scalar_photon_graviton}
\end{figure}

In this section, we look at the one-loop quantum correction to the 3-point interaction 
vertex in the theory which will later be used in obtaining the RG flow equation associated with the couplings
$\kappa$ and $\xi$ of the theory. There are two such diagrams at one-loop level which are shown in figures
\ref{fig:diagram_triangle} and \ref{fig:scalar_photon_graviton}. The 4-momentum of the external legs in the
triangle diagram are shown explicitly. In the second figure, the 4-momentum of the right external leg is 
$Q$ whereas the 4-momentum of the graviton external leg on left is denoted by $2Q$ which is the transfer
4-momentum in both diagrams. First we consider the triangle diagram as shown in figure \ref{fig:diagram_triangle}. The amplitude of this loop diagram according to the Feynman rules can be expressed as
%
%
\begin{equation}\label{Eq. 5.1}
\begin{split}
\mathcal{M}_{1}^{(I)} & = - \frac{\kappa^{3}}{16}\int\frac{d^{D}k}{(2\pi)^{D}}\frac{1}{k^{2}
[(p_{1} + k)^{2} + m^{2}][(p_{2} + k)^{2} + m^{2}]}\\
 & \times \left[p_{1\alpha}(p_{1} + k)_{\beta} + p_{1\beta}(p_{1} + k)_{\alpha} - \eta_{\alpha\beta}
 [p_{1}\cdot(p_{1} + k) + m^{2}] - 2\xi[\eta_{\alpha\beta}k^{2} - k_{\alpha}k_{\beta}]\right]\\
 & \times \left[p_{2\rho}(p_{2} + k)_{\sigma} + p_{2\sigma}(p_{2} + k)_{\rho} - \eta_{\rho\sigma}
 [p_{2}\cdot(p_{2} + k) + m^{2}] - 2\xi[\eta_{\rho\sigma}k^{2} - k_{\rho}k_{\sigma}]\right]\\
 & \times (\eta^{\alpha\rho}\eta^{\beta\sigma} + \eta^{\alpha\sigma}\eta^{\beta\rho} - \eta^{\alpha
 \beta}\eta^{\rho\sigma})\\
 & \times\Big[(p_{1} + k)_{\mu}(p_{2} + k)_{\nu} + (p_{1} + k)_{\nu}(p_{2} + k)_{\mu} - \eta_{\mu\nu}
 [(p_{1} + k)\cdot(p_{2} + k) + m^{2}]\\
 & - 2\xi[\eta_{\mu\nu}(p_{1} - p_{2})^{2} - (p_{1} - p_{2})_{\mu}(p_{1} - p_{2})_{\nu}]\Big].
\end{split}
\end{equation}
Considering the center of mass frame in which $p_{1} = Q, \ p_{2} = - Q$ where $Q^{2} = - m^{2}$,
the above expression reduces to
\begin{equation}\label{Eq. 5.2}
\begin{split}
\mathcal{M}_{1}^{(I)} & = - \frac{\kappa^{3}}{8}\int\frac{d^{D}k}{(2\pi)^{D}}\frac{1}{k^{2}[(k + Q)^{2}
 + m^{2}][(k - Q)^{2} + m^{2}]}\\
 & \times\left[2Q_{\alpha}Q_{\beta} + k_{\alpha}Q_{\beta} + k_{\beta}Q_{\alpha} - \eta_{\alpha\beta}
 Q\cdot k - 2\xi(\eta_{\alpha\beta}k^{2} - k_{\alpha}k_{\beta})\right]\\
 & \times\left[2Q_{\rho}Q_{\sigma} - k_{\rho}Q_{\sigma} - k_{\sigma}Q_{\rho} - \eta_{\rho\sigma}
 Q\cdot k - 2\xi(\eta_{\rho\sigma}k^{2} - k_{\rho}k_{\sigma})\right]\\
 & \times (\eta^{\alpha\rho}\eta^{\beta\sigma} + \eta^{\alpha\sigma}\eta^{\beta\rho} - \eta^{\alpha
 \beta}\eta^{\rho\sigma})\\
 & \times\left[k_{\mu}k_{\nu} - Q_{\mu}Q_{\nu} - \frac{1}{2}\eta_{\mu\nu}[k^{2} - Q^{2} - m^{2}]
 - 4\xi[\eta_{\mu\nu}Q^{2} - Q_{\mu}Q_{\nu}]\right].
\end{split}
\end{equation}
After carefully evaluating the above integral (details can be found in Appendix \ref{App 3}), we find
\begin{equation}\label{Eq. 5.3}
\begin{split}
\mathcal{M}_{1}^{(I)} & = \frac{8i\kappa^{3}}{(4\pi)^{2}\varepsilon}\left[\left(Q^{4}\eta_{\mu\nu} - Q^{2}Q_{\mu}Q_{\nu}\right)\left(\frac{1}{24} + \frac{3\xi^{2}}{20}\right) - \frac{1}{8}
Q^{2}Q_{\mu}Q_{\nu} - \frac{3\xi^{2}}{4}Q^{2}Q_{\mu}Q_{\nu}\right]\\
 & - \frac{4i\kappa^{3}}{16\pi^{2}\varepsilon}(1 - 4\xi)(1 + 3\xi^{2})Q^{2}(Q^{2}\eta_{\mu\nu}
 - Q_{\mu}Q_{\nu}).
\end{split}
\end{equation}
In order to consider the next diagram, we express the 4-point interaction vertex for arbitrary
incoming and outgoing momenta
\begin{equation}\label{Eq. 5.4}
\begin{split}
\mathcal{V}_{\mu\nu\rho\sigma}^{(4)}(p_{1}, p_{2}; k_{1}, k_{2}) & = i\Bigg[a\Big[\frac{1}{4}
\eta_{\mu\nu}(p_{1\rho}p_{2\sigma} + p_{1\sigma}p_{2\rho}) + \frac{1}{4}\eta_{\rho\sigma}
(p_{1\mu}p_{2\nu} + p_{1\nu}p_{2\mu})\\
 & - \frac{1}{4}(m^{2} + p_{1}\cdot p_{2})(\eta_{\mu\nu}\eta_{\rho\sigma} - \eta_{\mu\rho}
 \eta_{\nu\sigma} - \eta_{\mu\sigma}\eta_{\nu\rho})\Big]\\
 & + b\xi\Big[-\eta_{\mu\nu}\eta_{\rho\sigma}(k_{1}^{2} + k_{2}^{2}) + \eta_{\rho\sigma}
 (k_{1\mu}k_{2\nu} + k_{2\mu}k_{1\nu}) + \eta_{\mu\nu}(k_{1\rho}k_{1\sigma} + k_{2\rho}
 k_{2\sigma})\\
 & + \frac{1}{2}(\eta_{\mu\rho}\eta_{\nu\sigma} + \eta_{\mu\sigma}\eta_{\nu\rho})(k_{1}^{2}
 + k_{2}^{2}) - \frac{1}{2}(k_{1\mu}k_{1\sigma}\eta_{\nu\rho} + k_{1\mu}k_{1\rho}\eta_{\nu
 \sigma}\\
 & - k_{1\nu}k_{1\sigma}\eta_{\mu\rho} + k_{1\nu}k_{1\rho}\eta_{\mu\sigma}) + (k_{1}\leftrightarrow 
 k_{2})\Big]\Bigg],
\end{split}
\end{equation}
where $a = - \frac{1}{2}, \ b = - \frac{1}{2}$. Again considering the center of mass frame with
same set of values of $p_{1,2}$ in terms of $Q$, the amplitude of the figure \ref{fig:scalar_photon_graviton} 
can be expressed as
\begin{equation}\label{Eq. 5.5}
\begin{split}
\mathcal{M}_{2}^{(I)} & = \kappa^{3}\int\frac{d^{D}k}{(2\pi)^{D}}\mathcal{V}_{\mu\nu\rho\sigma}^{(4)}
(\eta^{\rho\alpha}\eta^{\sigma\beta} + \eta^{\rho\beta}\eta^{\sigma\alpha} - \eta^{\rho\sigma}
\eta^{\alpha\beta})S_{\alpha\beta}\frac{1}{k^{2}[(k + Q)^{2} + m^{2}]}\\
 & = \kappa^{3}\int\frac{d^{D}k}{(2\pi)^{D}}\frac{1}{k^{2}[(k + Q)^{2} + m^{2}]}\mathcal{V}_{\mu\nu
 \rho\sigma}^{(4)}(2S^{\rho\sigma} - \eta^{\rho\sigma}S),
\end{split}
\end{equation}
where $S$ is the trace of $S_{\mu\nu}$ and
\begin{equation}\label{Eq. 5.6}
\begin{split}
S_{\mu\nu} & = S_{\mu\nu}^{(0)} + \xi S_{\mu\nu}^{(1)}\\
S^{(0)\rho\sigma} & = 2Q^{\rho}Q^{\sigma} + Q^{\rho}k^{\sigma} + Q^{\sigma}k^{\rho} - (Q\cdot k)
\eta^{\rho\sigma}\\
S^{(1)\rho\sigma} & = - 2(k^{2}\eta^{\rho\sigma} - k^{\rho}k^{\sigma})\\
S^{(0)} & = 2Q^{2} - 2Q\cdot k, \ S^{(1)} = - 6k^{2}. 
\end{split}
\end{equation}
After carefully evaluating the above integral (details can be found in Appendix \ref{App 4}), we 
find
\begin{equation}\label{Eq. 5.7}
\begin{split}
\mathcal{M}_{2}^{(I)} & = \frac{i\kappa^{3}}{(4\pi)^{2}\varepsilon}\Bigg[2b\xi^{2}\Big[-16Q^{2}\left(
Q^{2}\eta_{\mu\nu} - Q_{\mu}Q_{\nu}\right) + \frac{1}{2}Q^{2}\left(Q^{2}\eta_{\mu\nu} - Q_{\mu}
Q_{\nu}\right)\\
 & + \frac{4}{3}Q^{2}\left(Q^{2}\eta_{\mu\nu} - Q_{\mu}Q_{\nu}\right) - \frac{3}{2}Q^{2}Q_{\mu}
 Q_{\nu}\Big] + 2b\xi\left[9Q^{2}\left(Q^{2}\eta_{\mu\nu} - Q_{\mu}Q_{\nu}\right) + Q^{2}Q_{\mu}
 Q_{\nu}\right]\\
 & + a\xi\left[\left(Q^{2}\eta_{\mu\nu} - Q_{\mu}Q_{\nu}\right)Q^{2}\left(-1 - \frac{1}{4}
 - \frac{2}{3}\right) + Q^{2}Q_{\mu}Q_{\nu}\left(-4 - \frac{1}{4}\right)\right]\\
 & + \left(\frac{1}{4}Q^{4}\eta_{\mu\nu} - 2Q^{2}Q_{\mu}Q_{\nu}\right) - aQ^{2}Q_{\mu}Q_{\nu}
 \Bigg].
\end{split}
\end{equation}
Now considering the total contribution $2\mathcal{M}_{1}^{(I)} + \mathcal{M}_{2}^{(I)}$, we obtain
the longitudinal contribution $\frac{9}{8}Q^{2}Q_{\mu}Q_{\nu}$ in linear order in $\xi$ whereas the
longitudinal contribution in $\mathcal{O}(\xi^{0})$ is given by $-\frac{5}{4}Q^{2}Q_{\mu}Q_{\nu}$
(upto an overall multiplication factor of $\frac{i\kappa^{3}}{16\pi^{2}\varepsilon}$). In the next 
section, we discuss the consequences of gauge invariance in perturbative gravity and the consistency 
in finding the above-mentioned longitudinal contribution for off-shell interaction vertices where 
$Q^{2}\neq 0$ and $2Q^{\mu}$ being the transfer 4-momentum of the outgoing external graviton leg.

\section{Perturbative Gravity around Minkowski spacetime}
In this section, we investigate perturbative quantum gravity around Minkowski spacetime, with 
particular emphasis on the role of diffeomorphism invariance and its associated BRST symmetry. 
By constructing the gauge-fixed action and deriving the corresponding Slavnov–Taylor identities, 
we establish the symmetry constraints that must be respected by the quantum effective action 
and its correlation functions. These identities provide an important framework for examining 
the internal consistency of perturbative calculations and, in particular, for validating the 
RG flow equations derived within our approach. To this end, we consider the Ward identity 
associated with the graviton–scalar interaction vertex and examine whether the contributions 
obtained from loop corrections satisfy the expected relations between interaction vertices and 
inverse matter propagators. The agreement between the two sides of this identity at different 
orders in the gauge parameter provides a non-trivial consistency check of our calculations and 
supports the reliability of the resulting RG flow equations.
\subsection{Perturbative Expansion and BRST Transformations}
Here, we are considering a gravitational theory expanded around flat Minkowski spacetime with metric
being
\begin{equation}\label{Eq. 6.1}
g_{\mu\nu} = \eta_{\mu\nu} + \kappa h_{\mu\nu}, \ \kappa^{2} = 16\pi G.
\end{equation}
Under an infinitesimal diffeomorphism $x^{\mu}\rightarrow x^{\mu} + \xi^{\mu}(x)$, the metric
transforms according to
\begin{equation}\label{Eq. 6.2}
\delta_{\xi}g_{\mu\nu} = \nabla_{\mu}\xi_{\nu} + \nabla_{\nu}\xi_{\mu}.
\end{equation}
Consequently in terms of metric perturbation $h_{\mu\nu}$, we find
\begin{equation}\label{Eq. 6.3}
\delta_{\xi}h_{\mu\nu} = \frac{1}{\kappa}(\partial_{\mu}\xi_{\nu} + \partial_{\nu}\xi_{\mu})
+ \mathcal{O}(h).
\end{equation}
It is convenient to introduce the BRST transformation. The diffeomorphism parameter is now replaced
by the anti-commuting ghost field $c^{\mu}$. The BRST operator $s$ is nil potent which means
$s^{2} = 0$. The BRST transformation of the metric is given by
\begin{equation}\label{Eq. 6.4}
\delta g_{\mu\nu} = \mathcal{L}_{c}g_{\mu\nu} = c^{\rho}\partial_{\rho}g_{\mu\nu} + g_{\rho\nu}
\partial_{\mu}c^{\rho} + g_{\mu\rho}\partial_{\nu}c^{\rho},
\end{equation}
which leads to the following operation on the metric perturbations
\begin{equation}\label{Eq. 6.5}
s h_{\mu\nu} = \frac{1}{\kappa}(\partial_{\mu}c_{\nu} + \partial_{\nu}c_{\mu}) + c^{\rho}
\partial_{\rho}h_{\mu\nu} + h_{\rho\nu}\partial_{\mu}c^{\rho} + h_{\mu\rho}\partial_{\nu}
c^{\rho}.
\end{equation}
The ghost field transforms as
\begin{equation}\label{Eq. 6.6}
sc^{\mu} = c^{\rho}\partial_{\rho}c^{\mu}.
\end{equation}
Now we introduce antighost field $\bar{c}_{\mu}$ and the Nakanishi-Lautrup field $B_{\mu}$
which transform as
\begin{equation}\label{Eq. 6.7}
s\bar{c}_{\mu} = B_{\mu}, \ sB_{\mu} = 0.
\end{equation}

\subsection{Gauge fixing and BRST action}
Let the gauge-fixing function be denoted by $\mathcal{F}_{\mu}[h]$. For example,
in the linearised de Donder gauge, the gauge fixing function is defined as $F_{\mu}$ where
\begin{equation}\label{Eq. 6.8}
F_{\mu} = \partial^{\nu}h_{\mu\nu} - \frac{1}{2}\partial_{\mu}h, \ h = \eta^{\mu\nu}h_{\mu\nu}.
\end{equation}
The gauge-fixing and ghost action can be written as a BRST exact functional
\begin{equation}\label{Eq. 6.9}
S_{\text{gf} + \text{gh}} = s\Psi,
\end{equation}
where
\begin{equation}\label{Eq. 6.10}
\Psi = \int d^{4}x \ \bar{c}^{\mu}\left(F_{\mu} + \frac{\alpha}{2}B_{\mu}\right).
\end{equation}
Thus, we find
\begin{equation}\label{Eq. 6.11}
S_{\text{gf} + \text{gh}} = \int d^{4}x \left(B^{\mu}F_{\mu} + \frac{\alpha}{2}B_{\mu}B^{\mu}
- \bar{c}^{\mu}sF_{\mu}\right).
\end{equation}
After eliminating $B_{\mu}$ through its algebraic relation
\begin{equation}\label{Eq. 6.12}
B_{\mu} = -\frac{1}{\alpha}F_{\mu},
\end{equation}
we obtain
\begin{equation}\label{Eq. 6.13}
S_{\text{gf} + \text{gh}} = \int d^{4}x \left(- \frac{1}{2\alpha}F_{\mu}F^{\mu} - \bar{c}^{\mu}
sF_{\mu}\right).
\end{equation}
It is important to note that the gauge-fixing plus ghost action is BRST invariant
\begin{equation}\label{Eq. 6.14}
\begin{split}
sS_{\text{gf} + \text{gh}} & = \int d^{4}x \left(-\frac{1}{\alpha}F_{\mu}sF^{\mu} - s\bar{c}^{\mu}
sF_{\mu}\right) = \int d^{4}x \left(-\frac{1}{\alpha}F_{\mu}sF^{\mu} - s\bar{c}^{\mu}B_{\mu}
\right)\\
 & = \int d^{4}x \left(-\frac{1}{\alpha}F_{\mu}sF^{\mu} + \frac{1}{\alpha}F_{\mu}sF^{\mu}\right) 
 = 0.
\end{split}
\end{equation}
Since the canonical gravitational action is diffeomorphism invariant $s S_{\text{grav}} = 0$,
the complete gauge-fixing action satisfies
\begin{equation}\label{Eq. 6.15}
s S_{\text{tot}} = 0, \ S_{\text{tot}} = S_{\text{grav}} + S_{\text{gf} + \text{gh}}.
\end{equation}

\subsection{Functional integral}
The generating functional is expressed as
\begin{equation}\label{Eq. 6.16}
\mathcal{Z}[J, K] = \int\mathcal{D}h \ \mathcal{D}c \ \mathcal{D}\bar{c} \ \mathcal{D}B \ 
e^{i[S_{\text{tot}} + S_{\text{ext}} + S_{J}]},
\end{equation}
where
\begin{equation}\label{Eq. 6.17}
S_{J} = \int d^{4}x \Big[J^{\mu\nu}h_{\mu\nu} + \bar{\eta}_{\mu}c^{\mu} + \eta^{\mu}\bar{c}_{\mu}
+ J_{B}^{\mu}B_{\mu}\Big],
\end{equation}
whereas $S_{\text{ext}}$ contains sources for the non-linear BRST transformations
\begin{equation}\label{Eq. 6.18}
S_{\text{ext}} = \int d^{4}x \ \left[K^{\mu\nu}sh_{\mu\nu} + L_{\mu}sc^{\mu}\right].
\end{equation}
The generating functional can therefore be written as
\begin{equation}\label{Eq. 6.19}
\begin{split}
\mathcal{Z}[J, K, L] & = \int\mathcal{D}\Phi \ \exp\Bigg[i\Big[S_{\text{tot}}[\Phi]
+ \int d^{4}x(J^{\mu\nu}h_{\mu\nu} + \bar{\eta}_{\mu}c^{\mu} + \eta^{\mu}\bar{c}_{\mu}
+ J_{B}^{\mu}B_{\mu})\\
 & + \int d^{4}x (K^{\mu\nu}sh_{\mu\nu} + L_{\mu}sc^{\mu})\Big]\Bigg],
\end{split}
\end{equation}
where
\begin{equation}\label{Eq. 6.20}
\mathcal{D}\Phi = \mathcal{D}h \ \mathcal{D}c \ \mathcal{D}\bar{c} \ \mathcal{D}B.
\end{equation}

\subsection{Slavnov-Taylor identity}
Now let us consider the BRST change of variables in the functional integral
\begin{equation}\label{Eq. 6.21}
\Phi \rightarrow\Phi + \lambda s\Phi,
\end{equation}
where $\lambda$ is a constant Grassmann parameter. Assuming that the functional measure
is Grassmann invariant $s\mathcal{D}\Phi = 0$ and using $sS_{\text{tot}} = 0$, the change
of variables gives
\begin{equation}\label{Eq. 6.22}
0 = \int\mathcal{D}\Phi \ s \ e^{i(S_{\text{tot}} + S_{\text{ext}} + S_{J})} = 
\int\mathcal{D}\Phi \left[J^{\mu\nu}sh_{\mu\nu} + \bar{\eta}_{\mu}sc^{\mu} + \eta_{\mu}
B^{\mu}\right]e^{i(S_{\text{tot}} + S_{\text{ext}} + S_{J})},
\end{equation}
as a result of which we obtain
\begin{equation}\label{Eq. 6.23}
\langle J^{\mu\nu}sh_{\mu\nu} + \bar{\eta}_{\mu}sc^{\mu} + \eta_{\mu}B^{\mu}\rangle = 0,
\end{equation}
Since the non-linear BRST transformations can be generated through functional derivatives
\textit{w.r.t} $K^{\mu\nu}$ and $L_{\mu}$, we may write
\begin{equation}\label{Eq. 6.24}
\left(\frac{1}{i}J^{\mu\nu}\frac{\delta}{\delta K^{\mu\nu}} - \frac{1}{i}\bar{\eta}_{\mu}
\frac{\delta}{\delta L_{\mu}} + \frac{1}{i}\eta^{\mu}\frac{\delta}{\delta J_{B}^{\mu}}
\right)\mathcal{Z} = 0.
\end{equation}
The above relation is known as the Slavnov-Taylor identity for the generating functional.
Equivalently, defining the generating functional of connected correlation functions
\begin{equation}\label{Eq. 6.25}
W[J, K, L] = -i\log\mathcal{Z}[J, K, L],
\end{equation}
one obtains
\begin{equation}\label{Eq. 6.26}
J^{\mu\nu}\frac{\delta W}{\delta K^{\mu\nu}} - \bar{\eta}_{\mu}\frac{\delta W}{\delta L_{\mu}} 
+ \eta^{\mu}\frac{\delta W}{\delta J_{B}^{\mu}} = 0.
\end{equation}

\subsection{Slavnov-Taylor identity for the effective action}
The classical fields (VEVs in presence of sources) are defined by
\begin{equation}\label{Eq. 6.27}
h_{\mu\nu} = \frac{\delta W}{\delta J^{\mu\nu}}, \ c^{\mu} = \frac{\delta W}{\delta\bar{\eta}_{\mu}}, 
\ \bar{c}_{\mu} = - \frac{\delta W}{\delta\eta^{\mu}}, \ B_{\mu} = \frac{\delta W}{\delta J_{B}^{\mu}}.
\end{equation}
The one-particle irreducible or 1PI effective action can be obtained through the Legendre
transformation
\begin{equation}\label{Eq. 6.28}
\Gamma[h, c, \bar{c}, B; K, L] = W - \int d^{4}x \left[J^{\mu\nu}h_{\mu\nu} + \bar{\eta}_{\mu}c^{\mu}
+ \bar{c}^{\mu}\eta_{\mu} + J_{B}^{\mu}B_{\mu}\right].
\end{equation}
The Legendre transformation gives
\begin{equation}\label{Eq. 6.29}
J^{\mu\nu} = - \frac{\delta\Gamma}{\delta h_{\mu\nu}}, \ \bar{\eta}_{\mu} = \frac{\delta\Gamma}{\delta 
c^{\mu}}, \ \eta^{\mu} = - \frac{\delta\Gamma}{\delta \bar{c}_{\mu}}, \ J_{B}^{\mu} = - \frac{\delta
\Gamma}{\delta B_{\mu}}.
\end{equation}
Substitution of the above relations into Slavnov-Taylor identity leads to the Slavnov-Taylor identity
for the effective action
\begin{equation}\label{Eq. 6.30}
S(\Gamma) = \int d^{4}x\left[\frac{\delta\Gamma}{\delta h_{\mu\nu}}\frac{\delta W}{\delta K^{\mu\nu}}
+ \frac{\delta\Gamma}{\delta c^{\mu}}\frac{\delta W}{\delta L_{\mu}} + B_{\mu}\frac{\delta\Gamma}{\delta
\bar{c}_{\mu}}\right].
\end{equation}
Using the following relations
\begin{equation}\label{Eq. 6.31}
\frac{\delta W}{\delta K^{\mu\nu}} = \frac{\delta\Gamma}{\delta K^{\mu\nu}}, \ \frac{\delta W}{\delta 
L_{\mu}} = \frac{\delta\Gamma}{\delta L_{\mu}},
\end{equation}
the expression in (\ref{Eq. 6.30}) reduces to the following
\begin{equation}\label{Eq. 6.32}
S(\Gamma) = \int d^{4}x\left[\frac{\delta\Gamma}{\delta h_{\mu\nu}}\frac{\delta\Gamma}{\delta K^{\mu\nu}}
+ \frac{\delta\Gamma}{\delta c^{\mu}}\frac{\delta\Gamma}{\delta L_{\mu}} + B_{\mu}\frac{\delta\Gamma}{
\delta\bar{c}_{\mu}}\right].
\end{equation}
This is known as the gravitational Slavnov-Taylor identity.

\subsection{Linearised Slavnov-Taylor identity}
For perturbative computations around Minkowski spacetime, the BRST transformation can be expanded in
powers of $\kappa h_{\mu\nu}$:
\begin{equation}\label{Eq. 6.33}
s h_{\mu\nu} = \frac{1}{\kappa}(\partial_{\mu}c_{\nu} + \partial_{\nu}c_{\mu}) + \mathcal{O}(hc).
\end{equation}
At tree level, the Slavnov-Taylor identity reduces to the linearised BRST relation
\begin{equation}\label{Eq. 6.34}
s h_{\mu\nu}^{(0)} = \frac{1}{\kappa}(\partial_{\mu}c_{\nu} + \partial_{\nu}c_{\mu}).
\end{equation}
The corresponding linearised gauge invariance of the quadratic Einstein-Hilbert action implies
\begin{equation}\label{Eq. 6.35}
\partial^{\mu}\frac{\delta S_{EH}^{(2)}}{\delta h^{\mu\nu}} = 0,
\end{equation}
which in momentum space reduces to the following form
\begin{equation}\label{Eq. 6.36}
p^{\mu}\Gamma_{\mu\nu\rho\sigma}^{(0)}(p) = 0,
\end{equation}
for the gauge-invariant part of the inverse propagator.

\subsection{Ward identity for correlation functions}
The Slavnov-Taylor identity generates relations between Green's functions by taking functional
derivatives with respect to sources and subsequently setting all fields and external sources 
to zero.

For a scalar field $\phi$, transforming as scalar under diffeomorphisms
\begin{equation}\label{Eq. 6.37}
s\phi = c^{\mu}\partial_{\mu}\phi .
\end{equation}
The associated action contains
\begin{equation}\label{Eq. 6.38}
S_{\text{ext}}\supset\int d^{4}x \ K_{\phi}s\phi = \int d^{4}x \ K_{\phi}c^{\mu}\partial_{\mu}\phi.
\end{equation}
Therefore, in this case, the complete Slavnov-Taylor identity becomes
\begin{equation}\label{Eq. 6.39}
S(\Gamma) = \int d^{4}x \ \left(\frac{\delta\Gamma}{\delta h_{\mu\nu}}\frac{\delta\Gamma}{\delta
K^{\mu\nu}} + \frac{\delta\Gamma}{\delta c^{\mu}}\frac{\delta\Gamma}{\delta L_{\mu}} + 
\frac{\delta\Gamma}{\delta\phi}\frac{\delta\Gamma}{\delta K_{\phi}} + B_{\mu}\frac{\delta\Gamma}
{\delta\bar{c}_{\mu}}\right) = 0.
\end{equation}
The above particular form is useful for deriving identities involving graviton-matter interaction
vertices.

Consider a 1PI vertex containing one graviton and two scalar external legs, denoted by $\Gamma_{\mu\nu}
(p; q_{1}, q_{2})$ where the momentum conservation is $p - q_{1} + q_{2} = 0$. At the level of gauge
invariant matter effective action, and infinitesimal diffeomorphism implies a Ward identity of the
schematic form
\begin{equation}\label{Eq. 6.40}
p^{\mu}\Gamma_{\mu\nu}(p; q_{1}, q_{2}) = \textbf{terms proportional to the inverse matter propagator},
\end{equation}
which for the case of scalar field reduces to the following form
\begin{equation}\label{Eq. 6.41}
p^{\mu}\Gamma_{\mu\nu}(p; q_{1}, q_{2}) = \kappa[q_{2}^{\nu}S^{(2)}(q_{2}) - q_{1}^{\nu}S^{(2)}(q_{1})],
\end{equation}
where $S^{(2)}(q)$ is the full inverse scalar propagator. 

For $\mathcal{O}(\xi^{0})$, taking $- q_{2} = q_{1} = Q$, we find that the left hand
side of the above equation is proportional to $-\frac{3}{4}\kappa^{3}m^{2}Q^{\nu}$. This contribution follows from 
the loop corrections to the interaction vertex and the energy-momentum tensor contribution associated with $\Lambda$
cosmological constant counter term. The right hand side yields the same result when $Q^{2} = - 
m^{2}$ is used. The proportional factor here is nothing but $\frac{1}{16\pi^{2}\varepsilon}$. Similarly, for $\mathcal{O}(\xi)$ we find the left hand side is proportional to $- \frac{9}{8}\kappa^{3}
m^{2}Q^{\nu}$ which matches with $(\mathcal{Z}_{\phi} - \mathcal{Z}_{m^{2}})\kappa$ at this order.
However, at $\mathcal{O}(\xi^{2})$, both sides of (\ref{Eq. 6.41}) vanish identically.
This provides a consistency check of the calculation.

\section{Loop diagrams with Zero Momentum Transfer to the External Graviton}
Here we consider the same set of 3-point interaction diagrams considered earlier but with zero-momentum 
transfer ($Q = 0$) to the external graviton leg. First we consider the triangle diagram which leads to 
the following expression as its amplitude
\begin{equation}\label{addition 1}
\begin{split}
\mathcal{I}_{\mu\nu} & = - \frac{\kappa^{3}}{2}\int\frac{d^{D}k}{(2\pi)^{D}}\frac{1}{k^{2}
[(p + k)^{2} + m^{2}]^{2}}[p_{\alpha}(p + k)_{\beta} + p_{\beta}(p + k)_{\alpha} - \eta_{\alpha
\beta}p\cdot k - 2\xi(\eta_{\alpha\beta}k^{2} - k_{\alpha}k_{\beta})]\\
 & \times[p_{\rho}(p + k)_{\sigma} + p_{\sigma}(p + k)_{\rho} - \eta_{\rho\sigma}p\cdot k - 2\xi(\eta_{\rho\sigma}k^{2} - k_{\rho}k_{\sigma})](\eta^{\alpha\rho}\eta^{\beta\sigma}
 + \eta^{\alpha\sigma}\eta^{\beta\rho} - \eta^{\alpha\beta}\eta^{\rho\sigma})\\
 & \times[2(p + k)_{\mu}(p + k)_{\nu} - \eta_{\mu\nu}((p + k)^{2} - m^{2})],
\end{split}
\end{equation}
where $p^{2} = - m^{2}$. After carefully evaluating the integral we obtain the following 
expression
\begin{equation}
\mathcal{I}_{\mu\nu} = \frac{4i}{16\pi^{2}\varepsilon}\left[\frac{2\kappa^{3}m^{2}}{3}p_{\mu}
p_{\nu} + \frac{\kappa^{3}m^{4}}{12}(9\xi^{2} + 3\xi - 1)\eta_{\mu\nu}\right] + \mathcal{O}
(\varepsilon^{0}),
\end{equation}
where the term related to $\eta_{\mu\nu}$ is irrelevant for our purpose as it can be canceled
by adding a counterterm related to higher derivative scalar field term in the action (of the
form $(\Box\phi)^{2}$) as we considered $p^{2} = - m^{2}$. The detailed computation can be
found in Appendix \ref{App 5}.

Next we consider the 3-point sunset diagram but with zero-momentum transfer to the external 
graviton leg whose amplitude after doing the loop integral is found out to be of the following
form
\begin{equation}
\frac{4i\kappa^{3}}{16\pi^{2}\varepsilon}\left[\left(8\xi^{2} - \frac{13}{6}\xi - \frac{1}{2}
\right)m^{2}p_{\mu}p_{\nu} - \left(4\xi^{2} - \frac{29}{24}\xi + \frac{1}{4}\right)m^{4}\eta
_{\mu\nu}\right].
\end{equation}
The detailed computation can be found in Appendix \ref{App 5}. Like earlier, we will not consider 
the term with the Minkowski metric for the same reason.

We consider these two one-loop diagrams in the zero-momentum-transfer limit because the three point interaction vertex then takes the form given in 
\begin{equation}
\mathcal{V}_{2}^{\mu\nu} = - i\kappa p^{\mu}p^{\nu},
\end{equation}
which is independent of the non-minimal coupling $\xi$. These contributions can therefore be used to determine the vertex renormalization constant associated with $\kappa$, as discussed in the following section.

\section{Infrared Renormalization Group Flow}
The aim of this section is to derive the RG flow equations by incorporating the one-loop quantum 
corrections obtained in the preceding sections. We first introduce the corresponding renormalization 
constants and impose the scale independence of physical observables to determine the RG evolution 
of the scalar mass $m$, gravitational coupling $G$, and non-minimal coupling $\xi$. However, the 
independent dimensionless parameters governing the perturbative expansion are $g = m^2 G$ and $\xi$. 
Here, $g$ characterizes the strength of gravitational interactions relative to the scalar mass scale, 
while $\xi$ describes the non-minimal coupling to spacetime curvature. Thus, the quantum corrections 
are organized as a double expansion in these two parameters, and our primary focus is the coupled RG 
flow of $g$ and $\xi$.

From our one-loop computations, we find the following set of renormalization constants
\begin{equation}\label{Eq. 7.1}
\begin{split}
\mathcal{Z}_{\phi} & = 1 + \frac{m^{2}\kappa^{2}}{16}(12\xi^{2} - 30\xi + 4)\frac{1}{16\pi^{2}
\varepsilon}\\
\mathcal{Z}_{m^{2}} & = 1 + \frac{m^{2}\kappa^{2}}{4}(3\xi^{2} - 12\xi - 2)\frac{1}{16\pi^{2}
\varepsilon}\\
\mathcal{Z}_{h} & = 1 + \frac{m^{2}\kappa^{2}}{4}\left(\xi + \frac{1}{3}\right)\frac{1}{16\pi^{2}
\varepsilon}\\
\mathcal{Z}_{\kappa} & = 1 + \frac{m^{2}\kappa^{2}}{16\pi^{2}\varepsilon}\left(\frac{2}{3}
- \frac{26}{3}\xi + 32\xi^{2}\right)\\
\mathcal{Z}_{\kappa}(1 - 4\xi\mathcal{Z}_{\xi}) & = 1 + \frac{m^{2}\kappa^{2}}{16\pi^{2}
\varepsilon}\left[\frac{2}{3} + \left(4 + \frac{1}{24}\right)\xi - \xi^{2}\left(11 + \frac{7}
{15}\right) - 12\xi^{3}\right].
\end{split}
\end{equation}
One may note that the interaction vertex in (\ref{Eq. 2.7}) in our case of $p_{1} = - p_{2}
= Q$ can be expressed as
\begin{equation}\label{Eq. 7.2}
\mathcal{V}_{2}^{\mu\nu} = - \frac{i}{2}[- 2Q^{\mu}Q^{\nu} + 2\eta^{\mu\nu}Q^{2} - 8\xi
(Q^{2}\eta^{\mu\nu} - Q^{\mu}Q^{\nu})] = -i(1 - 4\xi)(Q^{2}\eta^{\mu\nu} - Q^{\mu}Q^{\nu}),
\end{equation}
which shows that for $\xi = 1/4$, the three-point interaction vertex vanishes identically in
this case. Therefore, at $\xi = 1/4$ the interaction vertex should vanish identically which
implies $\mathcal{Z}_{\xi}\big|_{\xi=1/4}
$. Therefore, the $\beta$ function of $\kappa$ can be 
expressed as
\begin{equation}\label{Eq. 7.3}
\beta_{\kappa} = \varepsilon\Big[\mathcal{Z}_{\kappa}\mathcal{Z}_{h}^{-1/2}\mathcal{Z}_{\phi}
^{-1} - 1\Big]\kappa,
\end{equation}
which reduces to the following form
\begin{equation}\label{Eq. 7.4}
\beta_{\kappa} = \frac{m^{2}\kappa^{3}}{16\pi^{2}}\left[\frac{3}{8} - \xi\left(\frac{26}{3}
- \frac{7}{4}\right) + \left(32 - \frac{3}{4}\right)\xi^{2}\right].
\end{equation}
Since in $D = 4 - 2\varepsilon$, the mass dimension of $\kappa^{2} = 2 - D = 2(\varepsilon - 1)$,
which makes the renormalization group equation (RG equation) for $\kappa^{2}$ to be
\begin{equation}\label{Eq. 7.5}
\mu\frac{\partial\kappa^{2}}{\partial\mu} - 2(1 - \varepsilon)\kappa^{2} = \frac{m^{2}\kappa^{4}}
{8\pi^{2}}\left[\frac{3}{8} - \xi\left(\frac{26}{3} - \frac{7}{4}\right) + \left(32 - \frac{3}{4}
\right)\xi^{2}\right].
\end{equation}
Since we are computing RG equations for $\kappa^{2} = 16\pi G$ in low-energy theory, we may use 
$\mu = \mu_{0}e^{-t}$ with respect to which the above equation reduces to the following form
\begin{equation}\label{Eq. 7.6}
\frac{\partial G}{\partial t} = 2(\varepsilon - 1)G - \frac{2m^{2}G^{2}}{\pi}\left[\frac{3}{8} 
- \xi\left(\frac{26}{3} - \frac{7}{4}\right) + \left(32 - \frac{3}{4}\right)\xi^{2}\right]. 
\end{equation}
Similarly, one finds the RG equation for $m^{2}$ is given by
\begin{equation}\label{Eq. 7.7}
\frac{\partial m^{2}}{\partial t} = 2m^{2} + \frac{3m^{4}G}{4\pi}\left(1 + \frac{3\xi}{2}\right).
\end{equation}
Combining the RG equations in equations (\ref{Eq. 7.6}) and (\ref{Eq. 7.7}), we find the RG
equation of the coupling $g = m^{2}G$ which is our perturbative expansion parameter in the 
theory
\begin{equation}\label{Eq. 7.8}
\frac{\partial g}{\partial t} = 2\varepsilon g + \frac{g^{2}}{\pi}\left[\xi\left(\frac{9}{8} 
- \frac{52}{3} + \frac{27}{4}\right) - 2\xi^{2}\left(31 - \frac{1}{8}\right)\right].
\end{equation}
It is important to emphasis on the fact that $\xi$ is a dimensionless coupling
for any arbitrary spacetime dimension. The RG equation for non-minimal coupling $\xi$ can be
obtained from
\begin{equation}
\mathcal{Z}_{\xi} = 1 + \frac{m^{2}\kappa^{2}}{16\pi^{2}\varepsilon}\left[3\left(\xi - \frac{1}{4}
\right)^{2} + \left(\frac{25}{2} - \frac{2}{15}\right)\left(\xi - \frac{1}{4}\right)\right],
\end{equation}
and it is of the following form
\begin{equation}
\frac{\partial\xi}{\partial t} = - \frac{g}{\pi}\left[3\left(\xi - \frac{1}{4}
\right)^{2} + \left(\frac{25}{2} - \frac{2}{15}\right)\left(\xi - \frac{1}{4}\right)\right].
\end{equation}
We further computed the anomalous dimension of the graviton field which is expressed as
\begin{equation}\label{Eq. 7.9}
\gamma_{h} = \frac{1}{2}\mu\frac{d}{d\mu}\log\mathcal{Z}_{h} = \frac{1}{2}(\beta_{m^{2}}
\partial_{m^{2}} + \beta_{G}\partial_{G} + \beta_{\xi}\partial_{\xi})\log\mathcal{Z}_{h} 
= \frac{1}{2}\beta_{g}\partial_{g}\log\mathcal{Z}_{h},
\end{equation}
and find out to be of the following form
\begin{equation}\label{Eq. 7.10}
\gamma_{h} = - \frac{g}{4\pi}\left(\xi + \frac{1}{3}\right).
\end{equation}
Note that according to Wilsonian RG equations, at fixed point $g_{*}$, we find
\begin{equation}\label{Eq. 7.11}
\gamma_{h}^{*} = - \frac{g_{*}}{4\pi}\left(\xi_{*} + \frac{1}{3}\right),
\end{equation}
where $\beta_{g}(g_{*}, \xi_{*}) = 0$ and $\beta_{\xi}(g_{*}, \xi_{*}) = 0$.

This shows at low-energy or large-distances, the momentum space graviton propagator behaves 
as
\begin{equation}\label{Eq. 7.14}
G_{h}^{(2)} \propto \frac{1}{k^{2}}e^{-\int^{k}\frac{d\mu'}{\mu'}\gamma_{h}(\mu')} \simeq
\frac{1}{k^{2}}e^{-\int^{\log(k/\mu_{0})}dt \gamma_{h}(t)} \sim \frac{\mu_{0}^{2\gamma_{h}
^{*}}}{k^{2(1 + \gamma_{h}^{*})}}.
\end{equation}
\begin{figure}[h]
    \centering
    \includegraphics[width=0.975\linewidth, height = 0.9\linewidth]{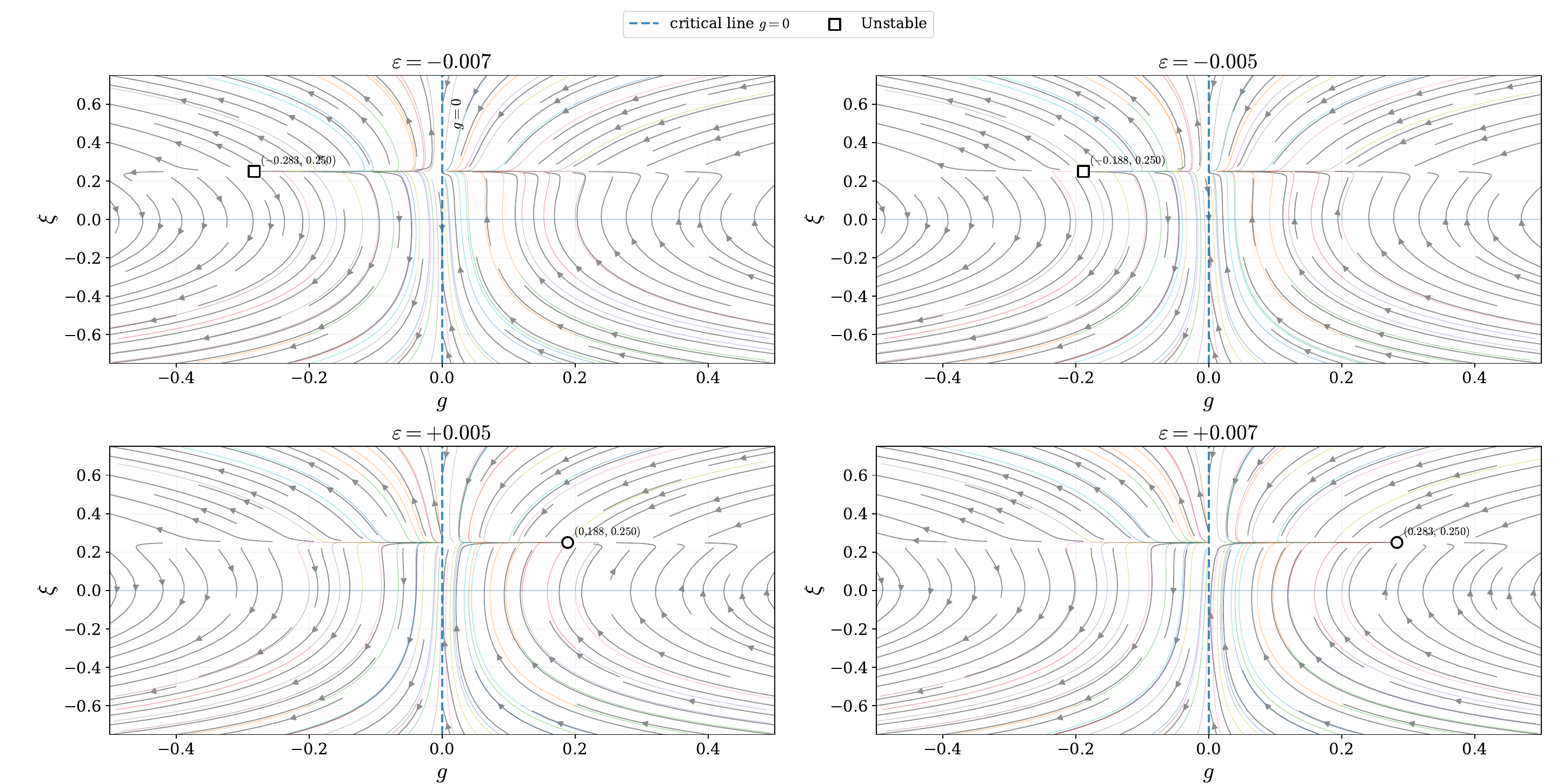}
    \caption{Renormalization group-flow in the $g-\xi$ coupling plane for four representative values of the dimensional parameter $\epsilon$. The non-Gaussian fixed points are indicated in each panel, illustrating the dependence of the RG flow structure and fixed point stability on $÷\epsilon$. }
    \label{fig:Wilsonian RG}
\end{figure}
\begin{figure}[h]
    \centering
    \includegraphics[width=0.7\linewidth]{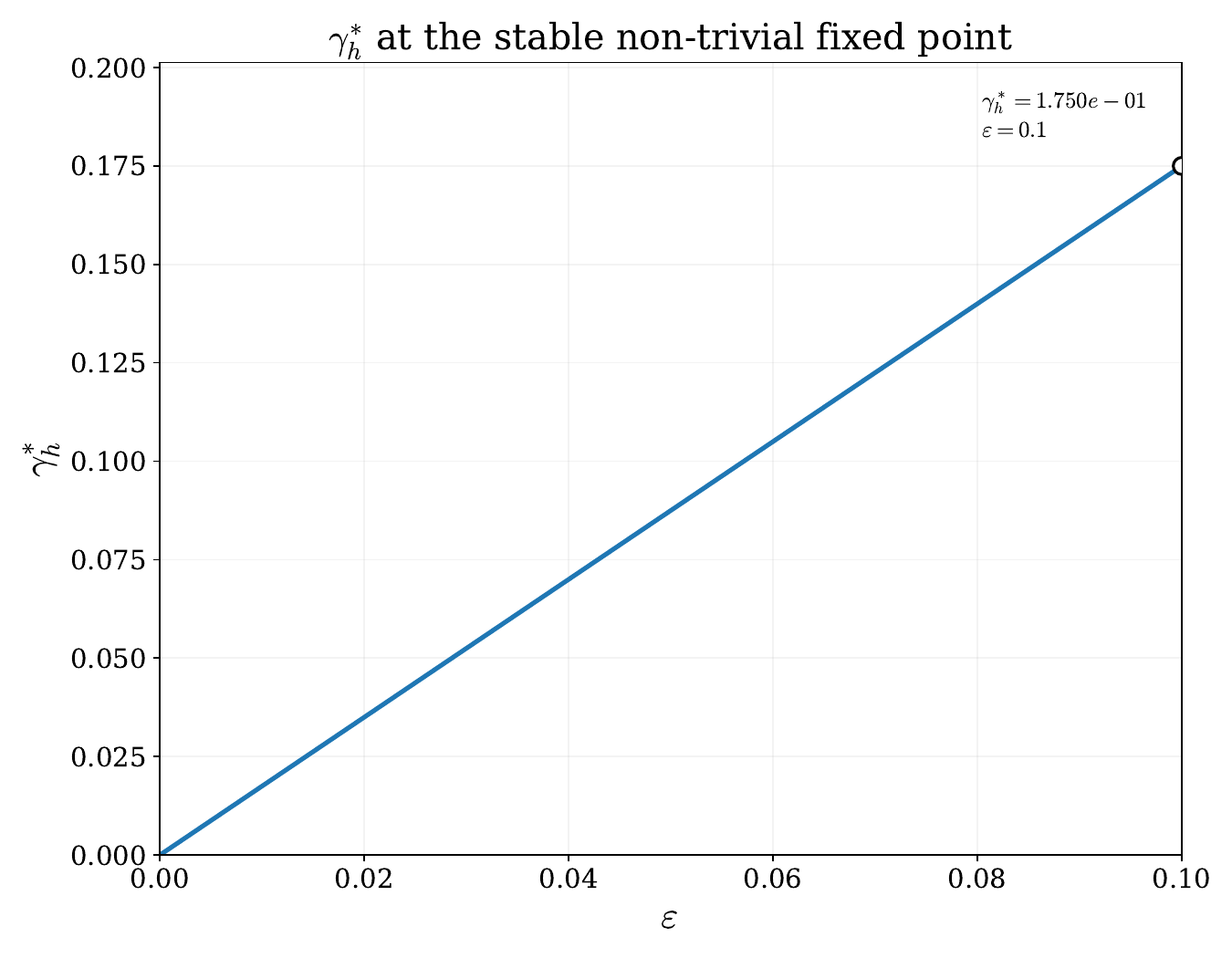}
    \caption{Anomalous dimension $\gamma_{h}^{*}$ evaluated at the stable non-Gaussian 
    fixed point as a function of the dimensional regulator $\varepsilon$. The marked points indicate $\gamma_{h}^{*}=0.175$ at $\epsilon=0.1$}
    \label{fig:Anomalous dimension}
\end{figure}
In figure \ref{fig:Wilsonian RG}, we plot the Wilsonian RG flows of the coupling $g = m^{2}G$
and the non-minimal coupling $\xi$ which shows the existence of non-Gaussian fixed point. 
Finally, in figure \ref{fig:Anomalous dimension}, we plot $\gamma_{h}^{*}$ evaluated at the 
non-Gaussian fixed point as a function of the dimensional regulator $\varepsilon$. One may also 
note that the non-Gaussian fixed point is stable in case of positive values of $\varepsilon$ 
which shows the stability of non-Gaussian fixed points below the 4-dimensional spacetime.

\section{Consequence of a Non-Zero Graviton Anomalous Dimension}
In this section, we investigate the implications of a non-zero anomalous dimension of the graviton 
field for the large-distance behaviour of the effective gravitational interaction. It is important 
to note that the Newtonian gravitational force is essentially given by the inverse Fourier transform 
of the gravitational propagator at equal times which leads to $\frac{1}{r^{2}}$ falloff in the absence 
of anomalous dimension. In other words, this corresponds to the Gaussian fixed point. If the effective
coupling $g = m^{2}G$ approaches a stable non-Gaussian fixed point at large distances, or equivalently 
at low RG energy scales, it is natural to investigate how the gravitational interaction is modified 
in this regime. To address this question, we perform the inverse Fourier transform of the propagator 
in (\ref{Eq. 7.14}) at equal time which leads to the following relation
\begin{equation}\label{Eq. 8.1}
G_{h}(|\mathbf{x}|) \sim \int\frac{d^{D}k}{(2\pi)^{D}} e^{i\mathbf{k}\cdot\mathbf{x}}
\frac{1}{(\mathbf{k}^{2})^{1 + \gamma_{h}^{*}}} = \frac{1}{|\mathbf{x}|^{D - 2 - 2\gamma_{h}
^{*}}}.
\end{equation}
Let us now define the quantity
\begin{equation}\label{Eq. 8.2}
\Delta = D - 2 - 2\gamma_{h}^{*} = 2(1 - \gamma_{h}^{*} - \varepsilon).
\end{equation}
Therefore, the exponent of $|\mathbf{x}|$ in the denominator of the gravitational force 
deviates from $2$ by $2\eta$ where $\eta = \gamma_{h}^{*} + \varepsilon$ is the anomalous
dimension (not to be confused with the Minkowski metric) of the graviton propagator in 
spacetime which arises solely from quantum effects. We may note from the figure \ref{fig:Anomalous dimension} 
that depending on the value of $\xi$ for positive $\varepsilon$, the $\eta$ can be negative 
or positive where $\eta < 0$ essentially implies gravitational pull becomes weaker at large 
distances whereas $\eta > 0$ indicates that gravity becomes stronger at large distance scales. 
It is important here to also point out that within perturbative domain there exist a small but 
finite value of $\varepsilon$ for which $\eta$ is close to $1/2$ for which the gravitational 
force at large distances behaves as $1/r$ whereas the associated gravitational potential 
behaves as $\log(r/r_{0})$ at large distances. 

\begin{figure}
    \centering
    \includegraphics[width=\linewidth]{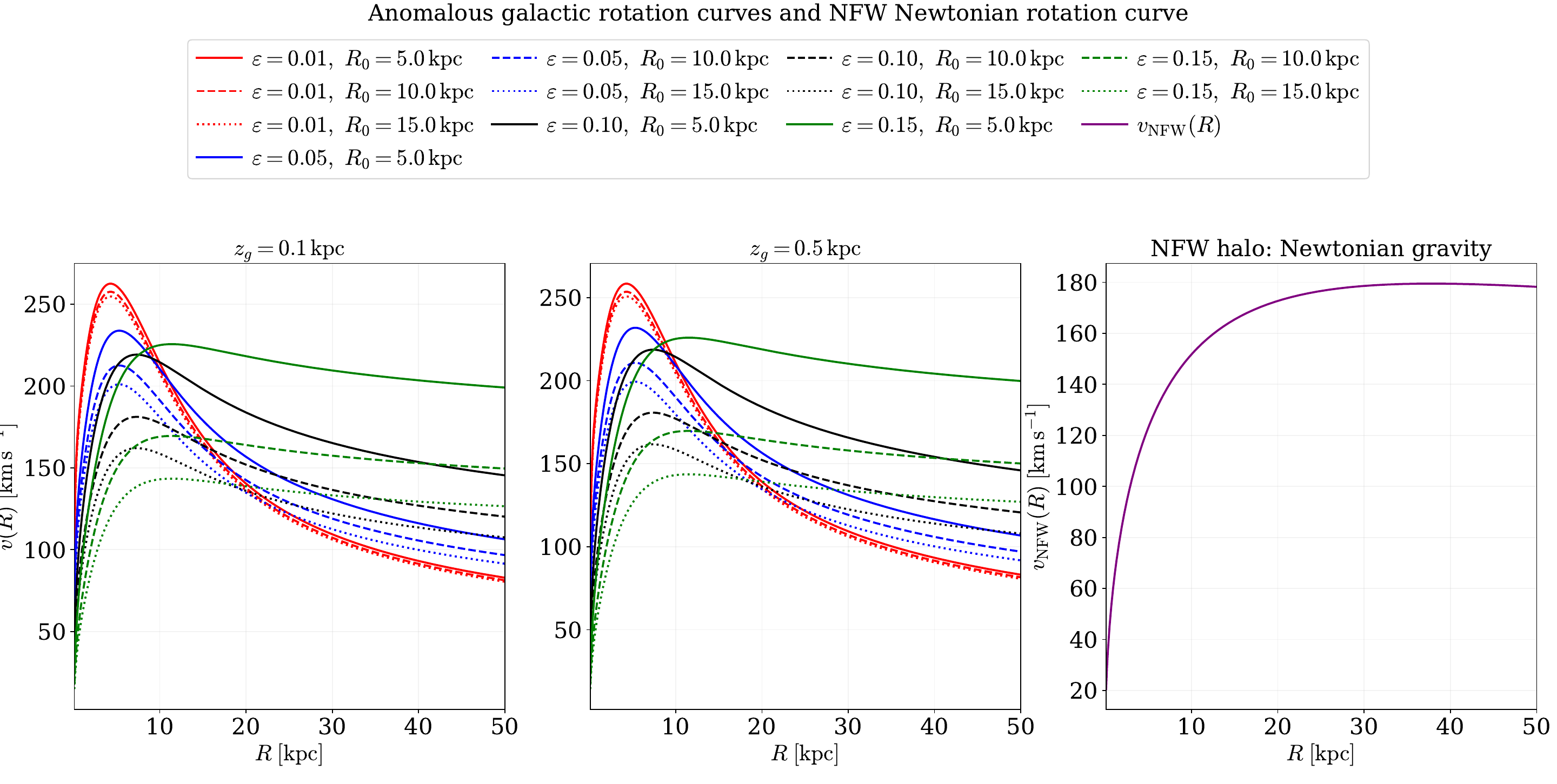}
    \caption{RG-modified galactic rotation curves in the galactic plane for the first set of baryonic parameters, compared with the Newtonian prediction and the rotation curve obtained using an NFW dark matter halo profile. The NFW result is shown in the rightmost panel.}
    \label{fig:rotation curves}
\end{figure}

\begin{figure}
    \centering
    \includegraphics[width=\linewidth]{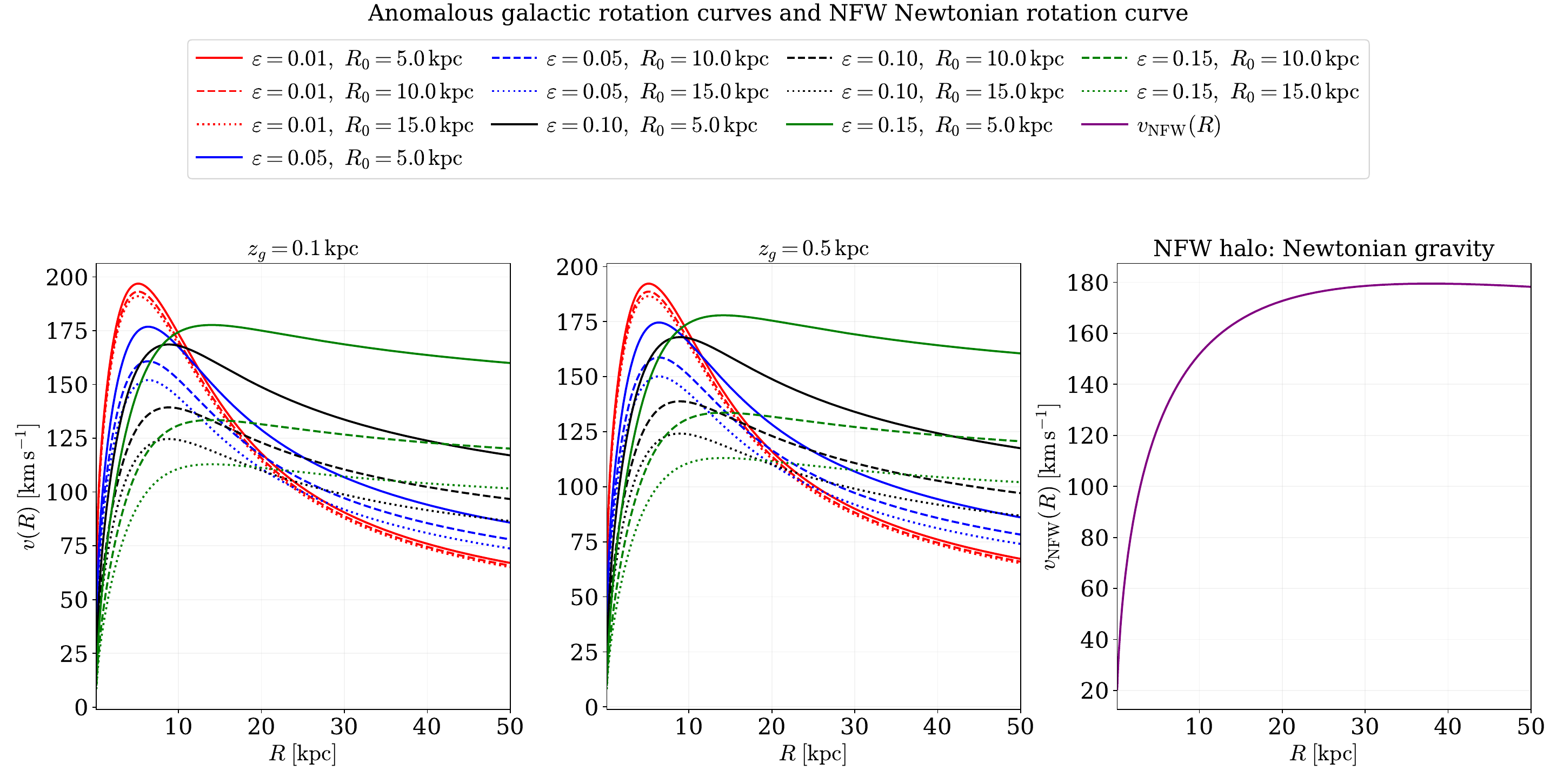}
    \caption{ RG-modified galactic rotation curves in the galactic plane for the second set of baryonic parameters, compared with the Newtonian prediction and the NFW dark matter halo model. The NFW result is shown in the rightmost panel.}
    \label{fig:rotation curves2}
\end{figure}

\begin{figure}
    \centering
    \includegraphics[width=\linewidth, height=0.7\linewidth]{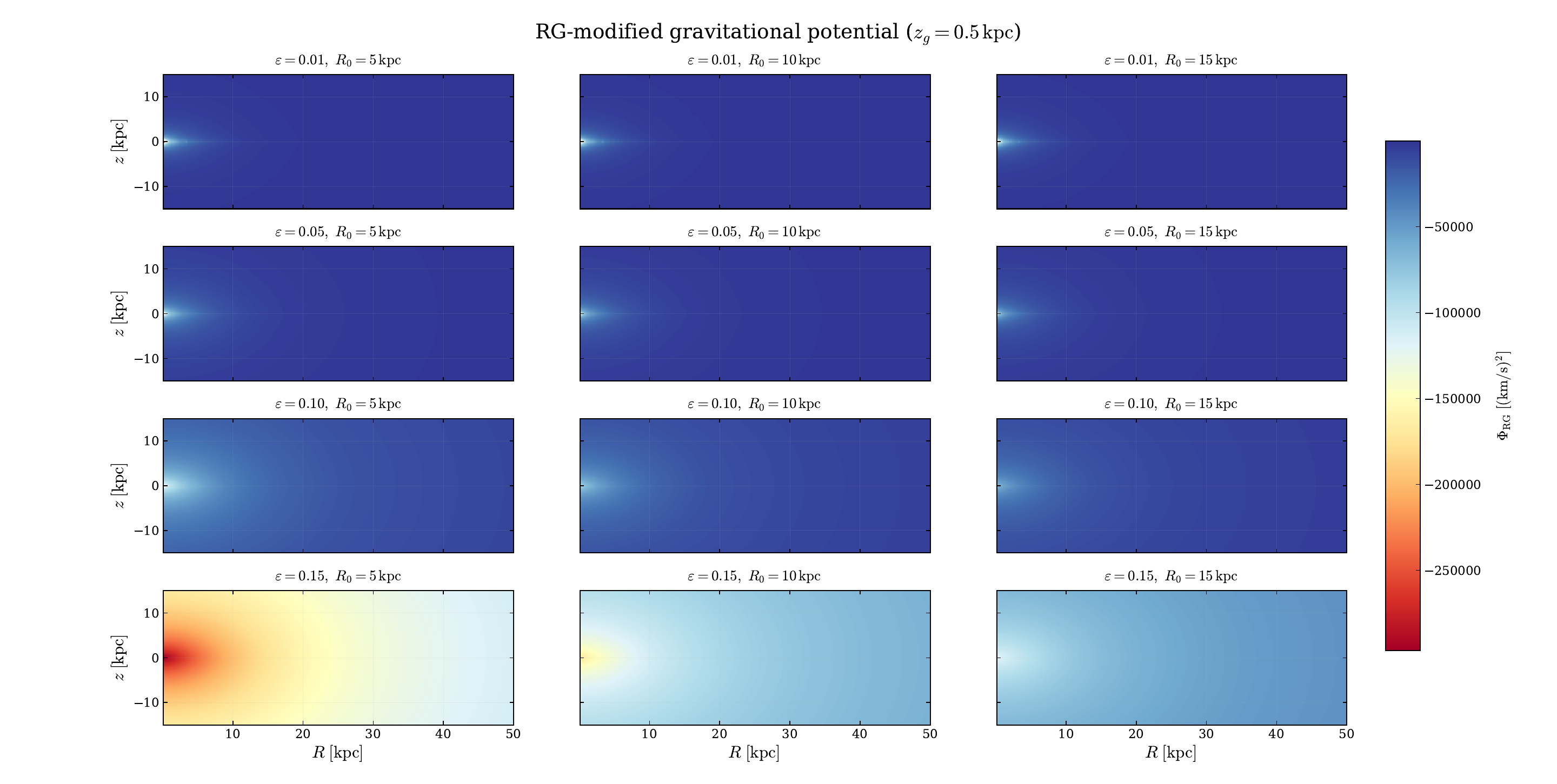}
    \includegraphics[width=\linewidth, height=0.7\linewidth]{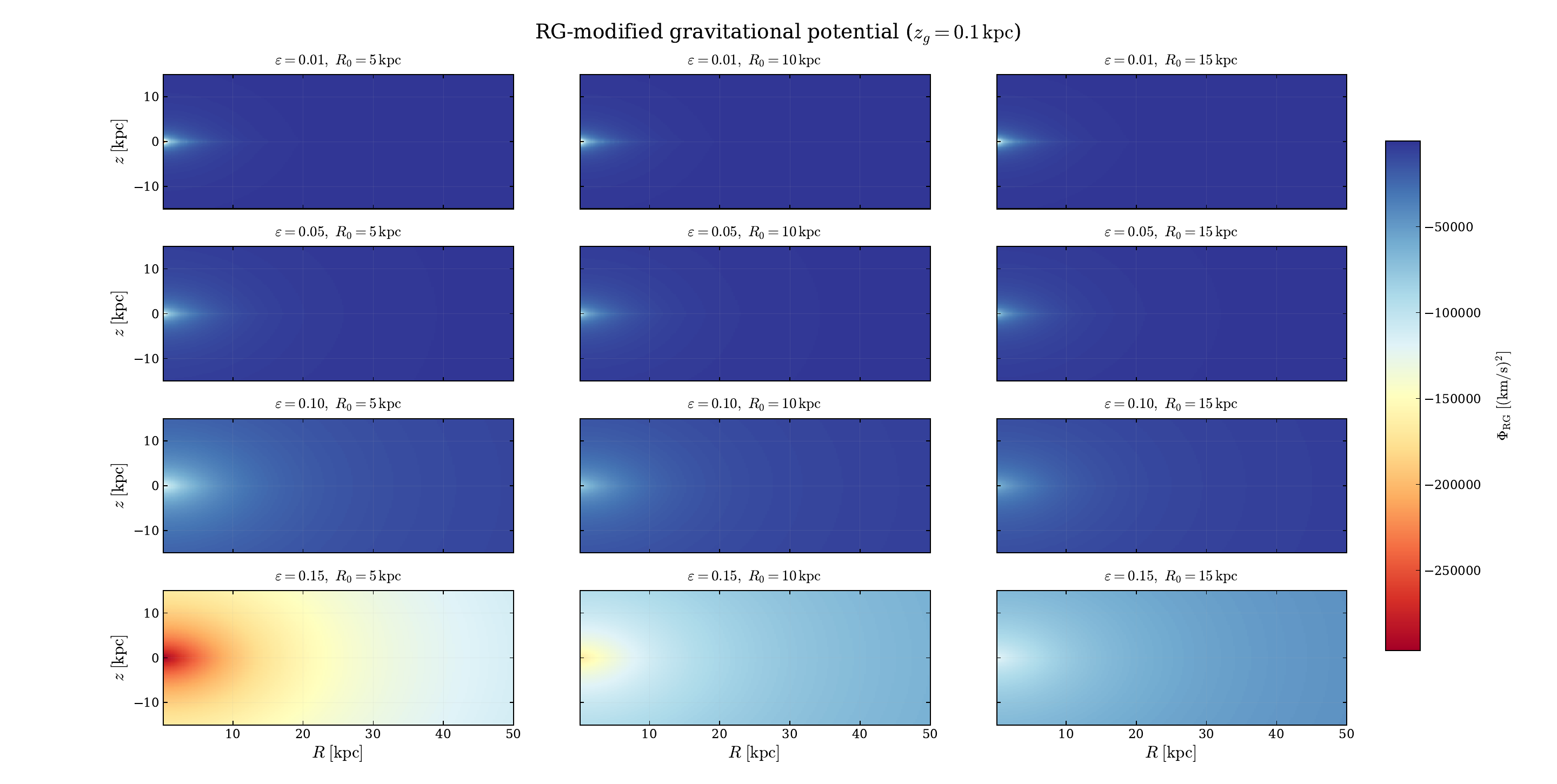}
    \caption{Spatial distribution of the RG-modified gravitational potential $\Phi(R,z)$ for the first set of baryonic parameters, illustrating its dependence on the radial coordinate $R$ and vertical coordinate $z$.}
    \label{fig:gravitational potential1}
\end{figure}

\begin{figure}
    \centering
    \includegraphics[width=\linewidth, height=0.7\linewidth]{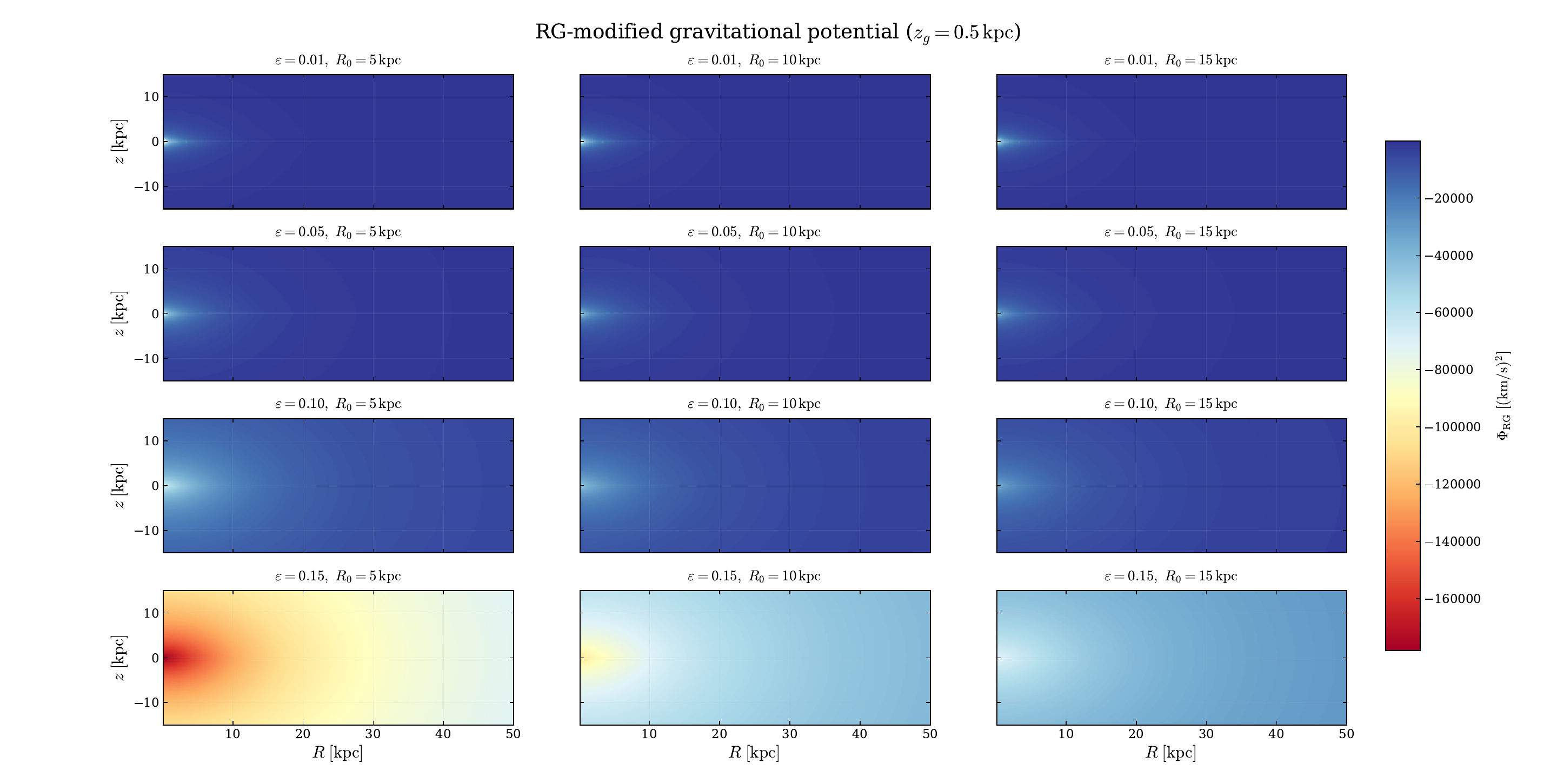}
    \includegraphics[width=\linewidth, height=0.7\linewidth]{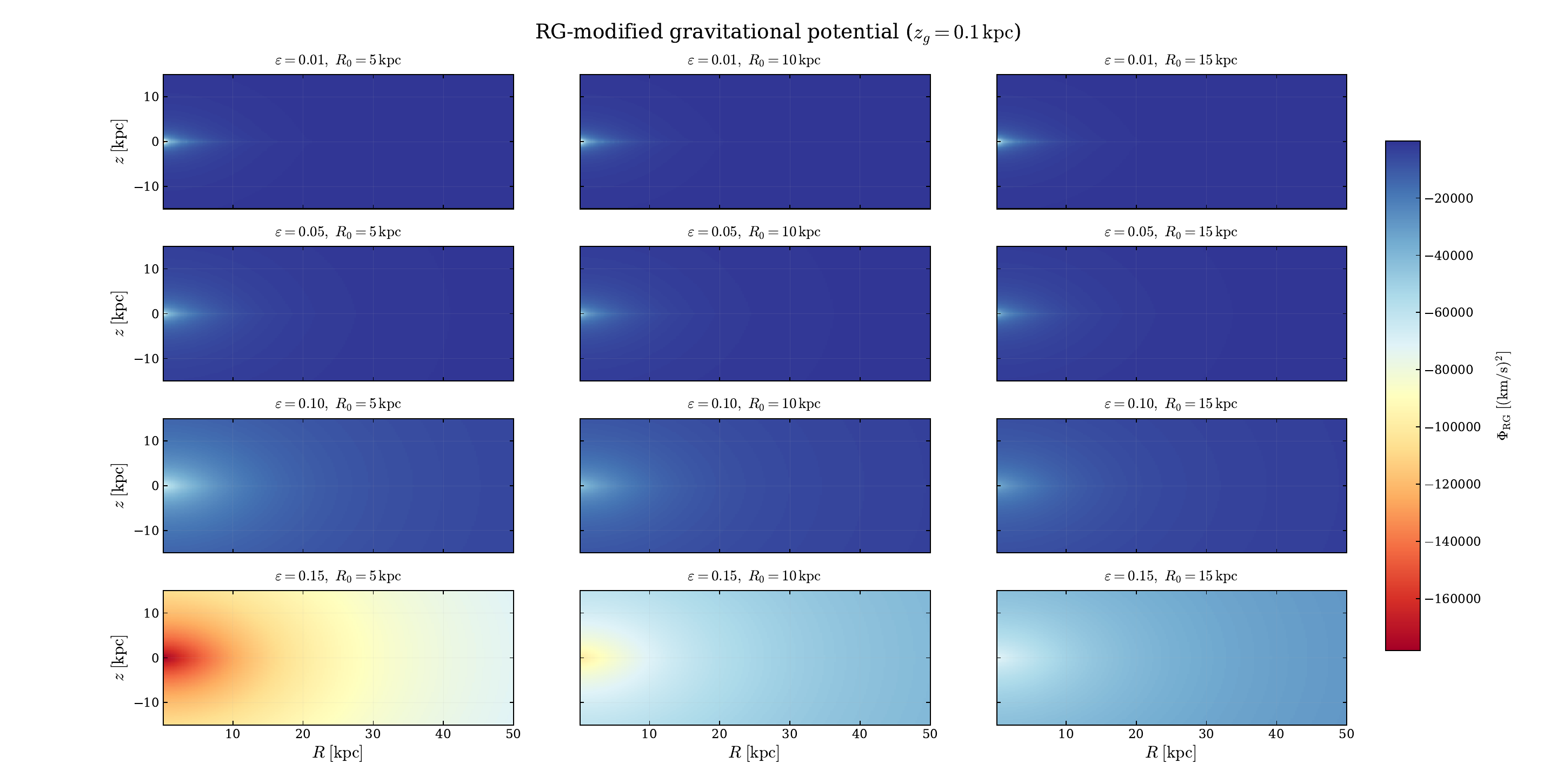}
    \caption{Spatial distribution of the RG-modified gravitational potential $\Phi(R,z)$ for the second set of baryonic parameters, illustrating its dependence on the radial coordinate $R$ and vertical coordinate $z$.}
    \label{fig:gravitational potential2}
\end{figure}

\begin{figure}
    \centering
    \includegraphics[width=\linewidth, height=0.7\linewidth]{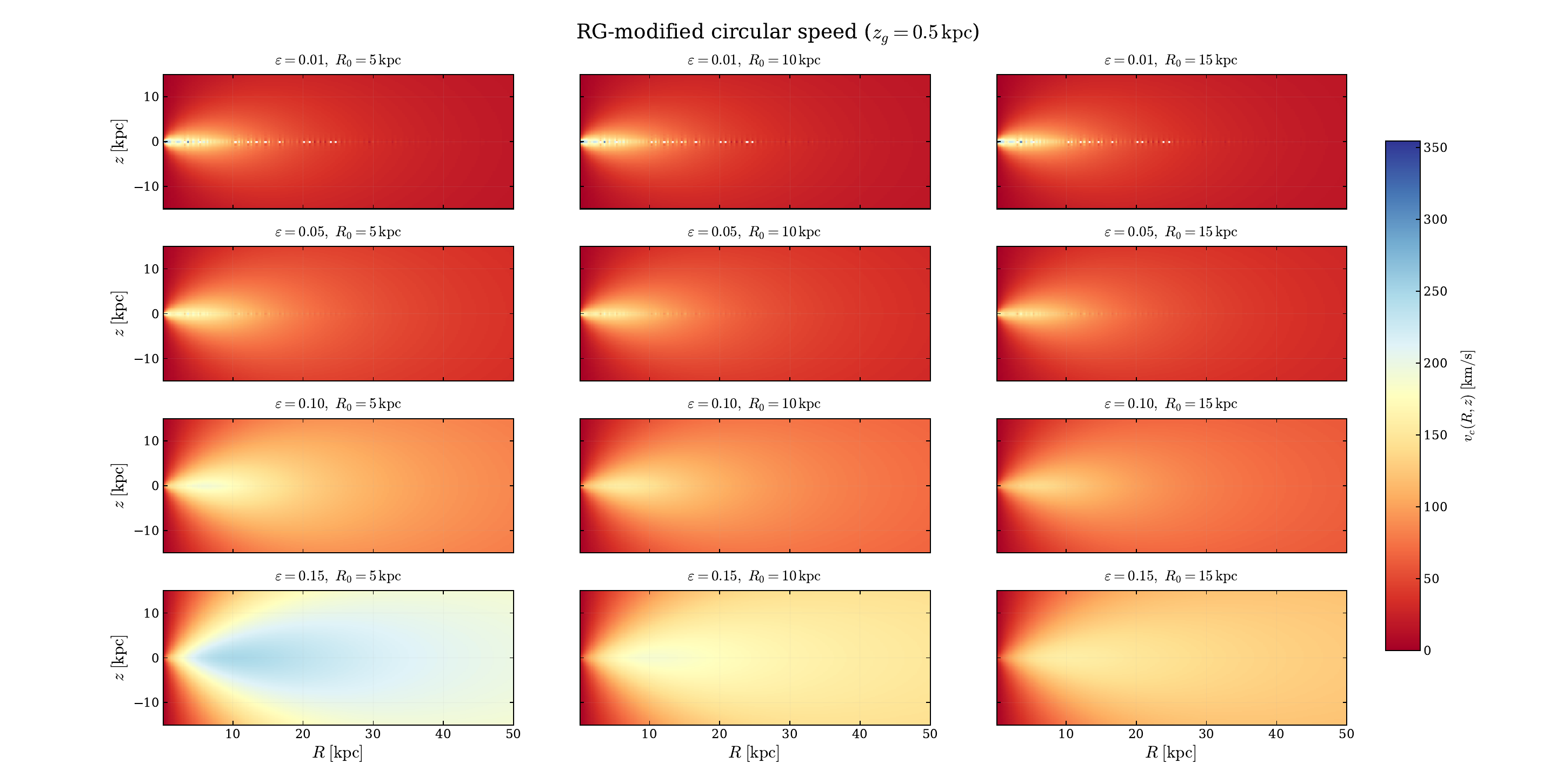}
    \includegraphics[width=\linewidth, height=0.7\linewidth]{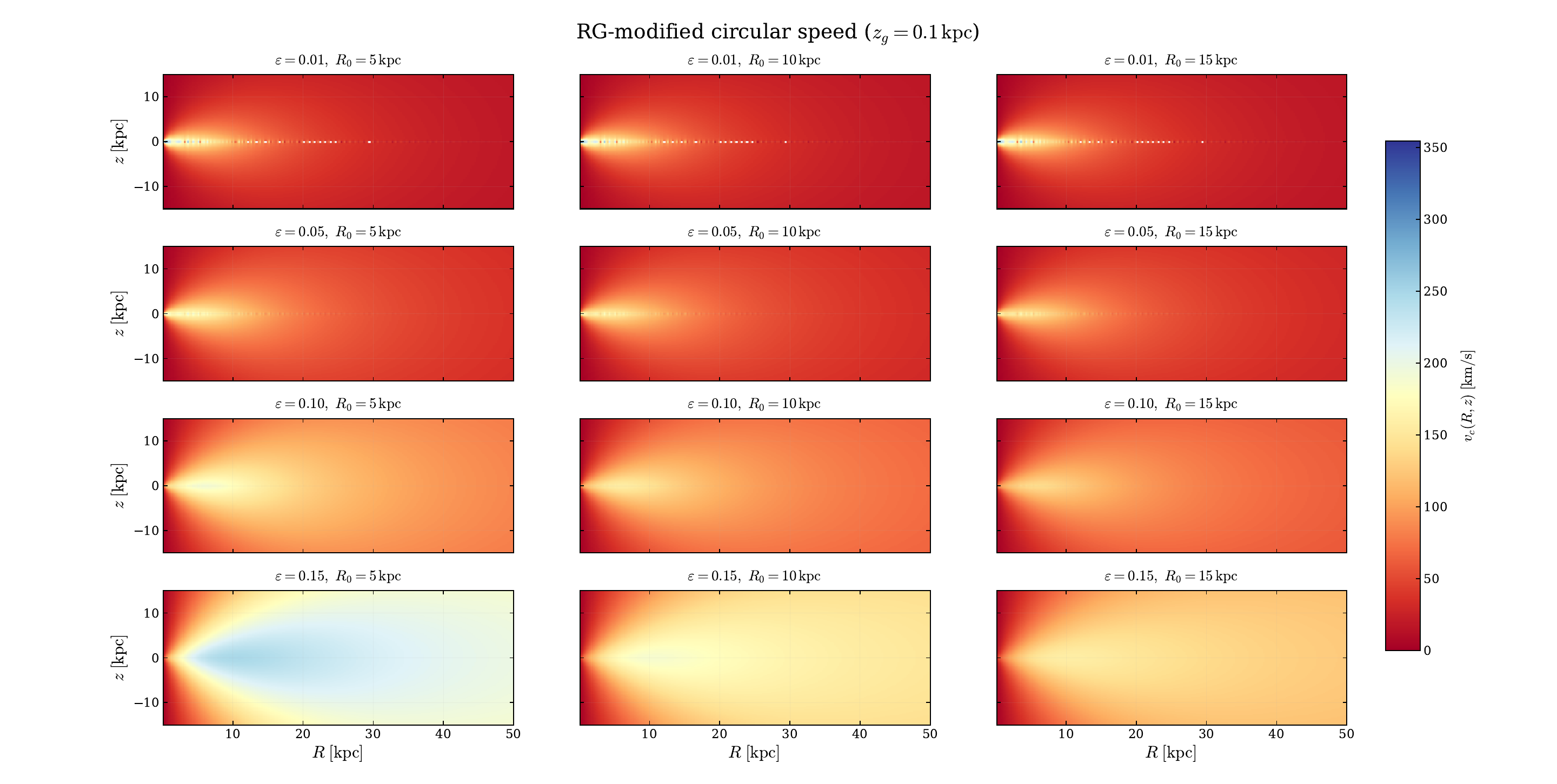}
    \caption{Spatial distribution of the RG-modified azimuthal circular velocity $v_{\phi} (R,z)$ for the first set of baryonic parameters.}
    \label{fig:rotation curve color1}
\end{figure}

\begin{figure}
    \centering
    \includegraphics[width=\linewidth, height=0.7\linewidth]{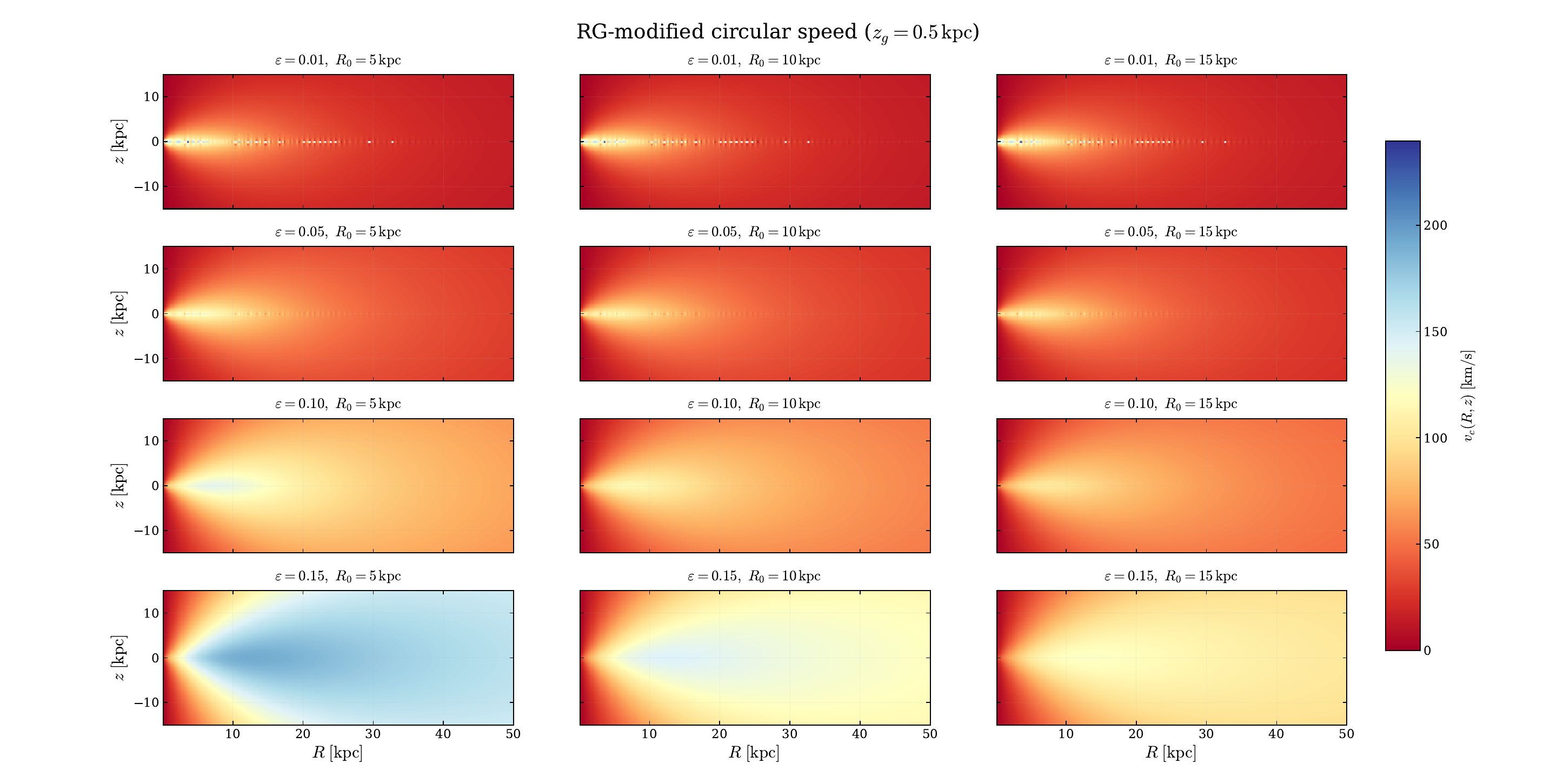}
    \includegraphics[width=\linewidth, height=0.7\linewidth]{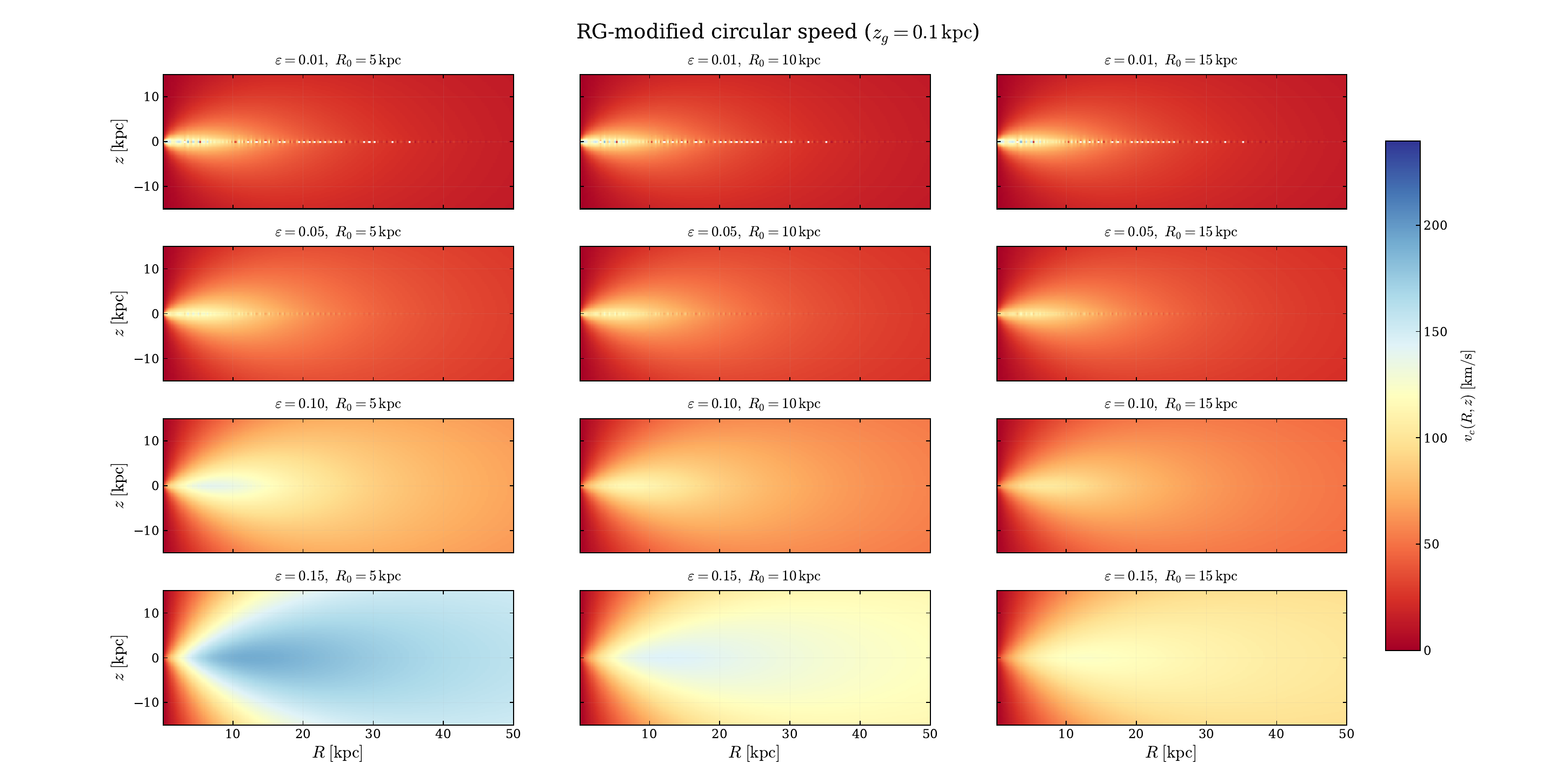}
    \caption{Spatial distribution of the RG-modified azimuthal circular velocity $v_{\phi} (R,z)$ for the first set of baryonic parameters.}
    \label{fig:rotation curve color2}
\end{figure}

One of consequences of the modified gravitational force-law at large distances is its 
potential impact on galactic rotational curves. From the observational point of view, 
we know that the rotation curve of the galaxies typically rise linearly for small radial 
distances and becomes flat at large radial distances. This particular nature of flat 
rotation curve of the galaxies at large radial distances cannot be explained using 
Newtonian gravitational force which leads to the conclusion of inference of additional, 
unseen mass within galaxies, which only interact through gravity known as DM halos. 
In order to explain this behavior according to the emerging force, we may start with 
a simple case of spherical mass distribution of ordinary matter inside galaxy having 
mass distribution which behaves as $\mathcal{M}(r) \sim \frac{4\pi}{3}\rho_{0}r^{3}$ 
which follows from the fact small distances galaxy can be thought of as a solid sphere 
whereas the large length scale, it behaves as a constant $\mathcal{M}(r) \sim M$ once 
the length scale $r_{c}$ is crossed which essentially denotes length scale within which 
most of the galactic matter is concentrated. Using force balance equation we obtain
\begin{equation}\label{Eq. 8.4}
\frac{v^{2}}{r} = \frac{G\mathcal{M}(r)}{r^{2 - 2\eta}}\frac{1}{r_{0}^{2\eta}}.
\end{equation}
Now considering the fact that at small length scale $\eta = 0$ and $\mathcal{M}(r) \sim 
r^{3}$, we find that at small length $v \sim r$, rotation curve rises linearly with $r$, 
and on the other hand, at large length scale, the emerging force-law leads to $v \sim 
r^{- (1/2 - \eta)}$ which can only be independent of radial distance $r$ if $\eta = 1/2$. 
This shows the possibility of explaining the flatness of rotation curve of galaxies at 
large radial distances from the RG modified emerging gravitational force-law provided
we choose the dimensional regulator such that $\eta$ becomes close to $1/2$. On the other 
hand, it is also interesting to note that most of the typical galaxies behaves as rotating 
disks with very good accuracy. Further, most of the galactic dynamics takes place close to 
the disk plane, and the vertical height of the disk is almost negligible compared to the 
disk radius. Therefore, this RG modified emerging gravitational force-law at low-energies 
might open up an alternative of presence of DM halos in each galaxies which could explain 
the galactic dynamics. Although the above model of mass distribution is simple, we reach 
to the same conclusion by considering more realistic baryonic matter distribution of galaxies 
like the Milky way which is described by the following in axisymmetric spatial coordinates 
$R$ and $z$
\begin{equation}\label{Eq. 8.5}
\rho_{\text{baryon}}(R, z) = \rho_{\text{disk}}(R, z) + \rho_{\text{bulge}}(R, z)
+ \rho_{\text{gas}}(R, z).
\end{equation}
For the stellar disk we consider
\begin{equation}\label{Eq. 8.6}
\rho_{\text{disk}}(R, z) = \frac{M_{*}}{4\pi R_{d}^{2}z_{d}}e^{-\frac{R}{R_{d}}}e^{- 
\frac{|z|}{z_{d}}},
\end{equation}
where $M_{*}$ is the mass of the stellar disk, $R_{d}$ is the radial length scale, and $z_{d}$
is the vertical scale height. For the central bulge, use a Hernquist profile:
\begin{equation}\label{Eq. 8.7}
\rho_{\text{bulge}}(R, z) = \frac{M_{\text{bulge}}}{2\pi}\frac{a}{r(r + a)^{3}},
\end{equation}
whereas for the gas, we consider
\begin{equation}\label{Eq. 8.8}
\rho_{\text{gas}}(R, z) = \frac{M_{g}}{4\pi R_{g}^{2}z_{g}}e^{-\frac{R}{R_{g}}}e^{- 
\frac{|z|}{z_{g}}}.
\end{equation}
We consider the following set of parameter values for numerical plots of rotation
curves for Milky way like galaxy. In this set (called by first parameter set now onward), 
we consider $M_{*} = 5 \times 10^{10}M_{\odot}; \ M_{g} = 1 \times 10^{10}M_{\odot}; \ 
M_{\text{bulge}} = 1 \times 10^{10}M_{\odot}$ and $R_{d} = 2.6 \text{kpc}; \ z_{d} = 0.3 
\text{kpc}, \ R_{g} \simeq 5 - 6 \text{kpc}, \ a \simeq 0.6 \text{kpc}$. For checking the 
robustness, we also consider another set of parameter values (called by second parameter 
set now onward), namely, $M_{*} = 3 \times 10^{10}M_{\odot}; \ M_{g} = 1 \times 10^{10}M_{\odot}; 
\ M_{\text{bulge}} = 0.5 \times 10^{10}M_{\odot}$ and $R_{d} = 3.0 \text{kpc}; \ z_{d} = 0.3 
\text{kpc}, \ R_{g} \simeq 5 - 6 \text{kpc}, \ a \simeq 0.8 \text{kpc}$. We consider both 
$z_{g} > z_{d}$ and $z_{g} < z_{d}$ subcases. From the figures \ref{fig:rotation curves} 
and \ref{fig:rotation curves2}, it is quite clear that the rotation curve gets increasingly 
flat as $\eta$ approaches $1/2$ which is absent in the Newtonian counterpart. We have 
also compared our numerical results with the velocity profile obtained using NFW density 
profile often used for modeling dark matter halo in galaxies.
\begin{figure}
    \centering
    \includegraphics[width=\linewidth]{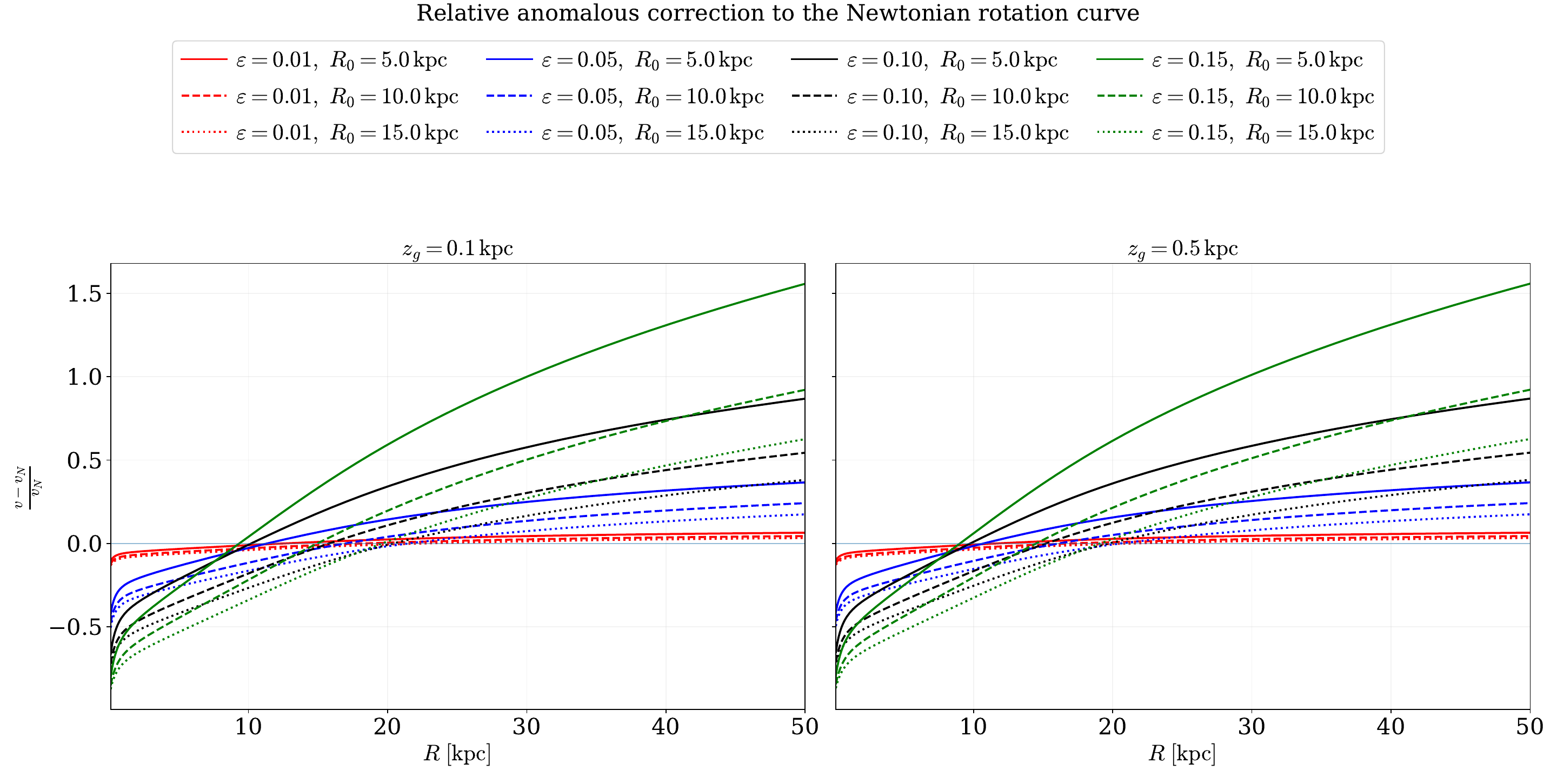}
    \caption{Relative deviation of the RG-modified rotation curve from its Newtonian counterpart in the galactic plane, shown for the first set of baryonic parameters. The results are presented for different values of $\epsilon$, characteristic length scale $R_0$ and a gas height $z_g$.}
    \label{fig:velocity fraction}
\end{figure}
\begin{figure}
    \centering
    \includegraphics[width=\linewidth]{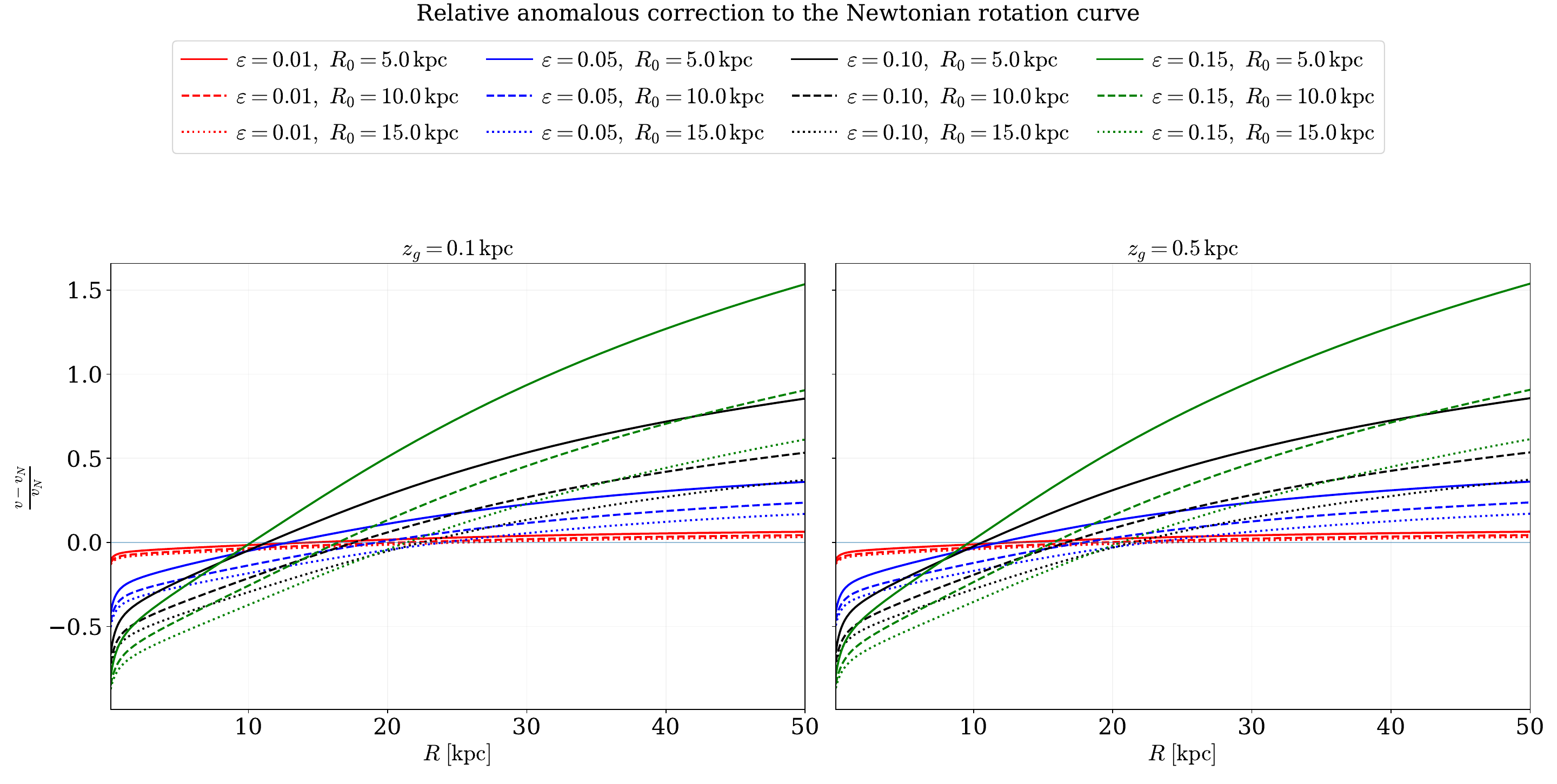}
    \caption{Relative deviation of the RG-modified rotation curve from its Newtonian counterpart in the galactic plane for the second set of baryonic parameters. The dependence on $\xi$, $R_0$ and $z_g$ is illustrated.}
    \label{fig:velocity fraction2}
\end{figure}
The figures \ref{fig:gravitational potential1} and \ref{fig:gravitational potential2} 
illustrate the RG-improved gravitational potential as a function of $z$ and $R$ for two different 
sets of parameter values, while keeping the baryonic density profile fixed. The corresponding 
rotation curves for the same parameter sets are presented in figures \ref{fig:rotation curve color1} 
and \ref{fig:rotation curve color2}. We further examine the dependence of these results on different 
values of the dimensional regularization parameter, as indicated in the respective subfigures. Notably, 
the rotation curves exhibit a similar tendency towards flattening across the considered parameter 
choices, indicating the robustness of this behaviour. In all of the figures, $R_{0}$
denotes the characteristic length scale within which the Newtonian force law dominates whereas
for $r > R_{0}$, the RG modified anomalous gravitational force switched on and dominates over 
the Newtonian force law.

\section{Discussion}
In this work, we have investigated IR modifications of gravitational interactions within the EFT 
formulation of GR. Our analysis considers a massive real scalar field non-minimally coupled to the 
background geometry. We derive the RG equations governing the evolution of the gravitational and 
curvature-coupling parameters. We then examine the associated fixed-point structure and calculate 
the anomalous dimension of the metric perturbation near the non-Gaussian IR fixed point. This 
approach provides a framework for studying how the scale dependence of effective gravitational couplings 
may influence gravitational interactions at macroscopic length scales. By connecting the RG flow 
to an effective gravitational force law, we explore the possible implications of IR quantum 
effects for galactic dynamics.

An important outcome of this analysis is the construction of a scale-dependent gravitational 
interaction from the derived RG flow. This allows us to investigate the possible consequences 
of IR modifications for the distance dependence of the gravitational force and the resulting 
orbital velocities. In particular, we examine the Milky Way rotation curve to assess the phenomenological 
behavior of the effective interaction. The numerical results indicate that the predicted rotation 
curve becomes increasingly flat at large galactocentric distances as the anomalous dimension \(\eta\), 
evaluated at the non-Gaussian IR fixed point, approaches \(1/2\) under variation of the 
dimensional-regularization parameter. This behavior might indicate a possible connection between 
the anomalous scaling of the metric perturbation and the large-distance behavior of the effective 
gravitational interaction.

The interpretation of this result, however, requires some care. The observed flattening may represent 
a numerical trend arising within the assumed effective force law and the prescription adopted to 
relate the RG scale to macroscopic gravitational observables. It does not, by itself, establish 
that the limiting value \(\eta=1/2\) has a distinguished physical significance. Nor does it 
demonstrate that the corresponding gravitational interaction necessarily reproduces the observed 
rotation curves. The result instead motivates a more detailed investigation of the role of the 
anomalous dimension in determining the radial dependence of the effective force. In particular, 
the stability of the relevant RG trajectories, the behavior of the fixed point, and the sensitivity 
of the result to the regularization scheme and truncation of the effective action need to be 
examined before a stronger physical interpretation can be established.

To assess the phenomenological implications of the proposed modification, we compare the resulting 
Milky Way rotation curves with those obtained using an NFW density profile. The NFW profile provides 
a standard benchmark for describing the gravitational contribution of a cold dark matter halo. This 
comparison allows us to examine the dynamical predictions of the scale-dependent gravitational 
interaction alongside those of a conventional dark matter description. However, the two approaches 
rely on different physical assumptions: the NFW model introduces an extended dark matter distribution, 
whereas the present framework modifies the effective gravitational interaction. Agreement between 
the predicted rotation curves would therefore indicate similarities in their dynamical consequences, 
rather than establish their physical equivalence. In particular, the present comparison does not 
demonstrate that IR RG effects can fully account for galactic rotation curves or eliminate 
the need for dark matter.

The theoretical consistency of the RG analysis is another important aspect of this work. We examine 
the derived RG equations in relation to the constraints imposed by diffeomorphism invariance, as encoded 
in the Ward identities and Slavnov--Taylor identities of the one-loop effective action. These relations 
provide checks on selected aspects of the perturbative calculation and support the internal consistency 
of the RG analysis at the order considered. Consistency with these identities provides an important 
theoretical check, but its implications should not be overstated. It does not independently establish 
the physical validity of the scale-identification prescription, the observational viability of the 
resulting force law, or the consistency of the phenomenological predictions beyond the approximation 
employed. Further analysis would be required to determine how these properties are affected by additional 
operators and higher-order quantum corrections.

Several limitations of the present framework therefore deserve particular attention. First, the calculation 
is based on a perturbative expansion around Minkowski spacetime. Although this provides a tractable setting 
for deriving the RG equations, the connection between this perturbative description and gravitational dynamics 
in an astrophysical environment requires further examination. The translation of the RG flow into a macroscopic force law must be justified within the regime where the effective description is applicable. 

Second, the identification of the RG scale with a characteristic distance or gravitational-field scale is 
not unique. Different prescriptions may lead to different effective potentials and force laws. Moreover, 
when the effective gravitational coupling depends on position, the resulting force must be derived consistently, including the contributions associated with its spatial variation. The robustness of the predicted rotational flattening must therefore be tested against alternative, physically justified scale-identification prescriptions. Such an analysis is necessary to determine whether the observed numerical trend reflects a robust consequence 
of the RG dynamics or depends sensitively on the assumptions used to construct the effective interaction.

Third, the phenomenological investigation presented here focuses on the Milky Way-like galaxies. Although 
this provides a useful setting for examining the consequences of the proposed modification, it is insufficient 
to establish its general applicability to galactic dynamics. A broader assessment requires comparisons 
with rotation curves from galaxies spanning different masses, morphologies, and surface brightnesses. 
The compatibility of the modified interaction with Solar System constraints, gravitational lensing, galaxy 
clusters, and cosmological observations must also be investigated. These tests are essential for determining 
whether a modification that improves the description of galactic rotation curves can remain consistent with gravitational phenomena over a wider range of physical scales.

Further work should also examine the stability of the RG trajectories and the dependence of the predictions 
on the truncation of the effective action. Including additional operators and higher-order quantum corrections 
would help establish the reliability of the derived flow and the associated anomalous dimension. A systematic investigation of these effects, together with a more detailed analysis of the scale-identification prescription, would clarify the range of validity of the proposed effective description. It would also help determine whether 
the flattening observed in the present numerical analysis persists under changes in the theoretical assumptions 
and computational approximations.

In summary, this study develops an EFT-based framework for investigating the possible influence of IR 
RG dynamics on galactic rotation curves. The derived RG equations, the analysis of the anomalous dimension 
near the non-Gaussian IR fixed point, and the construction of a scale-dependent gravitational interaction 
provide the basis for the phenomenological investigation presented here. The numerical trend toward flatter 
rotation curves as \(\eta\) approaches \(1/2\) may suggest a possible connection between IR gravitational 
dynamics and galactic kinematics, conditional on the adopted effective force law. However, establishing the 
physical significance of this behavior requires further theoretical analysis and systematic observational 
tests. The present results should therefore be viewed as a motivation for further investigation of RG-improved gravity, rather than as evidence that the proposed mechanism fully explains galactic rotation curves or replaces 
the standard dark matter description.

\acknowledgments
SB would like to thank the Department of Physics, IIT(ISM) Dhanbad, for its support in completing this project.

\bibliographystyle{unsrt}
\bibliography{draft}

\appendix
\section{Evaluation of the Sunset diagram in the Graviton Self-Energy}\label{App 1}
In this appendix, we explicitly derive the mathematical expression that we obtain
for the one-loop self-energy diagram for gravitons in the low-energy theory that we considered.
We may start writing the integral expression in the following form using the Feynman parameters
\begin{equation}\label{A 1}
\mathcal{M}_{\mu\nu\rho\sigma}^{(3)} = \frac{\kappa^{2}}{2}\int_{0}^{1}dx\int
\frac{d^{D}p}{(2\pi)^{D}}\frac{\mathcal{N}_{\mu\nu\rho\sigma}(p, k)}{(p^{2} + \Delta)^{2}}, \ 
\Delta = m^{2} + x(1 - x)k^{2},
\end{equation}
where
\begin{equation}\label{A 2}
\mathcal{N}_{\mu\nu\rho\sigma} = \mathcal{N}_{\mu\nu}^{(1)}\mathcal{N}_{\rho\sigma}^{(1)}
+ \frac{1}{4}(1 - 2x)^{2}\mathcal{N}_{\mu\nu}^{(2)}\mathcal{N}_{\rho\sigma}^{(2)},
\end{equation}
and
\begin{equation}\label{A 3}
\begin{split}
\mathcal{N}_{\mu\nu}^{(1)} & = p_{\mu}p_{\nu} - x(1 - x)k_{\mu}k_{\nu} - \frac{1}{2}\eta_{\mu\nu}
(p^{2} - k^{2}x(1 - x) + m^{2}) - \xi k^{2}P_{\mu\nu}\\
\mathcal{N}_{\mu\nu}^{(2)} & = p_{\mu}k_{\nu} + p_{\nu}k_{\mu} - \eta_{\mu\nu}p\cdot k.
\end{split}
\end{equation}
Under Wick rotation $p^{0}\mapsto ip^{0}, \ p^{i}\mapsto p^{i}$ (which we will consider later
part of the computation), we find
\begin{equation}\label{A 4}
(p^{2} + \Delta)^{2}\mapsto(p^{2} + \Delta)^{2}.
\end{equation}
Now we may decompose further $\mathcal{N}_{\mu\nu}^{(1)} = A_{\mu\nu} + B_{\mu\nu}$, where
\begin{equation}\label{A 5}
A_{\mu\nu} = - k_{\mu}k_{\nu}x(1 - x) + \frac{1}{2}\eta_{\mu\nu}M^{2} - \xi k^{2}P_{\mu\nu}(k), 
\ B_{\mu\nu} = p_{\mu}p_{\nu} - \frac{1}{2}\eta_{\mu\nu}p^{2}, \ M^{2} = x(1 - x)k^{2} - m^{2}.  
\end{equation}
Now note that
\begin{equation}\label{A 6}
\begin{split}
\mathcal{N}_{\mu\nu}^{(1)}\mathcal{N}_{\rho\sigma}^{(1)} & = B_{\mu\nu}B_{\rho\sigma} + A_{\mu\nu}
A_{\rho\sigma} + A_{\mu\nu}B_{\rho\sigma} + A_{\rho\sigma}B_{\mu\nu}\\
\mathcal{N}_{\mu\nu}^{(2)}\mathcal{N}_{\rho\sigma}^{(2)} & = [p_{\mu}k_{\nu} + p_{\nu}k_{\mu}
- \eta_{\mu\nu}p\cdot k][p_{\rho}k_{\sigma} + p_{\sigma}k_{\rho} - \eta_{\rho\sigma}p\cdot k],
\end{split}
\end{equation}
where
\begin{equation}\label{A 7}
B_{\mu\nu}B_{\rho\sigma} = p_{\mu}p_{\nu}p_{\rho}p_{\sigma} - \frac{1}{2}\eta_{\rho\sigma}p^{2}
p_{\mu}p_{\nu} - \frac{1}{2}\eta_{\mu\nu}p^{2}p_{\rho}p_{\sigma} + \frac{1}{4}\eta_{\mu\nu}
\eta_{\rho\sigma}(p^{2})^{2}.
\end{equation}
We now use the following set of relations
\begin{equation}\label{A 8}
\begin{split}
\int\frac{d^{D}p}{(2\pi)^{D}}p_{\mu}p_{\nu}p_{\rho}p_{\sigma} & f(p^{2}) = \frac{\eta_{\mu\nu}
\eta_{\rho\sigma} + \eta_{\mu\rho}\eta_{\nu\sigma} + \eta_{\mu\sigma}\eta_{\nu\rho}}{D(D + 2)}
\int d^{D}p \ (p^{2})^{2}f(p^{2})\\
\int\frac{d^{D}p}{(2\pi)^{D}}p_{\mu}p_{\nu}p^{2} & f(p^{2}) = \frac{\eta_{\mu\nu}}{D}\int d^{D}p
\ (p^{2})^{2}f(p^{2}),
\end{split}
\end{equation}
as a result of which we obtain 
\begin{equation}\label{A 9}
\int\frac{d^{D}p}{(2\pi)^{D}}\frac{B_{\mu\nu}B_{\rho\sigma}}{(p^{2} + \Delta)^{2}} = C_{\mu\nu
\rho\sigma}^{(4)}\int\frac{d^{D}p}{(2\pi)^{D}}\frac{(p^{2})^{2}}{(p^{2} + \Delta)^{2}},
\end{equation}
where
\begin{equation}\label{A 10}
C_{\mu\nu\rho\sigma}^{(4)} = \frac{\eta_{\mu\rho}\eta_{\nu\sigma} + \eta_{\mu\sigma}\eta_{\nu\rho}
}{D(D + 2)} + \eta_{\mu\nu}\eta_{\rho\sigma}\left(\frac{1}{D(D + 2)} - \frac{1}{D} + \frac{1}{4}
\right).
\end{equation}
Similarly, we find
\begin{equation}\label{A 11}
\langle B_{\rho\sigma}\rangle = \frac{2 - D}{2D}\eta_{\rho\sigma}p^{2},
\end{equation}
where $\langle .\rangle$ represents over a Lorentz-invariant scalar function as mentioned in
equations of (\ref{A 8}). In similar manner, one would find
\begin{equation}\label{A 12}
\begin{split}
\langle\mathcal{N}_{\mu\nu}^{(2)}\mathcal{N}_{\rho\sigma}^{(2)}\rangle & = \langle[p_{\mu}k_{\nu} 
+ p_{\nu}k_{\mu} - \eta_{\mu\nu}p\cdot k][p_{\rho}k_{\sigma} + p_{\sigma}k_{\rho} - \eta_{\rho\sigma}
p\cdot k]\rangle\\
 & = \frac{p^{2}}{D}\Big[\eta_{\mu\rho}k_{\nu}k_{\sigma} + \eta_{\mu\sigma}k_{\nu}k_{\rho}
 + \eta_{\nu\rho}k_{\mu}k_{\sigma} + \eta_{\nu\sigma}k_{\mu}k_{\rho} - 2\eta_{\rho\sigma}
 k_{\mu}k_{\nu}\\
 & - 2\eta_{\mu\nu}k_{\rho}k_{\sigma} + k^{2}\eta_{\mu\nu}\eta_{\rho\sigma}\Big].
\end{split}
\end{equation}
As a consequence, we obtain the following result
\begin{equation}\label{A 13}
\begin{split}
\mathcal{M}_{\mu\nu\rho\sigma}^{(3)} & = \frac{\kappa^{2}}{2}\int_{0}^{1}dx\int\frac{d^{D}p}{(2\pi)^{D}}
\Bigg[(p^{2})^{2}\frac{C_{\mu\nu\rho\sigma}^{(4)}}{(p^{2} + \Delta)^{2}} + \left(\frac{2 - D}{2D}\right)
\frac{p^{2}}{(p^{2} + \Delta)^{2}}(\eta_{\mu\nu}A_{\rho\sigma} + \eta_{\rho\sigma}A_{\mu\nu})\\
 & + \frac{A_{\mu\nu}A_{\rho\sigma}}{(p^{2} + \Delta)^{2}} + \frac{1}{4}(1 - 2x)^{2}\frac{p^{2}}{D}
 C_{\mu\nu\rho\sigma}^{(2)}\Bigg],
\end{split}
\end{equation}
where
\begin{equation}\label{A 14}
\begin{split}
C_{\mu\nu\rho\sigma}^{(2)} & = (P_{\mu\nu}P_{\rho\sigma} - P_{\mu\nu}\omega_{\rho\sigma} - P_{\rho\sigma}\omega_{\mu\nu} + \omega_{\mu\nu}\omega_{\rho\sigma}\\
 & + P_{\mu\rho}\omega_{\nu\sigma} + P_{\mu\sigma}\omega_{\nu\rho} + P_{\nu\rho}\omega_{\mu\sigma}
 + P_{\nu\sigma}\omega_{\mu\rho})
\end{split} 
\end{equation}
We now use the following standard results
\begin{equation}\label{A 15}
\begin{split}
J_{0}(\Delta) & = \int\frac{d^{D}p}{(2\pi)^{D}}\frac{1}{(p^{2} + \Delta)^{2}} \sim \frac{i}{(4\pi)
^{2}\varepsilon} + \mathcal{O}(\varepsilon^{0})\\
J_{2}(\Delta) & = \int\frac{d^{D}p}{(2\pi)^{D}}\frac{p^{2}}{(p^{2} + \Delta)^{2}} \sim 
- \frac{2i\Delta}{(4\pi)^{2}\varepsilon} + \mathcal{O}(\varepsilon^{0})\\
J_{4}(\Delta) & = \int\frac{d^{D}p}{(2\pi)^{D}}\frac{(p^{2})^{2}}{(p^{2} + \Delta)^{2}} \sim 
\frac{3i\Delta^{2}}{(4\pi)^{2}\varepsilon} + \mathcal{O}(\varepsilon^{0}),
\end{split}   
\end{equation}
as a consequence of which, we obtain the following result
\begin{equation}\label{A 16}
\begin{split}
\mathcal{M}_{\mu\nu\rho\sigma}^{(3)} & = \frac{\kappa^{2}}{2(4\pi)^{2}\varepsilon}\int_{0}^{1}dx
\Bigg[3\Delta^{2}C_{\mu\nu\rho\sigma}^{(4)} + \frac{1}{2}\Delta(\eta_{\mu\nu}A_{\rho\sigma}
+ \eta_{\rho\sigma}A_{\mu\nu}) + A_{\mu\nu}A_{\rho\sigma}\\
 & - \frac{1}{4(D - 2)}(1 - 2x)^{2}\Delta C_{\mu\nu\rho\sigma}^{(2)}\Bigg].
\end{split}
\end{equation}
Using the following integrals
\begin{equation}\label{A 17}
\begin{split}
\mathcal{I}_{1} & = \int_{0}^{1}dx \ 3\Delta^{2}C_{\mu\nu\rho\sigma}^{(4)} = C_{\mu\nu\rho\sigma}^{(4)}
\left(3m^{4} + m^{2}k^{2} + \frac{1}{10}k^{4}\right)\\
\mathcal{I}_{2} & = \frac{1}{2}\int_{0}^{1}dx \ \Delta(\eta_{\mu\nu}A_{\rho\sigma} + \eta_{\rho\sigma}
A_{\mu\nu})\\
 & = \frac{1}{2}\eta_{\mu\nu}\eta_{\rho\sigma}\left(- m^{4} + \frac{1}{30}k^{4}\right) - \frac{1}{12}
 \left(m^{2} + \frac{1}{5}k^{2}\right)(\eta_{\mu\nu}k_{\rho}k_{\sigma} + \eta_{\rho\sigma}k_{\mu}k_{\nu})\\
 & - \frac{1}{2}\xi k^{2}\left(m^{2} + \frac{1}{6}k^{2}\right)(\eta_{\mu\nu}P_{\rho\sigma} + \eta_{\rho
 \sigma}P_{\mu\nu})\\
\int_{0}^{1}dx \ & \Delta A_{\alpha\beta} = - \eta_{\alpha\beta}\left(\frac{1}{2}m^{4} + \frac{1}{60}
k^{4}\right) - k_{\alpha}k_{\beta}\left(\frac{1}{6}m^{2} + \frac{1}{30}k^{2}\right) - \xi k^{2}P_{\alpha
\beta}\left(m^{2} + \frac{1}{6}k^{2}\right)\\
\mathcal{I}_{3} & = \int_{0}^{1}A_{\mu\nu}A_{\rho\sigma}dx = \frac{1}{4}m^{4}\eta_{\mu\nu}\eta_{\rho
\sigma} + \frac{1}{2}\xi m^{2}k^{2}(\eta_{\mu\nu}P_{\rho\sigma} + \eta_{\rho\sigma}P_{\mu\nu}) + \xi 
k^{4}P_{\mu\nu}P_{\rho\sigma}\\
 & + \frac{1}{12}m^{2}(\eta_{\mu\nu}k_{\rho}k_{\sigma} + \eta_{\rho\sigma}k_{\mu}k_{\nu}) - \frac{1}{12}
 m^{2}k^{2}\eta_{\mu\nu}\eta_{\rho\sigma} + \frac{1}{6}\xi k^{2}(P_{\mu\nu}k_{\rho}k_{\sigma} + P_{\rho
 \sigma}k_{\mu}k_{\nu})\\
 & - \frac{1}{12}\xi k^{4}(P_{\mu\nu}\eta_{\rho\sigma} + P_{\rho\sigma}\eta_{\mu\nu}) + \frac{1}{30}
 k_{\mu}k_{\nu}k_{\rho}k_{\sigma} - \frac{1}{60}k^{2}(\eta_{\mu\nu}k_{\rho}k_{\sigma} + \eta_{\rho\sigma}
 k_{\mu}k_{\nu}) + \frac{1}{120}k^{4}\eta_{\mu\nu}\eta_{\rho\sigma}\\
\mathcal{I}_{4} & = - \frac{1}{8}C_{\mu\nu\rho\sigma}^{(2)}\int_{0}^{1}(1 - 2x)^{2}\Delta \ dx = 
- \frac{1}{24}C_{\mu\nu\rho\sigma}^{(2)}\left(m^{2} + \frac{k^{2}}{10}\right),
\end{split}
\end{equation}
appropriately into the equation (\ref{A 16}), we finally obtain the result in (\ref{Eq. 3.3}).

\section{Evaluation of the Sunset diagram in Scalar Self-Energy}\label{App 2}
In this appendix, we explicitly derive the mathematical expression that we obtain
for the one-loop self-energy diagram for the scalar field in the low-energy theory that we considered.
After introducing a Feynman parameter, the integral expression in (\ref{Eq. 4.2}) can be reduced to
the following form
\begin{equation}\label{B 1}
\begin{split}
\mathcal{M}_{\phi} & = \frac{\kappa^{2}}{16}\int_{0}^{1}dx\int\frac{d^{D}l}{(2\pi)^{D}}
\frac{1}{(l^{2} + \Delta)^{2}}\Bigg[2p_{\mu}p_{\nu}(1 - x) - \eta_{\mu\nu}[p^{2}(1 - 2x) + m^{2}]
+ p_{\mu}l_{\nu} + p_{\nu}l_{\mu}\\
 & - 2\eta_{\mu\nu}p\cdot l - 2\xi(l^{2} - 2l\cdot p x + p^{2}x^{2})P_{\mu\nu}\Bigg]\Bigg[2p_{\rho}
 p_{\sigma}(1 - x) - \eta_{\rho\sigma}[p^{2}(1 - 2x) + m^{2}] + p_{\rho}l_{\sigma} + p_{\sigma}l_{\rho}\\
 & - 2\eta_{\rho\sigma}p\cdot l - 2\xi(l^{2} - 2l\cdot px + p^{2}x^{2})P_{\rho\sigma}\Bigg][\eta_{\mu\rho}
 \eta_{\nu\sigma} + \eta_{\mu\sigma}\eta_{\nu\rho} - \eta_{\mu\nu}\eta_{\rho\sigma}],
\end{split}
\end{equation}
where $\Delta = m^{2}x + p^{2}x(1 - x)$. Defining the following quantities
\begin{equation}\label{B 2}
\begin{split}
\mathcal{N}_{\mu\nu}^{(1)} & = 2p_{\mu}p_{\nu}(1 - x) - \eta_{\mu\nu}[p^{2}(1 - 2x) + m^{2}]
- 2\xi(l^{2} + p^{2}x^{2})P_{\mu\nu}\\
\mathcal{N}_{\mu\nu}^{(2)} & = p_{\mu}l_{\nu} + p_{\nu}l_{\mu} - 2\eta_{\mu\nu}p\cdot l + 4\xi
l\cdot p x P_{\mu\nu},
\end{split}
\end{equation}
we may express $\mathcal{M}_{\phi}$ as
\begin{equation}\label{B 3}
\mathcal{M}_{\phi} = \frac{\kappa^{2}}{16}\int_{0}^{1}dx\int\frac{d^{D}k}{(2\pi)^{D}}\frac{1}{(l^{2}
+ \Delta)^{2}}[2(\mathcal{N}_{\mu\nu}^{(1)}\mathcal{N}^{(1)\mu\nu} + \mathcal{N}_{\mu\nu}^{(2)}
\mathcal{N}^{(2)\mu\nu}) - \mathcal{N}^{(1) 2} - \mathcal{N}^{(2) 2}],
\end{equation}
where $\mathcal{N}^{(1)}$ and $\mathcal{N}^{(2)}$ are the traces of $\mathcal{N}_{\mu\nu}^{(1)}$, and
$\mathcal{N}_{\mu\nu}^{(2)}$, respectively. After doing the tensor contractions explicitly, we obtain
the following results
\begin{equation}\label{B 4}
\begin{split}
\mathcal{N}_{\mu\nu}^{(1)}\mathcal{N}^{(1)\mu\nu} & = 4p^{4}(1 - x)^{2} - 4p^{2}(1 - x)[p^{2}(1 - 2x)
+ m^{2}] - 8\xi(l^{2} + p^{2}x^{2})p^{\mu}p^{\nu}(1 - x)P_{\mu\nu}\\
 & + 4[p^{2}(1 - 2x) + m^{2}]^{2} + 12\xi (l^{2} + p^{2}x^{2})[p^{2}(1 - 2x) + m^{2}] + 12\xi^{2}
 (l^{2} + p^{2}x^{2})^{2}\\
\mathcal{N}_{\mu\nu}^{(2)}\mathcal{N}^{(2)\mu\nu} & = 2[p^{2}l^{2} + (p\cdot l)^{2}] - 8(p\cdot l)^{2}
+ 16x\xi p\cdot l p^{\mu}l^{\nu}P_{\mu\nu} + 16(p\cdot l)^{2} - 24\xi(p\cdot l)^{2}x\\
 & + 48\xi^{2}x^{2}(p\cdot l)^{2},
\end{split}
\end{equation}
where
\begin{equation}\label{B 5}
P_{\mu\nu} = \eta_{\mu\nu} - \frac{(l - px)_{\mu}(l - px)_{\nu}}{(l - px)^{2}}.
\end{equation}
The above result eventually leads to the following outcome
\begin{equation}\label{B 6}
\begin{split}
2 & (\mathcal{N}_{\mu\nu}^{(1)}\mathcal{N}^{(1)\mu\nu} + \mathcal{N}_{\mu\nu}^{(2)}\mathcal{N}^{(2)
\mu\nu}) - \mathcal{N}^{(1) 2} - \mathcal{N}^{(2) 2}\\
 & = 8p^{4}(1 - x)^{2} - 8p^{2}(1 - x)[p^{2}(1 - 2x) + m^{2}] - 16\xi(l^{2} + p^{2}x^{2})p^{\mu}p^{\nu}
 P_{\mu\nu}(1 - x)\\
 & + 8[p^{2}(1 - 2x) + m^{2}]^{2} + 12\xi(l^{2} + p^{2}x^{2})[p^{2}(1 - 2x) + m^{2}] + 12\xi^{2}
 (l^{2} + p^{2}x^{2})^{2}\\
 & + 4[p^{2}l^{2} + (p\cdot l)^{2}] + 16(p\cdot l)^{2} + 32x\xi(p\cdot l)p^{\mu}l^{\nu}P_{\mu\nu}
 - 48\xi x(p\cdot l)^{2} + 96\xi^{2}x^{2}(p\cdot l)^{2}\\
 & - 4[p^{2}(1 - 3x) + 2m^{2}]^{2} - 36\xi^{2}(l^{2} + p^{2}x^{2})^{2} - 24\xi[p^{2}(1 - 3x) + m^{2}]
 (l^{2} + p^{2}x^{2})\\
 & - 36(1 - 2\xi x)^{2}(p\cdot l)^{2}.
\end{split}
\end{equation}
We now make the following approximation which holds in the UV limit ($l\rightarrow\infty$)
in which we are interested in
\begin{equation}\label{B 7}
\begin{split}
 & 2(p\cdot l)x p^{\mu}l^{\nu}P_{\mu\nu} - (l^{2} + p^{2}x^{2})p^{\mu}p^{\nu}P_{\mu\nu}(1 - x)\\
 & \rightarrow 0 - (l^{2} + p^{2}x^{2})p^{\mu}p^{\nu}(1 - x)\left(\eta_{\mu\nu} - \frac{l_{\mu}
 l_{\nu}}{l^{2}}\right) \sim - \frac{3}{4}(l^{2} + p^{2}x^{2})p^{2}(1 - x),
\end{split}
\end{equation}
as $\langle l_{\mu}l_{\nu}\rangle = \frac{l^{2}}{4}\eta_{\mu\nu}$. Under this approximation, one may
obtain
\begin{equation}\label{B 8}
\begin{split}
\langle & 2(\mathcal{N}_{\mu\nu}^{(1)}\mathcal{N}^{(1)\mu\nu} + \mathcal{N}_{\mu\nu}^{(2)}
\mathcal{N}^{(2)\mu\nu}) - \mathcal{N}^{(1) 2} - \mathcal{N}^{(2) 2}\rangle\\
 & = \frac{1}{(4\pi)^{2}\varepsilon}\Bigg[8p^{4}(1 - x)^{2} - 8p^{2}(1 - x)[p^{2}(1 - 2x) + m^{2}]
 - 16\xi(2\Delta + p^{2}x^{2})\times\frac{3}{4}p^{2}(1 - x)\\
 & + 8[p^{2}(1 - 2x) + m^{2}]^{2} + 12\xi[p^{2}(1 - 2x) + m^{2}](2\Delta + p^{2}x^{2}) + 12\xi^{2}
 (3\Delta^{2} + 4\Delta p^{2}x^{2} + p^{4}x^{4})\\
 & + 5p^{2}\times(2\Delta) + 4p^{2}\times(2\Delta) - 12\xi x p^{2}\times(2\Delta) + 24\xi^{2}p^{2}
 x^{2}\times(2\Delta) - 4[p^{2}(1 - 3x) + 2m^{2}]^{2}\\
 & - 36\xi(3\Delta^{2} + 4\Delta p^{2}x^{2} + p^{4}x^{4}) - 24\xi[p^{2}(1 - 3x) + m^{2}](2\Delta 
 + p^{2}x^{2}) - 9(1 - 2\xi x)^{2}p^{2}\times(2\Delta)\Bigg],
\end{split}
\end{equation}
where $\Delta = p^{2}x(1 - x) + m^{2}x$. Upon integration over $x$, the above expression eventually
leads to the result as mentioned in (\ref{Eq. 4.3}).

\section{Triangle diagram evaluation}\label{App 3}
Here, we explicitly derive the mathematical expression that we obtain for the 
one-loop triangle diagram associated with the 3-point interaction vertex between gravitons and 
the scalar particles in the low-energy theory that we considered. The numerator of the integrand 
in (\ref{Eq. 5.2}) can be expressed as
\begin{equation}\label{C 1}
\begin{split}
\mathcal{N}_{\mu\nu} & = A_{\alpha\beta}B_{\rho\sigma}(\eta^{\alpha\rho}\eta^{\beta\sigma}
+ \eta^{\alpha\sigma}\eta^{\beta\rho} - \eta^{\alpha\beta}\eta^{\rho\sigma})H_{\mu\nu}\\
A_{\alpha\beta} & = A_{\alpha\beta}^{(0)} + \xi A_{\alpha\beta}^{(1)}, \ B_{\rho\sigma} = 
B_{\rho\sigma}^{(0)} + \xi B_{\rho\sigma}^{(1)},
\end{split}
\end{equation}
and hence
\begin{equation}\label{C 2}
\begin{split}
\mathcal{N}_{\mu\nu} & = [2A_{\alpha\beta}B^{\alpha\beta} - A_{ \ \alpha}^{\alpha}B_{ \ \beta}
^{\beta}]H_{\mu\nu}\\
 & = \Big[2[A_{\alpha\beta}^{(0)}B^{(0)\alpha\beta} + \xi(A_{\alpha\beta}^{(0)}B^{(1)\alpha\beta}
 + A_{\alpha\beta}^{(1)}B^{(0)\alpha\beta}) + \xi^{2}A_{\alpha\beta}^{(1)}B^{(1)\alpha\beta}]\\
 & - A^{(0)}B^{(0)} - \xi(A^{(0)}B^{(1)} + A^{(1)}B^{(0)}) - \xi^{2}A^{(1)}B^{(1)}\Big]H_{\mu\nu},
\end{split} 
\end{equation}
where
\begin{equation}\label{C 3}
\begin{split}
A_{(0)\alpha\beta}B^{(0)\alpha\beta} & = 4(Q^{2})^{2} - 2k^{2}Q^{2} - 2(Q\cdot k)^{2}\\
A_{\alpha\beta}^{(0)}B^{(1)\alpha\beta} & + A_{\alpha\beta}^{(1)}B^{(0)\alpha\beta} = 0\\
A_{\alpha\beta}^{(1)}B^{(1)\alpha\beta} & = 12(k^{2})^{2}\\
A^{(0)}B^{(0)} & = 4[(Q^{2})^{2} - (Q\cdot k)^{2}]\\
A^{(0)}B^{(1)} & + A^{(1)}B^{(0)} = 0\\
A^{(1)}B^{(1)} & = 36(k^{2})^{2}.
\end{split}
\end{equation}
The above results eventually lead to the following expression
\begin{equation}\label{C 4}
\begin{split}
\mathcal{N}_{\mu\nu} & = 4(1 - 4\xi)(Q^{2}\eta_{\mu\nu} - Q_{\mu}Q_{\nu})(Q^{4} - k^{2}Q^{2}
- 3\xi k^{4})\\
 & + 4\left(k_{\mu}k_{\nu} - \frac{1}{2}\eta_{\mu\nu}k^{2}\right)(Q^{4} - k^{2}Q^{2} - 3\xi^{2}
 k^{4}).
\end{split}
\end{equation}
On the other hand, we may express the denominator as
\begin{equation}\label{C 5}
\frac{1}{\mathcal{D}} = \frac{1}{2k^{4}}\left(\frac{1}{k^{2} + 2Q\cdot k} + \frac{1}{k^{2}
- 2Q\cdot k}\right).
\end{equation}
We can therefore write the integral in the following form
\begin{equation}\label{C 6}
\begin{split}
\mathcal{I}_{\mu\nu} & = \int_{k}\sum_{s = \pm}\frac{2}{(k^{2})^{2}(k^{2} + 2sk\cdot Q)}
\Bigg[(1 - 4\xi)(Q^{2}\eta_{\mu\nu} - Q_{\mu}Q_{\nu})(Q^{4} - k^{2}Q^{2}
- 3\xi k^{4})\\
 & + \left(k_{\mu}k_{\nu} - \frac{1}{2}\eta_{\mu\nu}k^{2}\right)(Q^{4} - k^{2}Q^{2} - 3
\xi^{2}k^{4})\Bigg]\\
 & = \sum_{s = \pm}\int\frac{d^{D}k}{(2\pi)^{D}}\int_{0}^{1}dx \frac{4(1 - x)}{[(k + sx Q)^{2}
 - Q^{2}x^{2}]^{3}}\Bigg[(1 - 4\xi)(Q^{2}\eta_{\mu\nu} - Q_{\mu}Q_{\nu})(Q^{4} - k^{2}Q^{2}
- 3\xi k^{4})\\
 & + \left(k_{\mu}k_{\nu} - \frac{1}{2}\eta_{\mu\nu}k^{2}\right)(Q^{4} - k^{2}Q^{2} - 3
\xi^{2}k^{4})\Bigg].
\end{split}
\end{equation}
After shifting the loop momentum by $l = k + sx Q$, we may decompose the above integral as
$\mathcal{I}_{\mu\nu} = \mathcal{I}_{\mu\nu}^{1} + \mathcal{I}_{\mu\nu}^{2}$ where
\begin{equation}\label{C 7}
\begin{split}
\mathcal{I}_{\mu\nu}^{2} & = 4\sum_{s = \pm}\int_{0}^{1}dx \ (1 - 4\xi)\mathcal{P}_{\mu\nu}^{Q}
\langle Q^{4} - Q^{2}(l^{2} + Q^{2}x^{2}) - 3\xi^{2}[l^{4} + 2l^{2}x^{2}Q^{2} + x^{4}Q^{4}
+ 4x^{2}(l\cdot Q)^{2}]\rangle,
\end{split}
\end{equation}
and $\mathcal{P}_{\mu\nu}^{Q} = Q^{2}\eta_{\mu\nu} - Q_{\mu}Q_{\nu}$ and $\langle . \rangle$
denotes here integral over shifted loop momentum $l$. Using the following results
\begin{equation}\label{C 8}
\begin{split}
\int_{l}\frac{1}{(l^{2} + \Delta)^{3}} & = \text{finite}, \ \int_{l}\frac{l^{2}}{(l^{2} + \Delta)
^{3}} = \frac{i}{(16\pi^{2})\varepsilon}\\
\int_{l}\frac{l^{4}}{(l^{2} + \Delta)^{3}} & = - \frac{3i\Delta}{16\pi^{2}\varepsilon}, \ 
\int_{l}\frac{l^{6}}{(l^{2} + \Delta)^{3}} = \frac{6i\Delta^{2}}{16\pi^{2}\varepsilon}, \ 
\Delta = - Q^{2}x^{2},
\end{split}
\end{equation}
we obtain
\begin{equation}\label{C 9}
\mathcal{I}_{\mu\nu}^{2} = - 4(1 - 4\xi)(1 + 3\xi^{2})\mathcal{P}_{\mu\nu}^{Q}Q^{2}\times
\frac{i}{16\pi^{2}\varepsilon} + \mathcal{O}(\varepsilon^{0}).
\end{equation}
On the other hand, $\mathcal{I}_{\mu\nu}^{1}$ is expressed as
\begin{equation}\label{C 10}
\begin{split}
\mathcal{I}_{\mu\nu}^{1} & = 4\sum_{s = \pm}\Big\langle\left[l_{\mu}l_{\nu} - \frac{1}{2}
\eta_{\mu\nu}(l^{2} + x^{2}Q^{2}) + Q_{\mu}Q_{\nu}x^{2}\right]\\
 & \times\left[Q^{4} - Q^{2}(l^{2} + x^{2}Q^{2}) - 3\xi^{2}[(l^{2} + x^{2}Q^{2})^{2} + 4
 x^{2}(l\cdot Q)^{2}]\right]\\
 & + [\eta_{\mu\nu}l\cdot Q sx - xs(Q_{\mu}l_{\nu} + Q_{\nu}l_{\mu})][2Q^{2}l\cdot Q sx
 + 12\xi^{2}(l^{2} + x^{2}Q^{2})(l\cdot Q)sx]\Big\rangle .
\end{split}
\end{equation}
Collecting all terms with even powers of $s$ and $l$, one may find the following integral
expression
\begin{equation}\label{C 11}
\begin{split}
\mathcal{I}_{\mu\nu}^{1} & = 4\sum_{s = \pm}\int_{0}^{1}dx \ (1 - x)\Bigg[\frac{Q^{4}}{4}
\eta_{\mu\nu} - \frac{1}{2}\eta_{\mu\nu}Q^{4} - x^{2}Q^{4}\eta_{\mu\nu} + \frac{5}{2}x^{2}
Q^{4}\eta_{\mu\nu} - Q^{2}Q_{\mu}Q_{\nu}x^{2}\\
 & - 3\xi^{2}\left[\eta_{\mu\nu}\left(3 + \frac{1}{4}\right)x^{4}Q^{4} + \frac{x^{4}Q^{2}}{2}
 (Q^{2}\eta_{\mu\nu} + 2Q_{\mu}Q_{\nu})\right] + \frac{3\xi^{2}}{2}\eta_{\mu\nu}\times(22x^{4}
 Q^{4})\\
 & + \frac{1}{2}x^{2}Q^{4}\eta_{\mu\nu} - x^{2}Q^{2}Q_{\mu}Q_{\nu} + 12\xi^{2}x^{4}Q^{4}
 \eta_{\mu\nu} - 24\xi^{2}x^{4}Q^{2}Q_{\mu}Q_{\nu}\Bigg]\frac{i}{(4\pi)^{2}\varepsilon},
\end{split}
\end{equation}
which upon evaluation one may find the result
\begin{equation}\label{C 12}
\mathcal{I}_{\mu\nu}^{1} = 8\left[\left(Q^{4}\eta_{\mu\nu} - Q^{2}Q_{\mu}Q_{\nu}\right)\left(
\frac{1}{24} + \frac{3\xi^{2}}{20}\right) - \frac{1}{8}Q^{2}Q_{\mu}Q_{\nu} - \frac{3\xi^{2}}{4}
Q^{2}Q_{\mu}Q_{\nu}\right]\frac{i}{(4\pi)^{2}\varepsilon}.
\end{equation}

\section{Evaluation of the Vertex Sunset Diagram}\label{App 4}
Here, we provide a detailed derivation for the mathematical expression that we 
obtain for the other one-loop 3-point interaction diagram between gravitons and scalar particles 
in the low-energy theory that we considered. In order to find the expression of $\mathcal{M}_{2}
^{(I)}$, we first note that
\begin{equation}\label{D 1}
2S^{\rho\sigma} - \eta^{\rho\sigma}S = 4Q^{\rho}Q^{\sigma} + 2(Q^{\rho}k^{\sigma} + Q^{\sigma}
k^{\rho}) - 2Q^{2}\eta^{\rho\sigma} + 2\xi(k^{2}\eta^{\rho\sigma} + 2k^{\rho}k^{\sigma}).
\end{equation}
With this we obtain an integral of the following form
\begin{equation}\label{D 2}
\begin{split}
J_{\mu\nu} & = \int\frac{d^{D}k}{(2\pi)^{D}}\frac{1}{k^{2}(k^{2} + 2Q\cdot k)}\Big[4Q^{\rho}
Q^{\sigma} - 2Q^{2}\eta^{\rho\sigma} + 2\xi(k^{2}\eta^{\rho\sigma} + 2k^{\rho}k^{\sigma})
+ 2(Q^{\rho}k^{\sigma} + Q^{\sigma}k^{\rho})\Big]\\
 & \times \Bigg[a\Big[-\frac{1}{4}\eta_{\mu\nu}(Q_{\rho}k_{\sigma} + Q_{\sigma}k_{\rho})
 - \frac{1}{4}\eta_{\rho\sigma}(Q_{\mu}k_{\nu} + Q_{\nu}k_{\mu}) - \frac{1}{4}Q\cdot k
 (\eta_{\mu\nu}\eta_{\rho\sigma} - \eta_{\mu\rho}\eta_{\nu\sigma} - \eta_{\mu\sigma}
 \eta_{\nu\rho})\\
 & - \frac{1}{2}\eta_{\mu\nu}Q_{\rho}Q_{\sigma} - \frac{1}{2}\eta_{\rho\sigma}Q_{\mu}Q_{\nu}
 - \frac{Q^{2}}{2}(\eta_{\mu\nu}\eta_{\rho\sigma} - \eta_{\mu\rho}\eta_{\nu\sigma} - \eta_{\mu\sigma}
 \eta_{\nu\rho})\Big]\\
 & + b\xi\Big[-\eta_{\mu\nu}\eta_{\rho\sigma}(k^{2} + 4Q^{2}) + \eta_{\rho\sigma}(k_{\mu}k_{\nu}
 + 4Q_{\mu}Q_{\nu}) + \eta_{\mu\nu}(k_{\rho}k_{\sigma} + 4Q_{\rho}Q_{\sigma})\\
 & + \frac{1}{2}(k^{2} + 4Q^{2})(\eta_{\mu\rho}\eta_{\nu\sigma} + \eta_{\mu\sigma}\eta_{\nu\rho})
 - \frac{1}{2}(k_{\mu}k_{\sigma}\eta_{\nu\rho} + k_{\mu}k_{\rho}\eta_{\nu\sigma} + k_{\nu}k_{\sigma}
 \eta_{\mu\rho} + k_{\nu}k_{\rho}\eta_{\mu\sigma})\\
 & - 2(Q_{\mu}Q_{\sigma}\eta_{\nu\rho} + Q_{\mu}Q_{\rho}\eta_{\nu\sigma} + Q_{\nu}Q_{\sigma}
 \eta_{\mu\rho} + Q_{\nu}Q_{\rho}\eta_{\mu\sigma})\Big]\Bigg].
\end{split}
\end{equation}
Introducing the Feynman parameter and decomposing the expressions in terms of powers of $\xi$,
we obtain the following expression of the numerator for the term with coefficient $\xi^{2}$ in
terms of the shifted momentum $l = k + xQ$
\begin{equation}\label{D 3}
\begin{split}
2b\xi^{2} & \Bigg[-2\eta_{\mu\nu}[(l^{2} + x^{2}Q^{2})^{2} + 4(l\cdot Q)^{2}x^{2} - 4(l\cdot Q)
(l^{2} + Q^{2}x^{2})x] - 16(Q^{2}\eta_{\mu\nu} - Q_{\mu}Q_{\nu})\\
 & \times (l^{2} + Q^{2}x^{2} - 2x(l\cdot Q)) + 8\eta_{\mu\nu}[(Q\cdot l)^{2} + Q^{4}x^{2} - 2x
 Q^{2}(Q\cdot l)] + 2(l^{2} + Q^{2}x^{2} - 2x l\cdot Q)\\
 & \times [l_{\mu}l_{\nu} - x(Q_{\mu}l_{\nu} + Q_{\nu}l_{\mu}) + x^{2}Q_{\mu}Q_{\nu}] + 8Q^{2}
 [l_{\mu}l_{\nu} - x(Q_{\mu}l_{\nu} + Q_{\nu}l_{\mu}) + x^{2}Q_{\mu}Q_{\nu}]\\
 & - 8(Q\cdot l)(Q_{\mu}l_{\nu} + Q_{\nu}l_{\mu}) - 16x^{2}Q^{2}Q_{\mu}Q_{\nu}\Bigg],
\end{split}
\end{equation}
which upon integration over shifted loop momentum $l$ and Feynman parameter $x$ can be expressed
as 
\begin{equation}\label{D 4}
\begin{split}
2b\xi^{2} & \Big[-16Q^{2}\left(Q^{2}\eta_{\mu\nu} - Q_{\mu}Q_{\nu}\right) + \frac{1}{2}Q^{2}\left(
Q^{2}\eta_{\mu\nu} - Q_{\mu}Q_{\nu}\right)\\
 & + \frac{4}{3}Q^{2}\left(Q^{2}\eta_{\mu\nu} - Q_{\mu}Q_{\nu}\right) - \frac{3}{2}Q^{2}Q_{\mu}
 Q_{\nu}\Big]\frac{i}{16\pi^{2}\varepsilon}.
\end{split}
\end{equation}
In case of linear order in $\xi$, one finds two terms of which the first one is 
\begin{equation}\label{D 5}
\begin{split}
2b\xi & \Bigg[-\eta_{\mu\nu}Q^{2}(k^{2} + 4Q^{2}) + Q^{2}(k_{\mu}k_{\nu} + 4Q_{\mu}Q_{\nu})
+ \eta_{\mu\nu}[(Q\cdot k)^{2} + 4Q^{4}] + (k^{2} + 4Q^{2})Q_{\mu}Q_{\nu}\\
 & - (k\cdot Q)(Q_{\mu}k_{\nu} + Q_{\nu}k_{\mu}) - 8Q^{2}Q_{\mu}Q_{\nu} + 3Q^{2}\eta_{\mu\nu}
 (k^{2} + 4Q^{2}) - 3Q^{2}(k_{\mu}k_{\nu} + 4Q_{\mu}Q_{\nu})\\
 & + \eta_{\mu\nu}[(Q\cdot k)^{2} + 4Q^{4} - Q^{2}k^{2} - 4Q^{4}] + (k^{2} + 4Q^{2})(Q_{\mu}
 Q_{\nu} - Q^{2}\eta_{\mu\nu})\\
 & - \frac{1}{2}[2Q\cdot k(Q_{\mu}k_{\nu} + Q_{\nu}k_{\mu}) - 4Q^{2}k_{\mu}k_{\nu}]\Bigg],
\end{split}
\end{equation}
which, upon integration over shifted loop momentum $l$ and Feynman parameter integral lead to the
following result
\begin{equation}\label{D 6}
\frac{2ib\xi}{16\pi^{2}\varepsilon}[9Q^{2}(\eta_{\mu\nu}Q^{2} - Q_{\mu}Q_{\nu}) + Q^{2}Q_{\mu}
Q_{\nu}].
\end{equation}
On the other hand, the second term linear in $\xi$ is expressed as
\begin{equation}\label{D 7}
\begin{split}
a\xi & \Big[-3Q\cdot k k^{2}\eta_{\mu\nu} - 3k^{2}(Q_{\mu}k_{\nu} + Q_{\nu}k_{\mu}) + 2Q\cdot k
k_{\mu}k_{\nu} - 5k^{2}Q^{2}\eta_{\mu\nu}\\
 & - 2\eta_{\mu\nu}(k\cdot Q)^{2} - 6k^{2}Q_{\mu}Q_{\nu} + 4Q^{2}k_{\mu}k_{\nu}\Big],
\end{split}
\end{equation}
which upon integral over shifted loop momentum $l$ and Feynman parameter integral lead to the
following result
\begin{equation}\label{D 8}
\frac{ia\xi}{16\pi^{2}\varepsilon}\left[\left(Q^{2}\eta_{\mu\nu} - Q_{\mu}Q_{\nu}\right)Q^{2}
\left(-1 - \frac{1}{4} - \frac{2}{3}\right) + Q^{2}Q_{\mu}Q_{\nu}\left(-4 - \frac{1}{4}\right)
\right].
\end{equation}
Similarly, for $\xi^{0}$ order, we also find two terms of which the first one is
\begin{equation}\label{D 9}
- \Bigg[- \frac{1}{2}\eta_{\mu\nu}Q^{2}Q\cdot k + \frac{1}{2}\eta_{\rho\sigma}Q^{2}(Q_{\mu}
k_{\nu} + Q_{\nu}k_{\mu}) + Q\cdot k Q_{\mu}Q_{\nu} - \frac{1}{2}Q^{4}\eta_{\mu\nu} + 3Q^{2}
Q_{\mu}Q_{\nu}\Bigg],
\end{equation}
which again upon integral over shifted loop momentum $l$ and Feynman parameter integral lead 
to the following result
\begin{equation}\label{D 10}
\frac{i}{16\pi^{2}\varepsilon}\left(\frac{1}{4}\eta_{\mu\nu}Q^{4} - 2Q^{2}Q_{\mu}Q_{\nu}\right).
\end{equation}
The second term in the same order ($\mathcal{O}(\xi^{0})$), we find
\begin{equation}\label{D 11}
a[-2\eta_{\mu\nu}(Q\cdot k)^{2} - \eta_{\mu\nu}Q^{2}k^{2} + 2\eta_{\mu\nu}Q^{4} - Q^{2}Q_{\mu}
Q_{\nu}],
\end{equation}
and upon integral over shifted loop momentum $l$ and Feynman parameter integral lead to the 
following result
\begin{equation}\label{D 11}
-\frac{ia}{16\pi^{2}\varepsilon}Q^{2}Q_{\mu}Q_{\nu}.
\end{equation}

\section{Evaluation of Vertex Triangle and Sunset Diagrams with Zero Momenta Transfer}\label{App 5}
Here, we provide the main steps in the derivation of the 
mathematical expression that we obtain for the one-loop 3-point interaction vertex diagram between 
gravitons and scalar particles with zero 4-momentum transfer in the low-energy theory that we considered.
First we consider the integral $\mathcal{I}_{\mu\nu}$ in equation (\ref{addition 1}) which we want
to express as
\begin{equation}
\mathcal{I}_{\mu\nu} = \frac{1}{\varepsilon}J_{\mu\nu} + \mathcal{O}(\varepsilon^{0}),
\end{equation}
where
\begin{equation}
J_{\mu\nu} = Ap_{\mu}p_{\nu} + Bm^{2}\eta_{\mu\nu}.
\end{equation}
In a frame where $p^{\mu} = (m, 0, 0, 0)$, we may write $J_{00} = m^{2}(A - B)$ and $J_{ij}
= Bm^{2}\delta_{ij}$. Hence, within this frame
\begin{equation}
A = \frac{J_{00}  + J_{11}}{m^{2}}, \ B = \frac{J_{11}}{m^{2}}.
\end{equation}
Now we use the following relation
\begin{equation}
\frac{1}{k^{2}[(p + k)^{2} + m^{2}]^{2}} = 2\int_{0}^{1}dx \ \frac{1 - x}{[q^{2} + (1 - x)^{2}
m^{2}]^{3}},
\end{equation}
where $q = k + (1 - x)p$, and we also label $M^{2}(x) = (1 - x)^{2}m^{2}$. Defining
\begin{equation}
\begin{split}
T_{\alpha\beta} & \equiv p_{\alpha}r_{\beta} + p_{\beta}r_{\alpha} - \eta_{\alpha\beta}p\cdot k
- 2\xi(\eta_{\alpha\beta}k^{2} - k_{\alpha}k_{\beta})\\
\mathcal{C}^{\alpha\beta\rho\sigma} & = \eta^{\alpha\rho}\eta^{\beta\sigma} + \eta^{\alpha\sigma}
\eta^{\beta\rho} - \eta^{\alpha\beta}\eta^{\rho\sigma},
\end{split}
\end{equation}
where $r_{\mu} = (p + k)_{\mu} = q_{\mu} + xp_{\mu}$. As a result, we find
\begin{equation}
T_{\alpha\beta}T_{\rho\sigma}\mathcal{C}^{\alpha\beta\rho\sigma} = 2T_{\alpha\beta}T^{\alpha\beta}
- (T_{ \ \alpha}^{\alpha})^{2}.
\end{equation}
Defining $U_{\mu\nu} = 2r_{\mu}r_{\nu} - \eta_{\mu\nu}(r^{2} + m^{2})$, we may write
\begin{equation}
\mathcal{I}_{\mu\nu} = - \kappa^{3}\int_{0}^{1}dx \ (1 - x)\int\frac{d^{D}q}{(2\pi)^{D}}
\frac{\mathcal{N}_{\mu\nu}(p, q)}{(q^{2} + M^{2})^{3}},
\end{equation}
where 
\begin{equation}
\mathcal{N}_{\mu\nu}(p, q) = [2T_{\alpha\beta}T^{\alpha\beta} - (T_{ \ \alpha}^{\alpha})^{2}]
U_{\mu\nu}.
\end{equation}
Using the following results
\begin{equation}
\begin{split}
\int\frac{d^{D}q}{(2\pi)^{D}}q_{\mu}q_{\nu}f(q^{2}) & = \frac{\eta_{\mu\nu}}{D}\int\frac{d^{D}q}
{(2\pi)^{D}}q^{2}f(q^{2})\\
\int\frac{d^{D}q}{(2\pi)^{D}}q_{\mu}q_{\nu}q_{\rho}q_{\sim}f(q^{2}) & = \frac{\eta_{\mu\nu}
\eta_{\rho\sigma} + \eta_{\mu\rho}\eta_{\nu\sigma} + \eta_{\mu\sigma}\eta_{\nu\rho}}{D(D + 2)}
\int\frac{d^{D}q}{(2\pi)^{D}}(q^{2})^{2}f(q^{2}),
\end{split}
\end{equation}
and
\begin{equation}
I_{r}(M^{2}) \equiv \int\frac{d^{D}q}{(2\pi)^{D}}\frac{(q^{2})^{r}}{(q^{2} + M^{2})^{3}}
= \frac{i}{(4\pi)^{D/2}}\frac{\Gamma(r + D/2)\Gamma(3 - r - D/2)}{\Gamma(D/2)\Gamma(3)}
(M^{2})^{r + D/2 - 3}, \ r = 0, 1, 2, 3,
\end{equation}
one may obtain the following expansions
\begin{equation}
\begin{split}
\mathcal{N}_{00} & = C_{00}^{(0)} + C_{00}^{(1)}q^{2} + C_{00}^{(2)}(q^{2})^{2} + C_{00}^{(3)}
(q^{2})^{3}\\
\mathcal{N}_{ij} & = C_{ij}^{(0)} + C_{ij}^{(1)}q^{2} + C_{ij}^{(2)}(q^{2})^{2} + C_{ij}^{(3)}
(q^{2})^{3}.
\end{split}
\end{equation}
At $D = 4 - 2\varepsilon$, we find
\begin{equation}
\begin{split}
C_{00}^{(1)} & = 2m^{4}[27x^{4}\xi^{2} - 60x^{3}\xi^{2} + 54x^{2}\xi^{2} - 12x^{2}\xi - 3x^{2}
- 36x\xi^{2} + 15\xi^{2} - 4]\\
C_{00}^{(2)} & = - 2m^{2}(12x^{2}\xi^{2} + 2\xi + 1)\\
C_{00}^{(3)} & = - 6\xi^{2}\\
C_{ij}^{(1)} & = \frac{2m^{4}}{5}\Big[30x^{4}\xi^{2} - 640x^{3}\xi^{2} + 80x^{3}\xi + 544x^{2}
\xi^{2} - 144x^{2}\xi - 9x^{2} - 384x\xi^{2}\\
 & + 9x + 176\xi^{2} - 32\xi - 31\Big]\delta_{ij}\\
C_{ij}^{(2)} & = - \frac{m^{2}}{35}\left[1440x^{2}\xi^{2} + 1152x\xi^{2} - 144x\xi - 352\xi^{2}
+ 720\xi + 81\right]\delta_{ij}\\
C_{ij}^{(3)} & = - \frac{96}{5}\xi^{2}\delta_{ij}. 
\end{split}
\end{equation}
Using the following relations
\begin{equation}
\begin{split}
I_{0}(M^{2}) & = \mathcal{O}(\varepsilon^{0}), \ I_{1}(M^{2}) = \frac{i}{16\pi^{2}}\frac{1}{\varepsilon}
+ \mathcal{O}(\varepsilon^{0})\\
I_{2}(M^{2}) & = - \frac{3iM^{2}}{16\pi^{2}}\frac{1}{\varepsilon} + \mathcal{O}(\varepsilon^{0}), \ 
I_{3}(M^{2}) = \frac{3iM^{4}}{8\pi^{2}}\frac{1}{\varepsilon} + \mathcal{O}(\varepsilon^{0}),
\end{split}
\end{equation}
we may now write
\begin{equation}
\begin{split}
\mathcal{I}_{00} & = - \frac{i\kappa^{3}}{16\pi^{2}\varepsilon}\int_{0}^{1}dx \ (1 - x)\left[C_{00}^{(1)}
 - 3C_{00}^{(2)}M^{2} + 6C_{00}^{(3)}M^{4}\right]\\
  & = - \frac{i\kappa^{3}m^{4}}{16\pi^{2}\varepsilon}(3\xi^{2} + \xi - 3)\\
\mathcal{I}_{11} & = \frac{i\kappa^{3}m^{4}}{48\pi^{2}\varepsilon}(9\xi^{2} + 3\xi - 1).
\end{split}
\end{equation}
As a result, we find
\begin{equation}
A = \frac{i\kappa^{3}m^{2}}{6\pi^{2}\varepsilon}, \ B = \frac{i\kappa^{3}m^{2}}{48\pi^{2}}
(9\xi^{2} + 3\xi - 1),
\end{equation}
which leads to the following relation
\begin{equation}
\mathcal{I}_{\mu\nu} = \frac{i\kappa^{3}}{4\pi^{2}\varepsilon}\left[\frac{2m^{2}}{3}p_{\mu}p_{\nu}
+ \frac{m^{4}}{12}(9\xi^{2} + 3\xi - 1)\eta_{\mu\nu}\right] + \mathcal{O}(\varepsilon^{0}).
\end{equation}
On the other hand, in case of 3-point sunset diagram, we find
\begin{equation}
\mathcal{J}_{\mu\nu} = 4\kappa^{3}\int\frac{d^{D}k}{(2\pi)^{D}}\frac{1}{k^{2}[(p + k)^{2} + m^{2}]}
\mathcal{A}^{\rho\sigma}\mathcal{B}_{\mu\nu\rho\sigma}(p, k),
\end{equation}
where
\begin{equation}
\begin{split}
\mathcal{A}^{\rho\sigma}(p, k) & = 4p^{\rho\sigma} + 2(p^{\rho}k^{\sigma} + p^{\sigma}k^{\rho})
- 2p^{2}\eta^{\rho\sigma} + 2\xi(k^{2}\eta^{\rho\sigma} + 2k^{\rho}k^{\sigma})\\
\mathcal{B}_{\mu\nu\rho\sigma} & = a\mathcal{B}_{\mu\nu\rho\sigma}^{(a)} + \xi b\mathcal{B}_{\mu
\nu\rho\sigma}^{(b)},
\end{split}
\end{equation}
and
\begin{equation}
\begin{split}
\mathcal{B}_{\mu\nu\rho\sigma}^{(a)} & = \frac{1}{4}\eta_{\mu\nu}[2p_{\rho}p_{\sigma} + p_{\rho}
k_{\sigma} + p_{\sigma}k_{\rho}] + \frac{1}{4}\eta_{\rho\sigma}[2p_{\mu}p_{\nu} + p_{\mu}k_{\nu}
+ p_{\nu}k_{\mu}]\\
 & - \frac{1}{4}p\cdot k(\eta_{\mu\nu}\eta_{\rho\sigma} - \eta_{\mu\rho}\eta_{\nu\sigma}
 - \eta_{\mu\sigma}\eta_{\nu\rho})\\
\mathcal{B}_{\mu\nu\rho\sigma}^{(b)} & = - \eta_{\mu\nu}\eta_{\rho\sigma}k^{2} + 2\eta_{\mu\nu}
k_{\rho}k_{\sigma} + 2\eta_{\rho\sigma}k_{\mu}k_{\nu} + \frac{1}{2}k^{2}(\eta_{\mu\rho}\eta_{\nu
\sigma} + \eta_{\mu\sigma}\eta_{\nu\rho})\\
 & - \frac{1}{2}(k_{\mu}k_{\sigma}\eta_{\nu\rho} + k_{\mu}k_{\rho}\eta_{\nu\sigma} + k_{\nu}
 k_{\sigma}\eta_{\mu\rho} + k_{\nu}k_{\rho}\eta_{\mu\sigma}).
\end{split}
\end{equation}
Here we also use the following relation
\begin{equation}
\frac{1}{k^{2}[(p + k)^{2} + m^{2}]} = \int_{0}^{1}dx \ \frac{1}{(l^{2} + \Delta_{x})^{2}},
\end{equation}
where $\Delta_{x} = (1 - x)^{2}m^{2}$ and the fact that
\begin{equation}
\mathcal{A}^{\rho\sigma}\mathcal{B}_{\mu\nu\rho\sigma} = \mathcal{N}_{\mu\nu}^{(0)} 
+ \mathcal{N}_{\mu\nu,\alpha\beta}^{(1)}l^{\alpha}l^{\beta} + \mathcal{N}_{\mu\nu,\alpha\beta
\gamma\delta}l^{\alpha}l^{\beta}l^{\gamma}l^{\delta} + \mathcal{N}_{\mu\nu}^{\text{odd}}.
\end{equation}
We also use the relations
\begin{equation}
J_{n}(\Delta_{x}) = \int\frac{d^{D}l}{(2\pi)^{D}}\frac{(l^{2})^{n}}{(l^{2} + \Delta_{x})^{2}}
= \frac{i}{(4\pi)^{D/2}}\frac{\Gamma(n + D/2)\Gamma(2 - n - D/2)}{\Gamma(D/2)}\Delta_{x}^{n 
+ D/2 - 2},
\end{equation}
which leads to
\begin{equation}
J_{0}(\Delta_{x}) = \frac{i}{16\pi^{2}\varepsilon} + \mathcal{O}(\varepsilon^{0}), \ J_{1}
(\Delta_{x})= - \frac{i}{16\pi^{2}}\frac{2\Delta_{x}}{\varepsilon} + \mathcal{O}(\varepsilon^{0})
, \ J_{2}(\Delta_{x}) = \frac{3i\Delta_{x}^{2}}{16\pi^{2}\varepsilon} + \mathcal{O}(\varepsilon^{0}).
\end{equation}
Therefore, we may write
\begin{equation}
\begin{split}
\mathcal{N}_{\mu\nu}^{\text{even}} & = C_{\mu\nu}^{(0)} + C_{\mu\nu}^{(1)}l^{2} + C_{\mu\nu}^{(2)}
(l^{2})^{2}\\
C_{\mu\nu}^{(r)} & = A_{r}(x)p_{\mu}p_{\nu} + B_{r}(x)\eta_{\mu\nu}.
\end{split}
\end{equation}
We choose $p = (m, 0, \ldots, 0)$ frame which makes
\begin{equation}
\begin{split}
C_{00}^{(0)} & = m^{4}[-9ax^{3}\xi + 18ax^{2}\xi - 5ax^{2} + 5ax + a - 18bx^{4}\xi^{2} + 72bx^{3}
\xi^{2} - 8bx^{3}\xi\\
 & - 108bx^{2}\xi^{2} + 26bx^{2}\xi + 72bx\xi^{2} - 28bx\xi - 18b\xi^{2} + 10b\xi]\\
C_{00}^{(1)} & = \frac{m^{2}}{2}[24ax\xi - 9a\xi + 4a + 84bx^{2}\xi^{2} - 168bx\xi^{2} + 18bx\xi
+ 84b\xi^{2} - 16b\xi]\\
C_{00}^{(2)} & = - 6b\xi^{2}\\
C_{11}^{(0)} & = m^{4}[ax^{3}\xi + ax^{2} - 3ax\xi + ax + 2a\xi - a + 2bx^{4}\xi^{2} - 8bx^{3}
\xi^{2} + 4bx^{3}\xi + 12bx^{2}\xi^{2}\\
 & - 6bx^{2}\xi - 8bx\xi^{2} + 2b\xi^{2} + 2b\xi]\\
C_{11}^{(1)} & = m^{2}[-2a\xi x + a\xi/2 - a - 10bx^{2}\xi^{2} + 20bx\xi^{2} - 7bx\xi - 10b\xi^{2}
+ 8b\xi]\\
C_{11}^{(2)} & = 6b\xi^{2}. 
\end{split}
\end{equation}
As a result of this, we obtain
\begin{equation}
\begin{split}
\mathcal{J}_{00} & = \frac{im^{4}}{4\pi^{2}\varepsilon}\left[\frac{a\xi}{4} + \frac{a}{2} - 243\xi
^{2} + \frac{13}{2}b\xi\right]\\
\mathcal{J}_{00} & = \frac{im^{4}}{4\pi^{2}\varepsilon}\left[\frac{3a\xi}{4} + \frac{a}{2} + 8b\xi
^{2} - \frac{19}{6}b\xi\right],
\end{split}
\end{equation}
which makes
\begin{equation}
\mathcal{J}_{\mu\nu} = \frac{1}{\varepsilon}[Am^{2}p_{\mu}p_{\nu} + Bm^{4}\eta_{\mu\nu}],
\end{equation}
where
\begin{equation}
A = \frac{i}{4\pi^{2}}\left(8\xi^{2} - \frac{13}{6}\xi - \frac{1}{2}\right), \ B = - \left(
4\xi^{2} - \frac{29}{24}\xi + \frac{1}{4}\right),
\end{equation}
after putting the values of $a$ and $b$ mentioned earlier.

\end{document}